\PassOptionsToPackage{hypertexnames=false}{hyperref}
\documentclass[]{JFM-FLM_Au}
\usepackage{amsmath}
\usepackage{siunitx}
\usepackage{placeins}
\hypersetup{colorlinks=true, linkcolor=blue, citecolor=blue, urlcolor=blue}

\newcommand{\Wo}{\mbox{\textit{Wo}}}
\newcommand{\Del}{\mbox{\textit{De}}_{\lambda}}
\newcommand{\Slam}{S_{\lambda}}
\newcommand{\lameq}{\lambda_{\mathrm{eq}}}
\newcommand{\taueq}{\tau_{\mathrm{eq}}}
\newcommand{\Te}{\mbox{\textit{Te}}}
\newcommand{\gdot}{\dot{\gamma}}
\newcommand{\gw}{\dot{\gamma}_{\mathrm{w}}}
\newcommand{\gtil}{\tilde{\dot{\gamma}}}
\newcommand{\etax}{\eta^{*}_{\mathrm{str}}}
\newcommand{\etatan}{\eta_{\mathrm{tan}}}
\newcommand{\etacs}{\eta_{\mathrm{cs}}}
\newcommand{\ii}{\mathrm{i}}
\newcommand{\ave}[1]{\langle #1 \rangle}
\newcommand{\bst}[1]{\overline{#1}}
\let\Delta\rmDelta

\makeatletter
\newcommand{\widefnmark}{\let\@footnotemark\H@@footnotemark\def\@makefnmark{\@textsuperscript{\normalfont\@thefnmark}}}
\makeatother

\lefttitle{N. Park, K. Min, H. Hwang, G. Kim and J. Nam}
\usepackage{etoolbox}
\makeatletter
\def\ps@titlepage{\leftskip\z@\let\@mkboth\@gobbletwo\vfuzz=5\p@
  \let\@oddhead\@empty \let\@evenhead\@empty
  \def\@oddfoot{\hbox to \textwidth{\hfill\cppagefont\thepage}}%
  \def\@evenfoot{\hbox to \textwidth{\cppagefont\thepage\hfill}}%
  \def\sectionmark##1{}\def\subsectionmark##1{}}
\def\ps@headings{\let\@mkboth\markboth
  \def\@oddhead{\hfill{\itshape\@righttitle}\hfill}%
  \def\@evenhead{\hfill\itshape\@lefttitle\hfill}%
  \def\@oddfoot{\hbox to \textwidth{\hfill\cppagefont\thepage}}%
  \def\@evenfoot{\hbox to \textwidth{\cppagefont\thepage\hfill}}%
  \def\sectionmark##1{\markboth{##1}{}}\def\subsectionmark##1{\markright{##1}}}
\patchcmd{\@maketitle}{(Received xx; revised xx; accepted xx)\hfill}{}{}{\PatchFailed}
\patchcmd{\@maketitle}{\vspace*{10\p@}\addvspace{4.6pc}}{}{}{\PatchFailed}
\makeatother
\righttitle{Frequency response of pulsatile thixotropic flows}
\title{Frequency response of pulsatile thixotropic flows}

\author{
  \widefnmark Nayeon Park\aff{1}%
  \aunote{These authors contributed equally to this work.},
  Kyengmin Min\aff{2}\footnotemark[1],
  Hyejin Hwang\aff{2},
  Geono Kim\aff{2} \and
  Jaewook Nam\aff{2,3}
  }

\affiliation{
  \aff{1}Digital Chemistry Research Center, Korea Research Institute of
  Chemical Technology (KRICT), Daejeon 34114, Republic of Korea
  \aff{2}Department of Chemical and Biological Engineering,
  Seoul National University, Seoul 08826, Republic of Korea
  \aff{3}Institute of Chemical Processes, Seoul National University,
  Seoul 08826, Republic of Korea
  }

\corresau{Jaewook Nam, \href{mailto:jaewooknam@snu.ac.kr}{jaewooknam@snu.ac.kr}}

\begin{document}
\maketitle

\begin{abstract}
  Structural relaxation adds a material time scale to pulsatile conduit flow.
  We derive the small-amplitude pressure--flow response of inelastic fluids with one scalar structure variable for an imposed pulsatile mass flow rate.
  Linearization about a stable sheared state gives a single relaxation mode.
  The resulting inelastic complex viscosity depends on the relaxation time and two differential viscosities, evaluated with the structure equilibrated or held fixed.
  Models sharing these quantities have the same local linear stress response.
  Applying the wall value of this viscosity across a planar channel or pipe gives a closed-form transfer function, the ratio of the normalized flow-rate amplitude to the normalized pressure-gradient amplitude.
  Womersley and thixotropic Deborah numbers separate unsteady inertia from structural relaxation on a two-axis response map.
  The limits of zero and infinite thixotropic Deborah number are generalized Newtonian, with the structure equilibrated and held fixed, respectively.
  When shear breaks down the structure, the amplitude of the transfer function never exceeds its zero-frequency value.
  This bound excludes resonant flow-rate enhancement even for an inelastic complex viscosity that varies across the section.
  At low Womersley number, a peak in pressure--flow phase and a plateau in pressure amplitude, both relative to the equilibrium-structure limit, give initial estimates of the relaxation time and the ratio of the two viscosities, respectively.
  A cross-section-resolved model quantifies the bias of these estimates and removes it for correctly specified coefficient profiles.
  The theory defines when pressure--flow measurements can resolve structural relaxation without measuring the structure variable directly.
\end{abstract}

\section{Introduction}\label{sec:intro}
Thixotropic fluids change their viscosity over time as the microstructure breaks down and rebuilds in response to the flow history \citep{barnes1997thixotropy, mewis2009thixotropy, larson2019review}.
Such fluids, for example battery slurries, waxy crude oil, drilling mud and blood \citep{park2024complex, dimitriou2014comprehensive, billingham1993laminar, horner2019measurements}, are transported through conduits, and their structure continues to evolve during the transport.
When a positive-displacement pump drives the flow, the mass flow rate oscillates periodically about its mean value and the flow becomes pulsatile.
An analysis of the pulsatile transport process involves predicting the amplitude and phase of the pressure-gradient oscillation from the material properties and operating conditions.
Conversely, the structural dynamics of the fluid can be inferred from a measured pressure--flow response.
Both the prediction and the inference require a quantitative theory of how the structural dynamics change the pulsatile response.

Pulsatile conduit flow of a Newtonian fluid has a classical solution governed by the Womersley number, which compares unsteady inertia with viscous diffusion \citep{womersley1955method, uchida1956pulsating}.
The Womersley number alone determines the amplitude and phase relation between the pressure gradient and the flow rate, and the transition from the quasi-steady to the inertia-dominated limit \citep{ray2005mass, haddad2010pulsating}.
A generalized Newtonian fluid (GNF) responds instantaneously to the shear rate and has no memory.
Under zero-mean pressure forcing, a map of oscillatory Carreau channel flow locates viscous, inertial and transitional regimes by the Womersley number and the Carreau number, the ratio of the characteristic to the transition shear rate \citep{tabakova2020oscillatory}.
In Carreau channel flow driven by a pulsatile mass flow rate, a characteristic viscosity from the steady flow curve defines the non-Newtonian Womersley number \citep{park2022analysis}.
For each shear-thinning index surveyed in that study, the pressure amplitude relative to its Newtonian value and the phase collapse onto master curves of the non-Newtonian Womersley number.

The collapse fails once the fluid has constitutive memory.
Constitutive memory introduces a frequency dependence in the stress response, distinct from the inertial effects represented by the Womersley number.
A single steady-flow viscosity cannot represent this frequency dependence.
In pulsatile Oldroyd-B channel flow, the elastic relaxation time adds a Deborah number to the Womersley number, and the closed-form transfer function depends on both \citep{fan2026analytical}.
The elasticity number is the ratio of the elastic relaxation time to the viscous diffusion time.
Elastic memory can also produce resonant flow-rate enhancement when the elasticity number exceeds a critical value \citep{delrio1998enhancement, fan2026analytical}.

A thixotropic fluid has memory of a different physical origin, with a material time scale of its own.
Structural build-up and breakdown introduce a structural relaxation time and a dissipative memory without elastic energy storage \citep{joshi2024perspective, larson2019review, ewoldt2017mapping}.
The ratio of the structural relaxation time to the inverse angular frequency of the forcing is the thixotropic Deborah number.

The Moore model is a classical scalar structural-kinetics model describing thixotropy \citep{moore1959rheology} and has been applied to steady laminar and turbulent pipe flow \citep{billingham1993laminar, yousuf2025turbulent}.
In the limits of fast and slow kinetics, turbulent pipe flow of a Moore fluid has been shown to behave as a time-independent GNF \citep{yousuf2025turbulent}.
\citet{netrebko1987quasisteady} compute inertialess thixotropic pipe flow under a pressure gradient pulsating about a non-zero mean and compare it with the equilibrium-structure solution.
\citet{pritchard2020thixotropic} derive the fast- and slow-adjustment limits of inertialess pipe flow under zero-mean forcing and find that the flux lags the pressure gradient most at an intermediate thixotropic Deborah number.
Oscillatory Stokes-layer studies resolve the structural boundary layer under a shear rate that oscillates about zero \citep{mcardle2012stokes}.
\citet{shadrina1978shear} linearizes scalar structure kinetics about steady plane Couette flow and solves for the velocity and structure oscillations driven by a small oscillation of the wall velocity, with unsteady inertia retained.
Numerical computations of Moore conduit flow retain a mean flow and unsteady inertia and focus on pressure-driven transients and parametric surveys \citep{nezamidoost2013pulsatile, cheffar2023pulsatile1}.
The studies above establish the limiting behaviours, a small-amplitude solution for wall-driven shear and numerical results for selected conditions.

To our knowledge, no closed-form theory that retains unsteady inertia predicts the pressure amplitude and phase of thixotropic conduit flow pulsating about a non-zero mean over the full frequency range, including thixotropic Deborah numbers of order one.
Such a theory should also determine which pressure--flow features follow from scalar kinetics when its functional form is left unspecified.
A GNF approximation neglects the finite time required for structural adjustment.
A Carreau GNF with parameters typical of industrial slurries has been used to analyse pulsatile channel flow \citep{park2022analysis}.
A GNF that follows the same steady flow curve as the thixotropic fluid reproduces the limiting response at zero thixotropic Deborah number.
The theory should therefore determine the sign and size of the errors in pressure amplitude and phase that this GNF introduces at finite thixotropic Deborah number.

The theory should also show how the structural relaxation time can be inferred from pressure--flow measurements.
Because a GNF can follow the same steady flow curve as the thixotropic fluid, this inference requires a time-dependent signature that distinguishes structural memory from instantaneous shear thinning.
Wall rheograms of the thixotropic Stokes layer show hysteresis loops that do not readily give a distinctive signature of thixotropy \citep{mcardle2012stokes}.
Thixotropic time scales are commonly extracted from transient rheometric protocols such as shear-rate ramps and steps, and the inferred values can depend on the protocol and on the model parameters \citep{dullaert2006structural, jamali2022mnemosyne}.
A pressure--flow frequency sweep could instead estimate the structural relaxation time under process conditions, provided the spatial and constitutive assumptions of its interpretation are tested.

We develop a linear frequency-response theory for pulsatile conduit flow of inelastic thixotropic fluids whose structure is described by a single scalar variable \citep{cheng1965phenomenological}.
At a given steady shear rate, different models give the same local linear stress response if they share the same structural relaxation time and the same two viscosities.
These viscosities are the slope of the steady flow curve and the slope of the stress--shear-rate relation with the structure held fixed at its steady value.
For an imposed flow-rate oscillation, we derive a closed-form approximation for the required pressure-gradient oscillation in a planar channel and give the corresponding result for a circular pipe.
A response map in the Womersley and thixotropic Deborah numbers shows how unsteady inertia and structural relaxation affect the amplitude and phase of the pressure response.

\S\,\ref{sec:formulation} specifies the flow and the constitutive assumptions.
\S\,\ref{sec:linear} derives the local stress response and relates it to the pressure gradient required to drive the flow.
\S\,\ref{sec:signatures} compares this pressure response with that of a GNF that follows the same steady flow curve.
At low Womersley number, this comparison gives initial estimates of the structural relaxation time and of the ratio of the two viscosities.
\S\,\ref{sec:validity} tests the accuracy of the closed-form approximation and uses representative material parameters to assess when the difference between the thixotropic and GNF pressure responses should be measurable.

\section{Problem formulation}\label{sec:formulation}

This section formulates the pulsatile conduit-flow problem and defines the quantities used throughout the analysis.
A prescribed flow rate that oscillates sinusoidally about a non-zero mean drives a thixotropic fluid through a conduit, and \S\,\ref{sec:config} specifies this flow configuration and forcing.
An inelastic model with a single scalar structure parameter describes the fluid, and \S\,\ref{sec:model} gives the general form of its kinetics and closure, with the Moore model as an explicit example.
The coupled momentum and structure equations are then stated with their wall-viscosity approximation, and the base-state quantities that the linear theory requires are defined.
The characteristic time scales and dimensionless groups of \S\,\ref{sec:groups} are built on those quantities.

\subsection{Flow configuration and forcing}\label{sec:config}

\begin{figure}
  \centering
  \includegraphics[width=\textwidth]{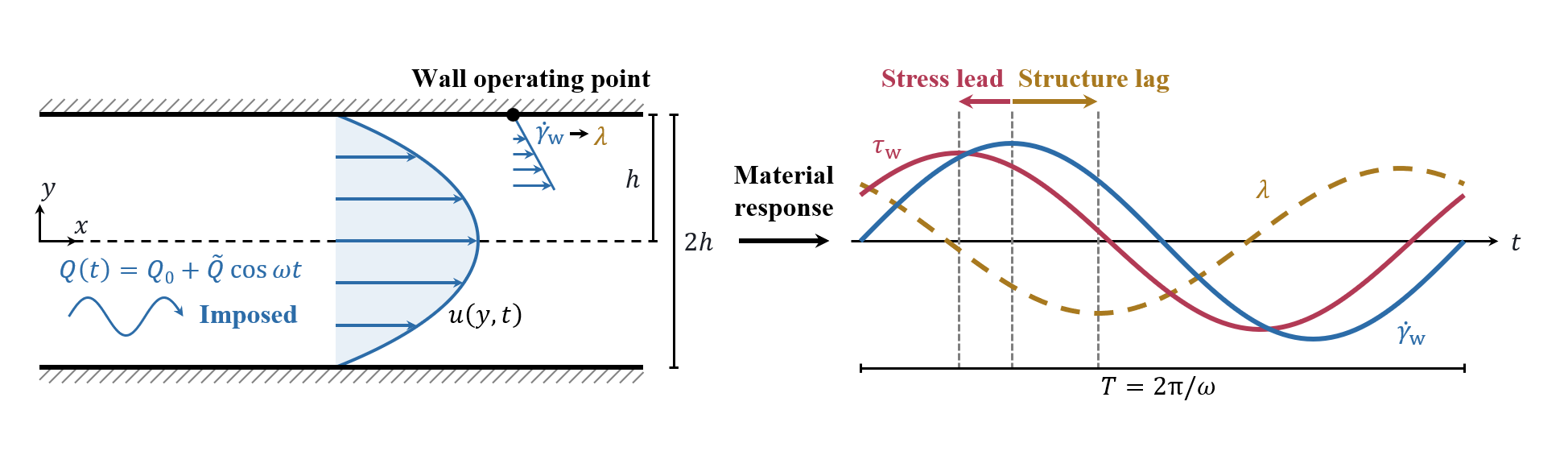}
  \caption{\label{fig:schematic}
    Pulsatile flow of a thixotropic fluid in a planar channel of half-height $h$, driven by an imposed flow rate $Q(t) = Q_0 + \tilde{Q}\cos\omega t$, with mean $Q_0$, amplitude $\tilde{Q}$ and angular frequency $\omega$.
    The wall traces show the wall shear rate $\gw(t)$, the wall shear stress $\tau_{\mathrm{w}}(t)$ and the structure parameter $\lambda(t)$ over one period $T = 2\upi/\omega$.
    The traces are schematic, with arbitrary vertical offsets and an arbitrary time origin.}
\end{figure}

We consider fully developed, laminar, incompressible, isothermal and unidirectional flow in a straight planar channel of gap $2h$.
Figure~\ref{fig:schematic} defines the axial coordinate $x$ and the wall-normal coordinate $y$, measured from the centreline.
The flow is uniform in the spanwise direction, and the only velocity component is the axial velocity $u(y,t)$, which varies spatially only with $y$.
The schematic on the left shows the geometry, the imposed pulsatile flow rate, the wall shear rate and the wall value of $\lambda$, the parameter that measures the extent of microstructure.
The traces on the right show a thixotropic response over one cycle, in which the wall shear stress leads the wall shear rate and the structure minimum lags the shear-rate maximum.

The same analysis applies to axisymmetric flow through a circular pipe of radius $R$.
The conduit geometry affects only the momentum balance, the flow-rate integral and the resulting velocity-profile solution, whereas the constitutive relation and its linearization are the same in both geometries.
Unless otherwise stated, geometry-dependent equations in the main text are written for the planar channel, while appendix~\ref{app:pipe} gives the corresponding expressions for pipe flow.

The prescribed pulsatile flow rate modelling the drive of a positive-displacement pump is
\begin{equation}
  Q(t) = Q_0 + \tilde{Q}\cos\omega t .
  \label{eq:forcingQ}
\end{equation}
Here $Q_0$ is the mean flow rate, $\tilde{Q}$ the oscillation amplitude and $\omega$ the angular frequency, and the relative amplitude of the imposed oscillation is $\varepsilon_Q \equiv \tilde{Q}/Q_0$.
In the channel $Q$ is the flow rate per unit width, whereas in the axisymmetric pipe it is the total volumetric flow rate.
For the incompressible, constant-density flow considered here, the mass flow rate is $\rho Q$, with $\rho$ the density.

The response to the imposed flow rate is the axial pressure gradient required to drive it.
In the linear regime the response oscillates at the frequency of the forcing, so $G(t)$ splits into a mean and an oscillation with complex amplitude $\tilde{G}$,
\begin{equation}
  G(t) \equiv -\frac{\partial p}{\partial x}
  = G_0 + \Real\!\left[\tilde{G}\,\mathrm{e}^{\ii\omega t}\right].
  \label{eq:forcingG}
\end{equation}
Here $p$ is the pressure and $\ii$ is the imaginary unit.
With the time origin at the flow-rate maximum, $|\tilde{G}|$ and $\arg\tilde{G}$ give the amplitude of the pressure-gradient oscillation and its phase relative to the flow rate.
To determine $\tilde{G}$ for the prescribed $\tilde{Q}$, we impose the flow-rate constraint on the solution of the axial momentum balance,
\begin{equation}
  \rho\frac{\partial u}{\partial t} = G(t) + \frac{\partial \tau_{xy}}{\partial y} ,
  \label{eq:momentum}
\end{equation}
where $\tau_{xy}(y,t)$ is the shear stress.
The velocity satisfies no slip at $y=\pm h$ and symmetry at the centreline $y=0$, with the prescribed flow rate enforced by the integral constraint $Q(t)=\int_{-h}^{h}u\,\mathrm{d}y$.

The base state is the steady flow at the prescribed mean flow rate $Q_0$, with the structure at its local equilibrium $\bst{\lambda}(y)$.
The steady flow curve determines the base-state pressure gradient $G_0$ and the shear-rate profile $\gdot_0(y)$ of this flow.
A small flow-rate oscillation perturbs both the shear rate and the structure.
\S\,\ref{sec:linear} uses the base-state quantities to relate these perturbations to the oscillatory shear stress.
A subscript $0$ denotes a base-state flow variable, whereas an overbar denotes a material quantity evaluated at that state.
Primes denote time-dependent perturbations and tildes their complex amplitudes.

In the upper half-channel, $0<y\leq h$, we define the shear rate using the sign convention $\gdot=-\partial u/\partial y$.
The wall shear rate $\gw$ and wall shear stress $\tau_{\mathrm{w}}$ are expressed as positive magnitudes, whereas the stress $\tau_{xy}$ in \eqref{eq:momentum} retains its sign.
The symbols $\gw$ and $\tau_{\mathrm{w}}$ denote base-state values, while values at time $t$ are written with a time argument as in $\tau_{\mathrm{w}}(t) \equiv -\tau_{xy}(h,t)$.
At linear order, the local shear rate is written as
\begin{equation}
  \gdot(y,t) = \gdot_0(y) + \Real\!\left[\gtil(y)\,\mathrm{e}^{\ii\omega t}\right] .
  \label{eq:forcinggam}
\end{equation}
Here $\gtil(y)$ is the complex amplitude of the local shear-rate oscillation about $\gdot_0(y)$.
The relative shear-rate amplitude is $\varepsilon_{\gdot}(y) \equiv |\gtil(y)|/\gdot_0(y)$.

Unless stated otherwise, the base-state quantities and the local stress response are evaluated at the wall because the cross-section integral of \eqref{eq:momentum} determines $G(t)$ exactly from $\mathrm{d}Q/\mathrm{d}t$ and the wall shear stress $\tau_{\mathrm{w}}(t)$.
We refer to the base state at the wall as the wall operating point.
At the wall, $\gdot_0(h) = \gw$, and the relative wall amplitude is $\varepsilon_{\gdot}^{\mathrm{w}} \equiv \varepsilon_{\gdot}(h) = |\gtil_{\mathrm{w}}|/\gw$, abbreviated as $\varepsilon$.

\subsection{Structural-kinetics models}\label{sec:model}

\subsubsection{Kinetics and closure}

We consider inelastic structural-kinetics models with a single scalar structure parameter $\lambda$ \citep{larson2015constitutive}.
With the structure uniform in the axial direction and structural diffusion neglected, $\lambda$ evolves through a local kinetic equation, while the shear stress depends only on instantaneous $\lambda$ and $\gdot$.
This state-equation and rate-equation formulation follows \citet{cheng1965phenomenological}, who generalized earlier thixotropic models.
The models considered here take the form
\begin{subequations}\label{eq:class}
  \begin{equation}
    \frac{\mathrm{d}\lambda}{\mathrm{d}t} = g\big(\lambda, |\gdot|\big),
  \end{equation}
  \begin{equation}
    \tau = F\big(\lambda, \gdot\big) .
  \end{equation}
\end{subequations}
The structure parameter measures how much of the microstructure survives, from the fully structured state $\lambda = 1$ to the fully broken state $\lambda = 0$.
The first relation is the structure evolution equation, with $g$ the kinetic rate function.
The second relation is the constitutive closure for the shear stress $\tau=-\tau_{xy}$ in the upper half-channel.
Linearization about the base state requires $g$ and $F$ to be smooth near the base-state values of $\lambda$ and $\gdot$.

At fixed shear rate, the condition $g(\lameq, |\gdot|) = 0$ defines the equilibrium structure $\lameq(\gdot)$.
In the steady base flow the structure is at this equilibrium, and $\bst{\lambda} \equiv \lameq(\gdot_0)$ denotes the base structure.
Stability of this branch means $g_\lambda \equiv \partial g/\partial\lambda < 0$, so a small structure perturbation at fixed shear rate decays back to $\lameq$.
The decay rate defines the structural relaxation time $t_\lambda \equiv -1/g_\lambda$, evaluated at the base state.
The response of the equilibrium structure to a small change in shear rate defines the structural sensitivity $s$,
\begin{equation}
  s \equiv \left.\frac{\mathrm{d}\lameq}{\mathrm{d}\gdot}\right|_0
  = -\left.\frac{g_{\gdot}}{g_\lambda}\right|_0 ,
  \label{eq:sdef}
\end{equation}
where $g_{\gdot} \equiv \partial g/\partial|\gdot|$ and the subscript $0$ marks evaluation at the base state with positive shear rate.
In thixotropy, shear reduces the equilibrium structure, so $s < 0$, and the sign reverses for antithixotropy.

Two properties of these models underlie the derivations that follow.
First, the stress is instantaneously viscous, set by the current pair $\lambda$ and $\gdot$, so the momentum equation is of GNF type with a time-dependent viscosity.
Second, memory enters only through the structure evolution equation for $\lambda$, so the viscosity carries a fading memory of the shear-rate history whose persistence is set by $t_\lambda$.
An instantaneous GNF carries no such memory, and the memory of an Oldroyd-B fluid is elastic.

The Moore model has a kinetic rate function and a viscosity that are both linear in $\lambda$, and we use it as the explicit example of $g$ and $F$ \citep{moore1959rheology}.
Its kinetic rate function is
\begin{equation}
  \frac{\mathrm{d}\lambda}{\mathrm{d}t} = k_{\mathrm{a}}(1-\lambda) - k_{\mathrm{d}}|\gdot|\lambda
  = -\frac{1}{t_\lambda}\big(\lambda - \lameq\big),
  \label{eq:moore}
\end{equation}
\begin{subequations}\label{eq:tlam}
  \begin{equation}
    t_\lambda(\gdot) = \frac{1}{k_{\mathrm{a}} + k_{\mathrm{d}}\gdot},
  \end{equation}
  \begin{equation}
    \lameq(\gdot) = \frac{1}{1 + k\gdot} .
  \end{equation}
\end{subequations}
Here $k_{\mathrm{a}}$ is the build-up rate constant, $k_{\mathrm{d}}$ the breakdown constant and $k \equiv k_{\mathrm{d}}/k_{\mathrm{a}}$, with $t_\lambda(\gdot)$ and $\lameq(\gdot)$ written for the non-negative $\gdot$ of the base flow.
The first form of \eqref{eq:moore} is the Goodeve--Whitfield kinetic equation \citep{goodeve1938measurement, larson2019review}, while the second expresses the kinetics as a first-order relaxation towards the equilibrium structure $\lameq$ with structural relaxation time $t_\lambda$.
At the wall operating point the base structure $\bst{\lambda} = \lameq(\gw)$ satisfies $\bst{\lambda} = k_{\mathrm{a}} t_\lambda$ and $1 - \bst{\lambda} = k_{\mathrm{d}}\gw t_\lambda$.

The Moore closure is separable, $F(\lambda, \gdot) = \eta(\lambda)\,\gdot$, with the viscosity
\begin{equation}
  \eta(\lambda) = \eta_\infty + (\eta_0 - \eta_\infty)\lambda .
  \label{eq:etalambda}
\end{equation}
Here $\eta_0$ is the viscosity of the fully structured limit $\lambda = 1$, $\eta_\infty$ that of the fully broken limit $\lambda = 0$, and the viscosity ratio $\eta_{\mathrm{r}} \equiv \eta_0/\eta_\infty$ measures the structuring strength.
The viscosities $\eta_0$ and $\eta_\infty$ and the constants $k_{\mathrm{a}}$ and $k_{\mathrm{d}}$ are the four material parameters of the Moore model, fixed for a given fluid at every base state.
The Moore model is a typical thixoviscous model, in which the structure dependence is confined to the viscosity \citep{larson2019review}.

The momentum balance \eqref{eq:momentum} and the structure kinetics \eqref{eq:class} are coupled through the stress, which for the Moore model is $\tau_{xy} = \eta(\lambda)\,\partial u/\partial y$.
The full problem requires the two equations to be solved together across the section.
The closed-form results that follow use the wall-viscosity approximation instead.
A complex coefficient relates the local stress and shear-rate oscillations about the base state, and \S\,\ref{sec:etastar} derives it as the inelastic complex viscosity.
The approximation evaluates this viscosity at the wall operating point and applies that single value across the whole cross-section.
The oscillatory velocity profile retains its transverse variation, and the momentum balance retains the fluid inertia.
\S\,\ref{sec:reduction} quantifies the error of the wall-viscosity approximation by comparison with a linear solution using the local inelastic complex viscosity at each transverse position.

\subsubsection{Base-state viscosities and the GNF baseline}

Three viscosities, one secant and two differential, are defined at the base state on the equilibrium flow curve $\taueq(\gdot) \equiv F(\lameq(\gdot), \gdot)$,
\begin{subequations}\label{eq:threevisc}
  \begin{equation}
    \bst{\eta} \equiv \frac{\taueq(\gdot_0)}{\gdot_0},
  \end{equation}
  \begin{equation}
    \etatan \equiv \left.\frac{\mathrm{d}\taueq}{\mathrm{d}\gdot}\right|_0 = F_{\gdot} + F_\lambda s,
  \end{equation}
  \begin{equation}
    \etacs \equiv \left.\frac{\partial F}{\partial\gdot}\right|_{\bst{\lambda}} = F_{\gdot} .
  \end{equation}
\end{subequations}
Here $F_{\gdot}\equiv\partial F/\partial\gdot$ and $F_\lambda\equiv\partial F/\partial\lambda$ are evaluated at the base state.
The secant viscosity $\bst{\eta}$ is the ratio of the steady stress to the steady shear rate, the apparent viscosity given by the equilibrium curve.
The two differential viscosities are the coefficients of the local linear stress response to a small change in shear rate about the base state.
The differential viscosity along the equilibrium flow curve, termed the tangent viscosity $\etatan$ \citep{nouar2007delaying,chekila2011subcritical}, gives this response when the change is slow enough that the structure follows $\lameq(\gdot)$.
The differential viscosity at fixed structure, which we call the constant-structure viscosity $\etacs$, gives this response when the change is fast enough that the structure remains at $\bst{\lambda}$.
The tangent viscosity is the sum of the direct contribution $F_{\gdot} = \etacs$ and the structure-mediated contribution $F_\lambda s$, with $s$ the structural sensitivity defined in \eqref{eq:sdef}.

\begin{figure}
  \centering
  \includegraphics[width=\textwidth]{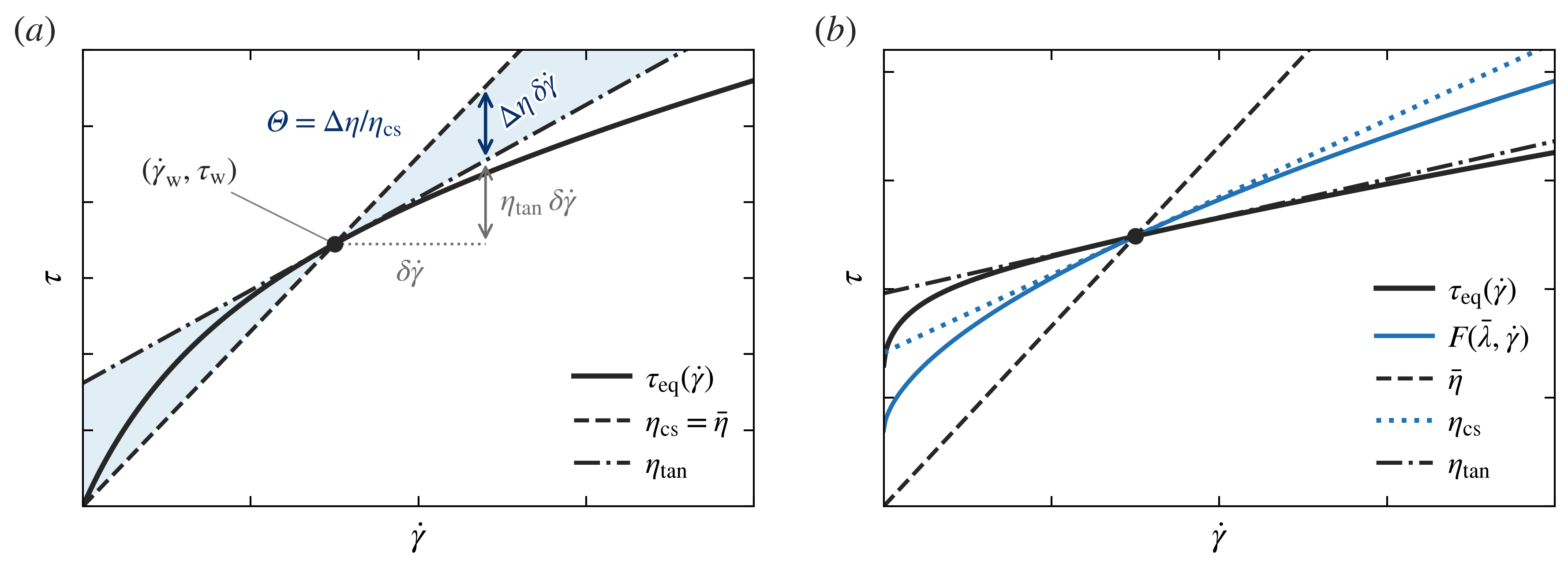}
  \caption{\label{fig:flowcurve}
    Schematic flow curves showing the three viscosities of one base state (circle) on the equilibrium curve (solid).
    (\textit{a}) Separable closure, with the region between the constant-structure and tangent lines shaded.
The arrows divide the stress increase over a shear-rate increment $\delta\gdot$ into $\etatan\,\delta\gdot$ and $\Delta\eta\,\delta\gdot$.
    (\textit{b}) Non-separable closure of Hou\v{s}ka type, a structure-dependent Herschel--Bulkley form.}
\end{figure}

Figure~\ref{fig:flowcurve} shows the three viscosities at one base state as the slopes of three lines through that state in the $(\gdot, \tau)$ plane.
The secant line passes through the origin, and the lines of slope $\etatan$ and $\etacs$ are tangent to the equilibrium curve and to the constant-structure curve $F(\bst{\lambda},\gdot)$, respectively.
The values of $\etatan$ and $\etacs$ are fixed by the fluid and its base state, and the frequency of a perturbation determines only the weights with which the linear response combines these two viscosities.

The difference between the two differential viscosities is the structure-dependent viscosity span,
\begin{equation}
  \Delta\eta \equiv \etacs - \etatan = -F_\lambda\,s.
  \label{eq:deltaeta}
\end{equation}
For the thixotropic signs $F_\lambda > 0$ and $s < 0$, the span is positive, so $\etatan < \etacs$.
When the structure follows $\lameq(\gdot)$, the shear-induced change in structure lowers the differential viscosity by $\Delta\eta$.

In any separable closure $\tau = \eta(\lambda)\gdot$, the stress is proportional to the shear rate at constant structure, so $\etacs = \eta(\bst{\lambda}) = \bst{\eta}$, as shown in figure~\ref{fig:flowcurve}(\textit{a}).
In the non-separable viscoplastic closure of figure~\ref{fig:flowcurve}(\textit{b}) the constant-structure curve $F(\bst{\lambda},\gdot)$ separates from the secant line, and the three slopes are all different.
For the separable Moore closure the secant and tangent viscosities have the closed forms
\begin{subequations}\label{eq:tangentclosed}
  \begin{equation}
    \bst{\eta} = \eta_\infty + (\eta_0 - \eta_\infty)\bst{\lambda},
  \end{equation}
  \begin{equation}
    \etatan = \eta_\infty + (\eta_0 - \eta_\infty)\bst{\lambda}^2 .
  \end{equation}
\end{subequations}
For $\eta_{\mathrm{r}} > 1$ these closed forms with $\etacs = \bst{\eta}$ imply $\eta_\infty \le \etatan \le \etacs \le \eta_0$, and every inequality is strict for $0 < \bst{\lambda} < 1$, which holds at every finite non-zero base shear rate.

The viscosity span as a fraction of the constant-structure viscosity is defined as the thixotropy strength,
\begin{equation}
  \Theta \equiv \frac{\Delta\eta}{\etacs} = 1 - \frac{\etatan}{\etacs} ,
  \label{eq:Thetadef}
\end{equation}
which depends on the base state alone and is independent of frequency.
The core theory below applies to thixotropic base states with $\etatan > 0$ and $0 \le \Theta < 1$.
For $\etacs > 0$, the equilibrium flow curve has zero tangent slope at the monotonicity boundary $\Theta = 1$.
Beyond this boundary a shear stress on the cross-section no longer fixes a single shear rate.
\S\,\ref{sec:memory} shows that a base state beyond this boundary is also linearly unstable when the stress is imposed.
In the Moore model, $\Theta$ has the closed form
\begin{equation}
  \Theta = \frac{(\eta_{\mathrm{r}} - 1)\bst{\lambda}(1-\bst{\lambda})}{1 + (\eta_{\mathrm{r}} - 1)\bst{\lambda}} ,
  \label{eq:Theta}
\end{equation}
whose maximum $\Theta_{\max} = (\sqrt{\eta_{\mathrm{r}}}-1)/(\sqrt{\eta_{\mathrm{r}}}+1)$ is reached at $\bst{\lambda} = 1/(1+\sqrt{\eta_{\mathrm{r}}})$.

\begin{figure}
  \centering
  \includegraphics[width=0.48\textwidth]{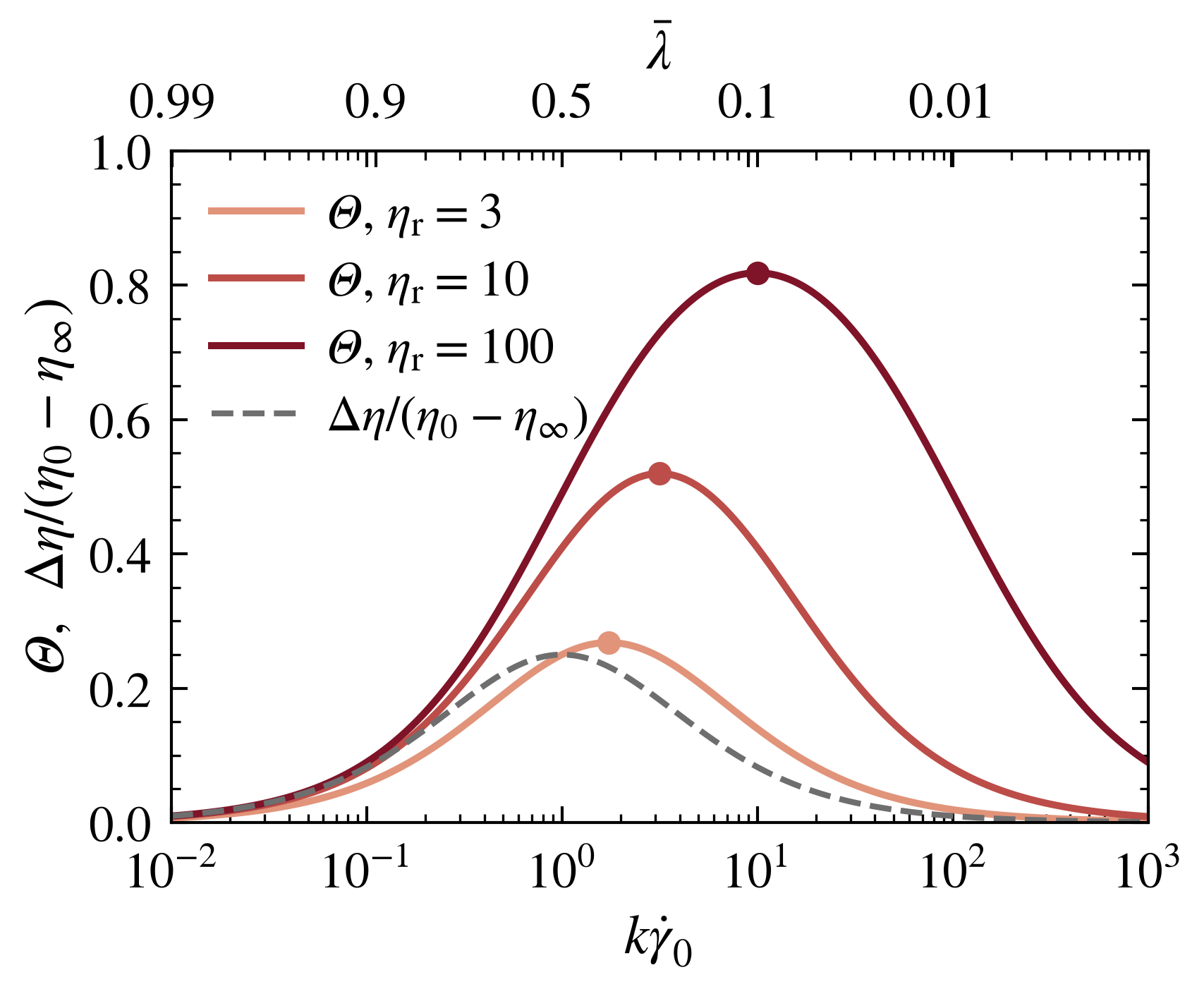}
  \caption{\label{fig:theta}
    Thixotropy strength $\Theta$, \eqref{eq:Theta}, of the Moore model against the scaled base shear rate $k\gdot_0$ for $\eta_{\mathrm{r}} = 3, 10, 100$, with the base structure $\bst{\lambda} = 1/(1+k\gdot_0)$ on the upper axis.
    Markers denote the maximum $\Theta_{\max}$ at $k\gdot_0 = \sqrt{\eta_{\mathrm{r}}}$, and the dashed curve the span $\Delta\eta/(\eta_0-\eta_\infty)$, which is the same for every $\eta_{\mathrm{r}}$.}
\end{figure}

Figure~\ref{fig:theta} plots the thixotropy strength $\Theta$ and the span $\Delta\eta$ along the flow curve of the Moore model.
The span $\Delta\eta = (\eta_0 - \eta_\infty)\bst{\lambda}(1-\bst{\lambda})$ is largest at the flow-curve crossover $k\gdot_0 = 1$, where the build-up and breakdown contributions to the relaxation rate are equal ($k_{\mathrm{a}}=k_{\mathrm{d}}\gdot_0$).
The strength $\Theta$ peaks at a higher shear rate, $k\gdot_0 = \sqrt{\eta_{\mathrm{r}}}$, because the constant-structure viscosity in its denominator decreases with the base shear rate.
The strength $\Theta$ vanishes again at high shear rate, where both differential viscosities approach $\eta_\infty$, so a large value of the thixotropy number $k\gdot_0$ of \citet{larson2019review} does not imply a large $\Theta$.

To isolate the effect of structural memory, each thixotropic fluid is paired with a GNF baseline, called its GNF pair.
The GNF pair corresponds to the limit $t_\lambda \to 0$ and follows the same equilibrium flow curve $\taueq(\gdot) = \bst{\eta}(\gdot)\,\gdot$ instantaneously.
Here $\bst{\eta}(\gdot)$ denotes the secant viscosity along the equilibrium flow curve, whereas $\bst{\eta} = \bst{\eta}(\gdot_0)$ denotes its base-state value.
For the Moore model, the corresponding GNF viscosity is
\begin{equation}
  \bst{\eta}(\gdot) = \eta_\infty + \frac{\eta_0 - \eta_\infty}{1 + k\gdot},
  \label{eq:cross}
\end{equation}
which has the form of a Cross model of unit index \citep{cross1965rheology}.
A small oscillation of the GNF pair about the base state follows the equilibrium curve, so the GNF pair responds with the local slope of that curve, the tangent viscosity $\etatan$.
The thixotropic signature is the difference between the pressure--flow responses of the thixotropic fluid and of its GNF pair at the same imposed flow-rate oscillation.

\subsection{Time scales and dimensionless groups}\label{sec:groups}

The viscous time scale of the conduit requires one characteristic viscosity, whereas the local viscosity of a GNF or a thixotropic fluid varies in the wall-normal direction.
For a GNF, the characteristic viscosity $\eta_{\mathrm{N}}$ is the Newtonian viscosity that reproduces its steady flow rate $Q_0$ at the same pressure gradient $G_0$.
The thixotropic fluid and its $t_\lambda \to 0$ GNF pair share an equilibrium flow curve and therefore the same steady relation between $Q_0$ and $G_0$.
The $\eta_{\mathrm{N}}$ of the GNF pair is also the characteristic viscosity of the thixotropic fluid.
The characteristic viscosity follows from the equilibrium flow curve alone, through the Weissenberg--Rabinowitsch--Mooney--Schofield (WRMS) relation between the mean flow rate and the wall shear stress \citep{park2022analysis, sochi2015analytical},
\begin{subequations}\label{eq:wrms}
  \begin{equation}
    Q_0 = \frac{2h^2}{\tau_{\mathrm{w}}^2}\int_0^{\tau_{\mathrm{w}}}\gdot(\tau)\,\tau\,\mathrm{d}\tau,
  \end{equation}
  \begin{equation}
    \eta_{\mathrm{N}} = \frac{2h^2 \tau_{\mathrm{w}}}{3Q_0} .
  \end{equation}
\end{subequations}
Here $\tau_{\mathrm{w}}$ is the wall shear stress of the base flow and $\gdot(\tau)$ is the shear rate at shear stress $\tau$ on the equilibrium flow curve.

The WRMS relation requires the equilibrium flow curve to increase monotonically over the shear rates from the centreline to the wall, $0 \le \gdot \le \gw$, so that each shear stress on the cross-section fixes a single shear rate.
The Moore flow curve satisfies this at every base state, because its slope never falls below $\eta_\infty$.
For a closure with a yield stress, the shear rate is zero below the yield stress, so the plug region contributes zero to the shear-rate integral in the WRMS relation.
With $\bst{\eta}(y)$ denoting $\bst{\eta}$ evaluated at the local base shear rate at $y$, substituting $\gdot = \tau/\bst{\eta}(y)$ and $\tau = \tau_{\mathrm{w}}y/h$ into \eqref{eq:wrms} gives $\eta_{\mathrm{N}}^{-1} = (3/h^{3})\int_0^h y^{2}\,\bst{\eta}(y)^{-1}\,\mathrm{d}y$.
The characteristic viscosity is therefore the harmonic mean of the base secant viscosity weighted by $3y^{2}/h^{3}$, a weight that grows towards the wall.

Three time scales set the response.
The process time scale is the inverse of the angular frequency, $1/\omega$.
The viscous diffusion time $t_\nu \equiv \rho h^2/\eta_{\mathrm{N}}$ is the time for momentum to diffuse from the wall to the centreline.
The material time scale is the structural relaxation time $t_\lambda$ evaluated at the wall operating point.
In the Moore model the wall value $t_\lambda = \bst{\lambda}/k_{\mathrm{a}}$ is shorter than the quiescent build-up time $1/k_{\mathrm{a}}$, which structural-kinetics studies take as the thixotropic time scale \citep{larson2019review, joshi2024perspective}.

The two axes of the response compare the structural relaxation time $t_\lambda$ and the viscous diffusion time $t_\nu$ with the process time scale $1/\omega$.
The structural axis is the thixotropic Deborah number \citep{joshi2024perspective, ewoldt2017mapping},
\begin{equation}
  \Del \equiv \omega\,t_\lambda .
  \label{eq:De}
\end{equation}
The inertial axis is the Womersley number,
\begin{equation}
  \Wo \equiv h\sqrt{\frac{\rho\omega}{\eta_{\mathrm{N}}}} = \sqrt{\omega t_\nu} ,
  \label{eq:Wo}
\end{equation}
which weighs unsteady inertia against viscous diffusion.

Combining the two axes gives the ratio of the structural relaxation time to the viscous diffusion time,
\begin{equation}
  \Slam \equiv \frac{\Del}{\Wo^2} = \frac{t_\lambda}{t_\nu} .
  \label{eq:Slam}
\end{equation}
This ratio is analogous to the Oldroyd-B elasticity number, with $t_\lambda$ in place of the elastic relaxation time \citep{fan2026analytical}.
The ratio $\Slam$ depends on the material, the geometry and the base state but not on the frequency.
A frequency sweep at a fixed mean flow rate therefore follows a constant-$\Slam$ path in the $(\Wo, \Del)$ plane.
A comparison across materials at fixed $\Del$ holds the ratio of the structural relaxation time to the process time scale constant while $\Slam$ varies.
As $\omega \to 0$, $\Wo$ and $\Del$ vanish together.
This joint limit is distinct from the quasi-steady limit $\Wo \to 0$ at fixed $\Del$, in which unsteady inertia vanishes while the structural response retains its $\Del$ dependence.

Base-state parameters and the relative wall amplitude $\varepsilon$ complete the dimensionless description.
Two base-state parameters are the thixotropy strength $\Theta$ defined in \eqref{eq:Thetadef} and the ratio $\mathcal{R}_\eta \equiv \eta_{\mathrm{N}}/\bst{\eta}$ of the characteristic viscosity to the wall secant viscosity, which measures the flattening of the base velocity profile.
The ratio $\mathcal{R}_\eta$ equals $\gw/\gdot_{\mathrm{NP}}$, the wall shear rate over its Newtonian--Poiseuille value $\gdot_{\mathrm{NP}} \equiv 3Q_0/(2h^2)$ at the same mean flow rate.
The ratio $\mathcal{R}_\eta$ is also the factor by which the Rabinowitsch correction of capillary rheometry multiplies the apparent wall shear rate to obtain the corrected wall shear rate.
Because $\tau_{\mathrm{w}} = hG_0$ in the channel, differentiating \eqref{eq:wrms} with respect to $\tau_{\mathrm{w}}$ gives $\mathrm{d}\ln Q_0/\mathrm{d}\ln G_0 = 3\mathcal{R}_\eta - 2$, so the base-state pressure gradient measured at neighbouring flow rates determines $\mathcal{R}_\eta$ directly.
When the secant viscosity $\bst{\eta}(\gdot)$ decreases over the shear-stress range of the section, the resulting flattened profile carries the same flow rate with a steeper wall gradient, so $\mathcal{R}_\eta \ge 1$, as appendix~\ref{app:bounds} proves for both geometries.
The relative wall amplitude $\varepsilon \ll 1$ is the small parameter of the linear expansion.
Under the wall-viscosity approximation, the linear response is a function on the $(\Wo, \Del)$ plane, with $\Theta$, $\mathcal{R}_\eta$ and, for a non-separable closure, the ratio $\etacs/\bst{\eta}$ as parameters.

\section{Linear frequency response}\label{sec:linear}

We derive a linear constitutive response that applies to every model considered here and use it under the wall-viscosity approximation to obtain the frequency response of pulsatile conduit flow in closed form.
Linearizing the structure kinetics in \S\,\ref{sec:debye} reduces structural memory to a single-relaxation Debye filter, which \S\,\ref{sec:etastar} incorporates into the stress through an inelastic complex viscosity.
When shear breaks the structure down, this viscosity makes the stress lead the shear rate, and \S\,\ref{sec:memory} attributes this lead to the negative memory kernel of the time-domain response.
This viscosity depends on the model only through $(t_\lambda,\etatan,\etacs)$, as \S\,\ref{sec:degeneracy} establishes.
Models that share these three quantities at a given base shear rate have the same local linear stress response.

With the inelastic complex viscosity set to its wall value across the section, the velocity-profile problem has the form of the Newtonian pulsatile problem with an inelastic complex viscosity.
\S\,\ref{sec:response} derives the pressure--flow transfer function from the solution of this problem, as the ratio of normalized complex flow-rate and pressure-gradient amplitudes.
The normalization by $Q_0$ and $G_0$ introduces the characteristic viscosity $\eta_{\mathrm{N}}$, which \S\,\ref{sec:groups} obtains from the equilibrium flow curve sampled over the whole cross-section.
The transfer function therefore combines the characteristic viscosity $\eta_{\mathrm{N}}$ of the steady flow with the inelastic complex viscosity $\etax$ at the wall operating point.
When shear breaks the structure down, the amplitude of the transfer function never exceeds its zero-frequency value, with or without the wall-viscosity approximation.
This bound excludes resonant flow-rate enhancement.

\subsection{Linearized structure kinetics}\label{sec:debye}

The linear derivation at a material point uses four assumptions.
(i) The perturbation expansion requires a small relative shear-rate amplitude $\varepsilon_{\gdot}$, equal to $\varepsilon$ at the wall.
(ii) The relaxation time $t_\lambda$ is fixed at its local base-state value and sets the local $\Del$, with both equal to their wall values at $y=h$.
(iii) The stress is instantaneously viscous, as the closure in \eqref{eq:class} states.
(iv) Because structural diffusion and axial variation of the structure are neglected in \eqref{eq:class}, the structure at each position responds to the shear-rate history at that position.
Assumption (ii) holds at linear order because an oscillation of $t_\lambda$ modulates the relaxation rate at $O(\varepsilon)$ and contributes to the response only at $O(\varepsilon^2)$.

We write $\lambda=\bst{\lambda}+\lambda'$ and $\gdot=\gdot_0+\gdot'$, retaining terms of first order in the perturbations.
Linearization of \eqref{eq:class} gives the same first-order relaxation equation for every model.
The linearized equation is
\begin{equation}
  \frac{\mathrm{d}\lambda'}{\mathrm{d}t} = -\frac{1}{t_\lambda}\big(\lambda' - s\,\gdot'\big),
  \qquad
  t_\lambda = -\frac{1}{g_\lambda}\bigg|_0 > 0 .
  \label{eq:linkinetics}
\end{equation}
The complex amplitudes of the two perturbations are $\tilde{\lambda}$ and $\gtil$, with $\gtil$ defined in \eqref{eq:forcinggam}.
Substituting $\lambda' = \Real\!\left[\tilde{\lambda}\,\mathrm{e}^{\ii\omega t}\right]$ and $\gdot' = \Real\!\left[\gtil\,\mathrm{e}^{\ii\omega t}\right]$ into \eqref{eq:linkinetics} gives
\begin{equation}
  \tilde{\lambda} = \frac{s\,\gtil}{1 + \ii\,\Del} .
  \label{eq:debye}
\end{equation}
The factor $1/(1+\ii\Del)$ is the single-relaxation-time Debye filter.
The equilibrium structure $\lameq$ of the instantaneous shear rate oscillates with the amplitude $s\,\gtil$, and for $s\,\gtil \ne 0$ the filter is the ratio of the structure amplitude to that equilibrium amplitude.
The filter reduces the structure oscillation by the amplitude factor $1/\sqrt{1+\Del^2}$ and delays it by the phase lag $\arctan\Del$, both relative to the oscillation of $\lameq$.

The structure response falls into three regimes about the crossover $\Del = 1$, at which the forcing frequency $\omega$ equals the relaxation rate $1/t_\lambda$.
For $\Del \ll 1$ the response approaches the equilibrium-structure limit $\Del \to 0$, in which the structure follows its instantaneous equilibrium value $\lameq(\gdot)$ and the fluid responds as its GNF pair.
For $\Del \gg 1$ the response approaches the frozen-structure limit $\Del \to \infty$, in which the structure remains at its local base-state value $\bst{\lambda}$ and the fluid responds as a GNF with the local constant-structure viscosity.
At $\Del=O(1)$, the phase lag of $\lambda$ behind $\lameq(\gdot)$ produces a hysteresis loop in the $(\gdot,\lambda)$ plane.
A similar classification has been reported for the oscillatory Stokes layer and for oscillatory pipe flow \citep{mcardle2012stokes, pritchard2020thixotropic}.

\subsection{Inelastic complex viscosity}\label{sec:etastar}

Linearizing the stress $\tau = F(\lambda, \gdot)$ about the base state splits the stress oscillation into a frozen-structure contribution and a structure-mediated contribution,
\begin{equation}
  \tilde{\tau} = F_{\gdot}\,\gtil + F_\lambda\,\tilde{\lambda} .
  \label{eq:taulin}
\end{equation}
Substituting \eqref{eq:debye} into \eqref{eq:taulin} defines the inelastic structural complex viscosity $\etax(\omega)$, referred to throughout as the inelastic complex viscosity, through
\begin{equation}
  \tilde{\tau} = \Big[F_{\gdot} + F_\lambda\,\frac{s}{1+\ii\Del}\Big]\gtil
  \equiv \etax(\omega)\,\gtil .
  \label{eq:taulinear}
\end{equation}
With $\etacs = F_{\gdot}$ from \eqref{eq:threevisc} and $\Delta\eta = -F_\lambda s$ from \eqref{eq:deltaeta}, the inelastic complex viscosity takes its final form,
\begin{equation}
  \etax(\omega) = \etacs - \frac{\Delta\eta}{1 + \ii\,\Del} .
  \label{eq:etastar}
\end{equation}
In \eqref{eq:etastar}, $\etax$ is the constant-structure viscosity reduced by the part of the viscosity span $\Delta\eta$ that the Debye filter transmits at the forcing frequency.
Here, the inelastic complex viscosity $\etax(\omega)$ is defined about the sheared base state, whereas the conventional complex viscosity of small-amplitude oscillatory shear (SAOS) is defined about quiescent equilibrium.
In SAOS of a viscoelastic fluid, elastic stress relaxation can contribute to the phase difference between stress and shear rate.
In the models considered here, the stress depends only on the current values of $\lambda$ and $\gdot$, so the phase of $\etax$ arises solely from the delayed adjustment of the structure.
For an inelastic thixotropic fluid, $\etax(\omega)$ corresponds to the complex viscosity measured in parallel superposition rheometry \citep{booij1966influence, vermant1998orthogonal}, which superposes a small shear-rate oscillation in the direction of the steady shear.

Since $\etacs - \Delta\eta = \etatan$, the inelastic complex viscosity is also a weighted sum of the tangent and constant-structure viscosities,
\begin{equation}
  \etax(\omega) = \frac{1}{1+\ii\,\Del}\,\etatan + \frac{\ii\,\Del}{1+\ii\,\Del}\,\etacs ,
  \label{eq:interp}
\end{equation}
in which the Debye filter in \eqref{eq:debye} weights $\etatan$ and its complement weights $\etacs$.
In the limit $\Del \to 0$, the structure follows its equilibrium value and $\etax \to \etatan$, the local slope of the steady flow curve.
The same low-frequency limit has been derived for the parallel superposition viscosity of a simple fluid \citep{pipkin1968small}.
In the limit $\Del \to \infty$, the structure is frozen and $\etax \to \etacs$.
Both limiting viscosities are real, so the phase of $\etax$ vanishes in both limits.
Between these limits, the two weights of \eqref{eq:interp} still sum to one but are complex.
The Debye filter therefore interpolates $\etax$ in frequency between the two real limits, and the complex weights produce a stress component out of phase with the shear rate.
The magnitude $|\etax|$ rises monotonically from the tangent viscosity to the constant-structure viscosity,
\begin{subequations}\label{eq:sandwich}
  \begin{equation}
    \frac{|\etax|}{\etacs} = \sqrt{1 - \frac{\Theta(2-\Theta)}{1+\Del^2}},
  \end{equation}
  \begin{equation}
    \etatan \le |\etax(\omega)| \le \etacs .
  \end{equation}
\end{subequations}

\begin{figure}
  \centering
  \includegraphics[width=\textwidth]{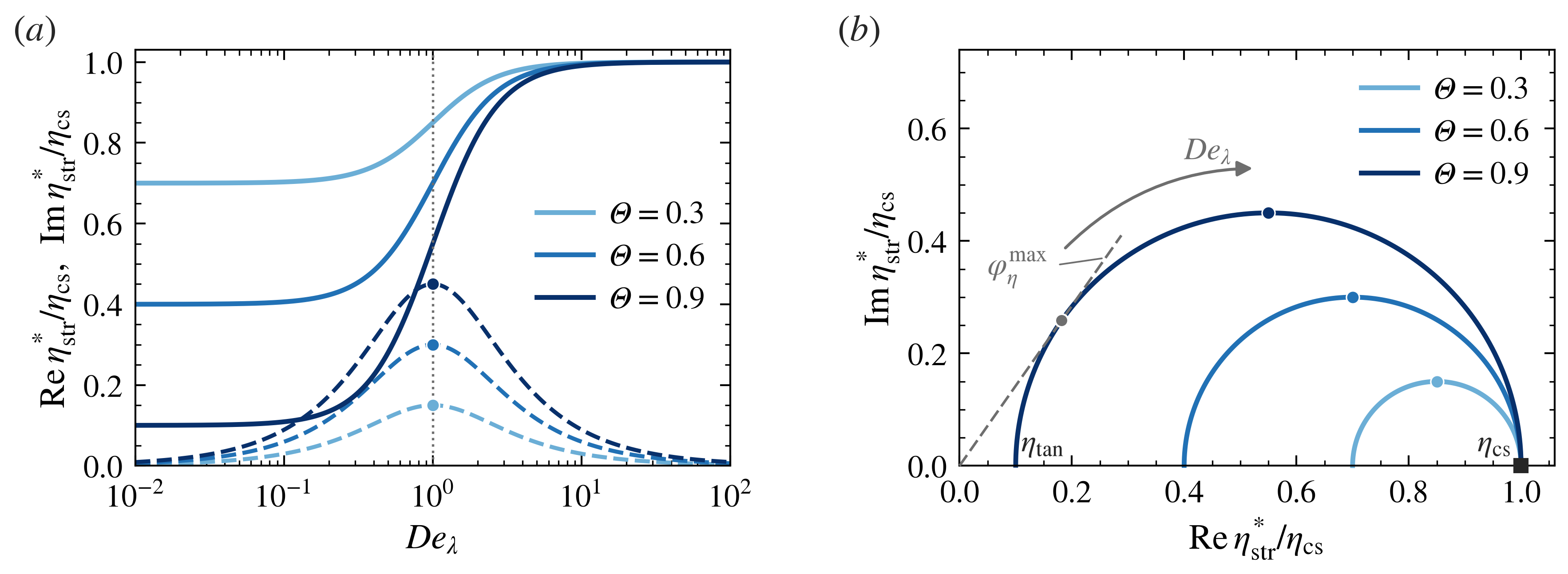}
  \caption{\label{fig:etastar}
    Inelastic complex viscosity $\etax = \etacs - \Delta\eta/(1+\ii\Del)$ for $\Theta = 0.3, 0.6, 0.9$.
    (\textit{a}) $\Real\,\etax$ (solid) and $\Imag\,\etax$ (dashed) against $\Del$, with markers at the maxima of $\Imag\,\etax$ and the dotted line at $\Del = 1$.
    (\textit{b}) Cole--Cole locus, with the same maxima marked and the arrow in the direction of increasing $\Del$.
    The dashed ray is the tangent from the origin to the $\Theta = 0.9$ arc, at the angle $\varphi_{\eta}^{\max}$ to the real axis, with its point of tangency marked.}
\end{figure}

Figure~\ref{fig:etastar}(\textit{a}) shows the real and imaginary components of $\etax$ against $\Del$.
The real part $\Real\,\etax$ is the coefficient of the stress in phase with the shear rate and rises from $\etatan$ to $\etacs$ as $\Del$ grows.
It sets the cycle-averaged dissipation rate of the perturbation, $\ave{\tau'\gdot'} = \thalf\Real\,\etax\,|\gtil|^2 > 0$, with $\ave{\cdot}$ the cycle average.
The imaginary part $\Imag\,\etax = \Delta\eta\,\Del/(1+\Del^{2})$ sets the stress component that is $\upi/2$ out of phase with the shear rate.
It arises from the structure lag, peaks at $\Delta\eta/2$ when $\Del=1$ and vanishes in both limits.
For $\Delta\eta > 0$ it is positive, so the stress leads the shear rate by the constitutive phase $\varphi_{\eta} \equiv \arg\etax$.

Figure~\ref{fig:etastar}(\textit{b}) plots $\Imag\,\etax$ against $\Real\,\etax$ in the complex plane, with frequency as the parameter along the curve.
Eliminating $\Del$ between the two components leaves a semicircular Cole--Cole locus,
\begin{equation}
  \Big(\frac{\Real\,\etax}{\etacs} - 1 + \frac{\Theta}{2}\Big)^{2}
  + \Big(\frac{\Imag\,\etax}{\etacs}\Big)^{2}
  = \Big(\frac{\Theta}{2}\Big)^{2} .
  \label{eq:colecole}
\end{equation}
The endpoints on the real axis are the tangent viscosity $\etatan$ at low frequency and the constant-structure viscosity $\etacs$ at high frequency.
The apex occurs at $\Del = 1$, where $\Imag\,\etax$ is largest, and the normalized diameter of the locus is $\Theta$.
The dashed tangent from the origin is inclined to the real axis at the angle $\varphi_{\eta}^{\max}=\max_{\Del}\arg\etax$, the largest phase lead of the stress perturbation over the shear-rate perturbation in \eqref{eq:taulinear}.
The locus is the path of the interpolation \eqref{eq:interp} in the complex plane, and for $\Delta\eta \ne 0$ its normalized form $(\etax-\etatan)/\Delta\eta = \ii\Del/(1+\ii\Del)$ traces the same semicircle for every model considered here.

\begin{figure}
  \centering
  \includegraphics[width=0.48\textwidth]{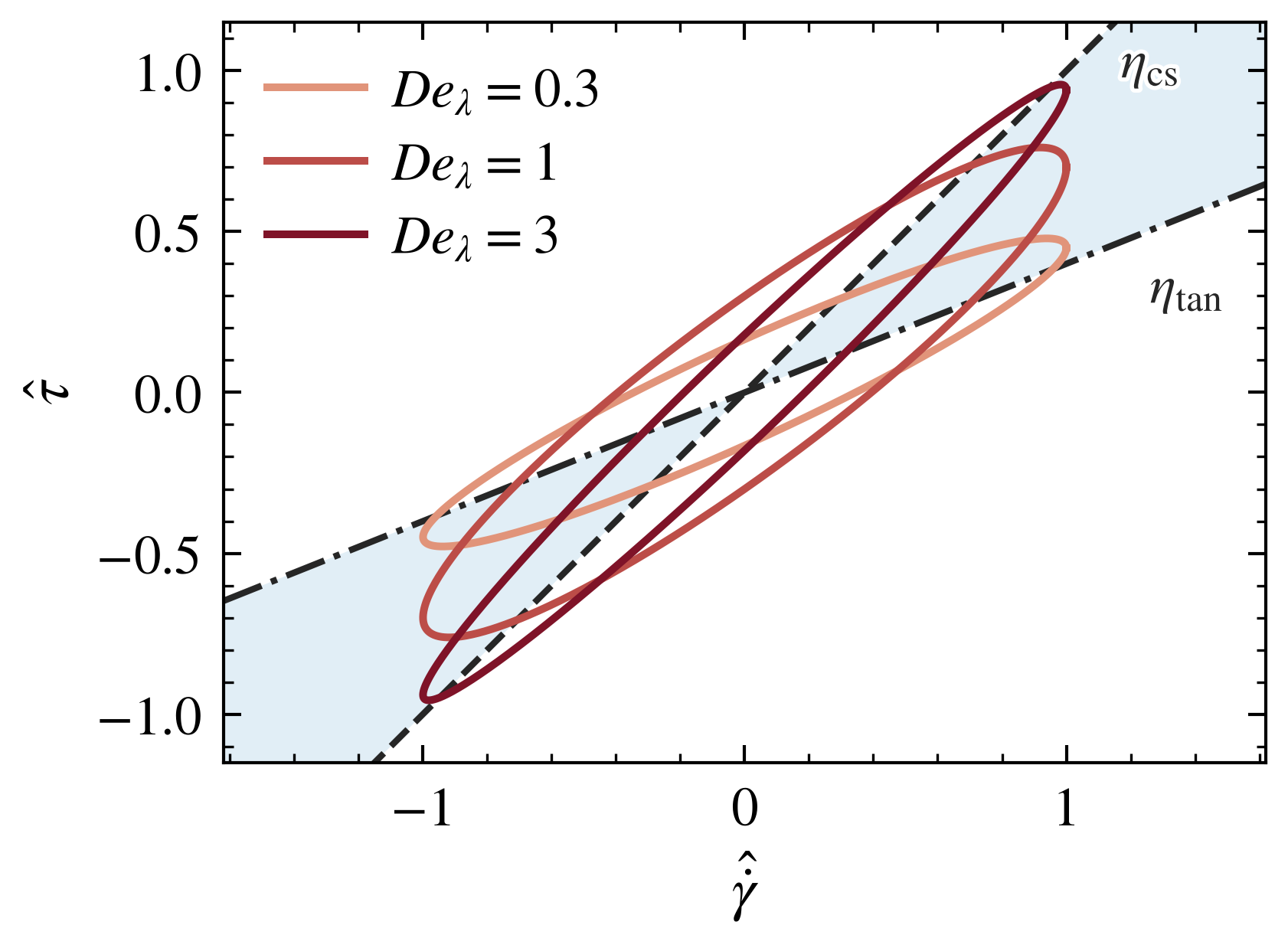}
  \caption{\label{fig:loops}
    Linear response loops for $\Theta=0.6$ in the plane of the normalized perturbations $\hat{\gdot}=\gdot'/(\varepsilon_{\gdot}\gdot_0)$ and $\hat{\tau}=\tau'/(\varepsilon_{\gdot}\gdot_0\etacs)$.
    The two lines have the limiting slopes of figure~\ref{fig:flowcurve}(\textit{a}), and the region between them is shaded.}
\end{figure}

Figure~\ref{fig:loops} plots the linear response \eqref{eq:taulinear} as closed loops in the $(\gdot, \tau)$ plane of the flow curve for three values of $\Del$, with the time origin at the local shear-rate maximum.
The normalized coordinates are $\hat{\gdot} \equiv \gdot'/(\varepsilon_{\gdot}\gdot_0) = \cos\omega t$ and $\hat{\tau} \equiv \tau'/(\varepsilon_{\gdot}\gdot_0\etacs) = \Real\!\left[(\etax/\etacs)\,\mathrm{e}^{\ii\omega t}\right]$.
At each value of $\Del$, the loop is an ellipse, the Lissajous representation of the response.
The tips of the loop lie at $\hat{\gdot} = \pm 1$, on the line through the origin whose slope is $\Real\,\etax/\etacs$.
As $\Del$ increases, this slope rises from $1-\Theta$, the slope of the tangent line, to $1$, the slope of the constant-structure line.
In the two limits $\Del \rightarrow 0$ and $\Del \rightarrow \infty$, the out-of-phase component $\Imag\,\etax$ vanishes and the ellipse collapses onto the corresponding limiting line.
The thixotropy strength $\Theta$ therefore sets the range between the two limiting slopes, while $\Del$ determines the slope within that range.
The loop crosses the $\hat{\tau}$ axis at $\hat{\tau} = \pm\,\Imag\,\etax/\etacs$, so its opening at $\hat{\gdot} = 0$ is $2\,\Imag\,\etax/\etacs = 2\Theta\Del/(1+\Del^2)$ and reaches its maximum value $\Theta$ at $\Del = 1$.

Because the structure lags its equilibrium value $\lameq(\gdot)$, the fluid is more structured at a given shear rate during the increasing part of the cycle than during the decreasing part.
At the same shear rate, the greater degree of structure produces a higher stress during the increasing part of the cycle.
This difference between the two parts of the cycle advances the stress relative to the shear rate.
Because $\Imag\,\etax > 0$, the loop is traversed clockwise, and the direction reverses on the antithixotropic branch $\Delta\eta < 0$.

\begin{figure}
  \centering
  \includegraphics[width=0.48\textwidth]{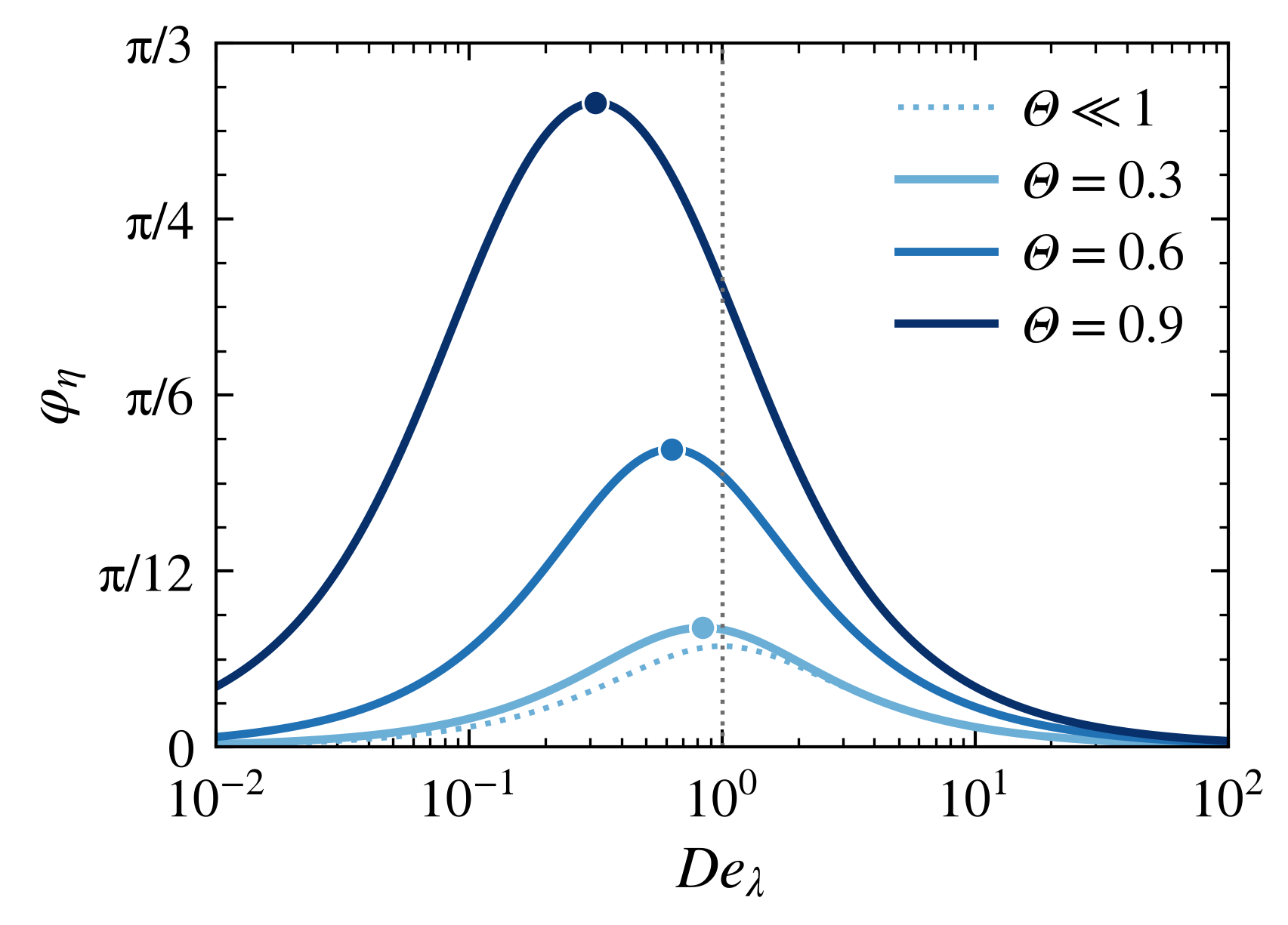}
  \caption{\label{fig:phaseqs}
    Constitutive phase $\varphi_{\eta} = \arg\etax$, \eqref{eq:phiexact}, for $\Theta = 0.3, 0.6, 0.9$.
    Markers denote the peak \eqref{eq:phipeak}, the dotted curve the small-$\Theta$ form $\Theta\,\Del/(1+\Del^{2})$ at $\Theta = 0.3$, and the vertical line $\Del = 1$.}
\end{figure}

Figure~\ref{fig:phaseqs} plots the constitutive phase $\varphi_{\eta}$ against $\Del$.
By \eqref{eq:etastar}, it satisfies
\begin{subequations}\label{eq:phiexact}
  \begin{equation}
    \varphi_{\eta} = \arg\etax(\omega),
  \end{equation}
  \begin{equation}
    \tan\varphi_{\eta}
    = \frac{\Theta\,\Del}{1+\Del^2-\Theta}.
  \end{equation}
\end{subequations}
Maximizing $\varphi_{\eta}$ over $\Del$ locates the peak and sets its height,
\begin{subequations}\label{eq:phipeak}
  \begin{equation}
    \Del^{\mathrm{peak}} = \sqrt{1-\Theta},
  \end{equation}
  \begin{equation}
    \sin\varphi_{\eta}^{\max} = \frac{\Theta}{2-\Theta} .
  \end{equation}
\end{subequations}
At small $\Theta$, the phase reduces to the band-pass form $\varphi_{\eta} \approx \Theta\,\Del/(1+\Del^{2})$, whose peak is $\Theta/2$ at $\Del=1$ to leading order.
Because $\Real\,\etax$ increases with $\Del$, the phase maximum occurs at $\Del^{\mathrm{peak}}=\sqrt{1-\Theta}<1$, before $\Imag\,\etax$ reaches its maximum at $\Del=1$.
In figure~\ref{fig:etastar}(\textit{b}), the ray from the origin at angle $\varphi_{\eta}^{\max}$ to the real axis is tangent to the Cole--Cole locus at $\Del=\Del^{\mathrm{peak}}$.

\subsection{Structural memory in the time domain}\label{sec:memory}

In the time domain, the inelastic complex viscosity $\etax$ of \eqref{eq:etastar} expresses the stress perturbation as a fading memory of the shear-rate history,
\begin{equation}
  \tau'(t) = \etacs\,\gdot'(t) - \frac{\Delta\eta}{t_\lambda}\int_{-\infty}^{t} \mathrm{e}^{-(t-t_1)/t_\lambda}\,\gdot'(t_1)\,\mathrm{d}t_1 .
  \label{eq:memory}
\end{equation}
The first term is the constant-structure response to the present shear rate.
The second term is the contribution $F_\lambda\,\lambda'$ of the structure perturbation.
Its kernel $-(\Delta\eta/t_\lambda)\,\mathrm{e}^{-(t-t_1)/t_\lambda}$ is the weight of an earlier shear rate and decays exponentially over $t_\lambda$.
The kernel integrates to $-\Delta\eta$, so a shear-rate change held for a time long compared with $t_\lambda$ changes the stress by $\etatan$ per unit shear rate.
Over an oscillation much faster than $t_\lambda$ the kernel integral averages to zero, and the stress responds with $\etacs$.
The memory kernel thus produces the interpolation \eqref{eq:interp} in the time domain.

The sign of the kernel distinguishes structural memory from elastic memory.
For $\Delta\eta > 0$ the kernel is negative because a past rise in shear rate has broken down structure, which lowers the present stress.
The memory term subtracts a delayed fraction of the shear-rate oscillation.
Subtracting a lagging component advances the phase of the stress, so that $\Imag\,\etax > 0$.
By contrast, a Maxwell element weights the past shear rates by its positive relaxation modulus, so its stress is a delayed average of the shear rate and lags it.

Referred to the strain, the phase lead of the stress appears as a negative storage modulus.
Oscillatory rheometry defines the storage modulus as the coefficient of the stress component in phase with the strain, here the time integral of $\gdot'$.
About the sheared base state this coefficient is $-\omega\,\Imag\,\etax = -(\Delta\eta/t_\lambda)\,\Del^2/(1+\Del^2)$, called here the differential storage modulus.
For $\Delta\eta > 0$ it is negative at every frequency, and the phase angle between stress and strain exceeds $\upi/2$, while the dissipation rate of the perturbation remains positive.
At high frequency the structure perturbation is proportional to the strain with the coefficient $s/t_\lambda$, which is negative for the thixotropic sign $s < 0$.
The modulus tends to $F_\lambda\,s/t_\lambda = -\Delta\eta/t_\lambda$.
An increase in strain therefore lowers the stress, whereas in a spring it raises the stress.
In the models considered here the stress is instantaneously viscous, so no elastic energy is stored and the negative sign expresses the phase lead of the stress alone.
For oscillation about rest, a phase shift of the stress without elasticity has been derived for fluids with a time-dependent viscosity \citep{harris1967continuum, shadrina1978shear}.

In parallel superposition experiments on viscoelastic solutions, phase angles between stress and strain above $\upi/2$ have been reported \citep{booij1966influence, vermant1998orthogonal}.
\citet{burgeson2026explanation} suggest that such reports may arise from the steady shear component left in the Fourier analysis.
The differential storage modulus is defined on the perturbation about the base state and contains no steady component, so its negative sign does not arise from such a component.
\citet{vermant1998orthogonal} attribute the phase angles above $\upi/2$ to the change of the relaxation spectrum with shear rate.
A negative storage modulus at low frequency has also been derived for models of wormlike micellar solutions that couple a viscoelastic stress to fluidity kinetics \citep{anderson2006oscillation}.
For $\Delta\eta > 0$, the models considered here give a phase angle above $\upi/2$ from the structure lag alone, without elastic stress.

Under imposed stress a structure perturbation relaxes at the rate $(1-\Theta)/t_\lambda$, which for $\Theta > 0$ is slower than the rate $1/t_\lambda$ under imposed shear rate.
At fixed stress the perturbation satisfies $\tau' = 0$, and solving the time-domain form of \eqref{eq:taulin} for $\gdot'$ then gives $\gdot' = -(F_\lambda/\etacs)\,\lambda'$.
For $F_\lambda > 0$ an excess of structure lowers the shear rate.
For $s < 0$ the lower shear rate raises the equilibrium structure by $s\,\gdot' = \Theta\,\lambda'$, a fraction $\Theta$ of the perturbation.
Substituting this shear rate into \eqref{eq:linkinetics} gives $\mathrm{d}\lambda'/\mathrm{d}t = -(1-\Theta)\,\lambda'/t_\lambda$.
The rate $(1-\Theta)/t_\lambda$ equals $\etatan/(\etacs\,t_\lambda)$, so for $\etacs > 0$ a homogeneous base state is linearly stable under imposed stress if and only if $\etatan > 0$.
The same criterion has been reported for inertialess pipe flow of a thixotropic fluid without structure diffusion \citep{billingham1993laminar}.
In that flow, the branch of a non-monotonic equilibrium flow curve with negative slope is unstable at constant pressure gradient.

The inelastic complex viscosity $\etax$ contains both rates, $1/t_\lambda$ at fixed shear rate and $(1-\Theta)/t_\lambda$ at fixed stress.
Substituting $\etacs = \etatan/(1-\Theta)$ into \eqref{eq:interp} gives the inelastic complex viscosity in the Jeffreys form \citep{hinch2021oldroyd},
\begin{equation}
  \etax = \etatan\,\frac{1 + \ii\,\Del/(1-\Theta)}{1 + \ii\,\Del} .
  \label{eq:jeffreys}
\end{equation}
The denominator contains the relaxation time $t_\lambda$, over which the stress relaxes at fixed shear rate.
The numerator contains the retardation time $t_\lambda/(1-\Theta)$, over which the shear rate relaxes at fixed stress.
In a Jeffreys fluid with positive solvent and polymer viscosities the retardation time is the shorter and the storage modulus is positive.
The Oldroyd-B fluid is of this kind in small-amplitude shear, with the ratio of the retardation to the relaxation time equal to its solvent-to-total viscosity ratio.
For $\etax$ the ratio is $1/(1-\Theta)$, which exceeds one for $\Delta\eta > 0$.
The longer retardation time is equivalent to $\Imag\,\etax > 0$ and to the negative differential storage modulus.

\subsection{Tangent-plane degeneracy}\label{sec:degeneracy}

Each model is defined by two surfaces over the $(\lambda, \gdot)$ plane: the kinetics $g(\lambda, \gdot)$ and the closure $F(\lambda, \gdot)$.
At a base state, the slopes of their tangent planes are the four derivatives $g_\lambda$, $g_{\gdot}$, $F_\lambda$ and $F_{\gdot}$.
Models with the same $(t_\lambda,\etatan,\etacs)$ at a common base shear rate have the same local linear stress response, although $g_{\gdot}$ and $F_\lambda$ need not agree.
We call this non-uniqueness tangent-plane degeneracy.

The structure amplitude $\tilde{\lambda}$ in \eqref{eq:debye} and the inelastic complex viscosity $\etax$ in \eqref{eq:etastar} depend on the model only through these derivatives.
Second derivatives of $g$ and $F$ first enter at $O(\varepsilon^2)$ through products of two perturbations, and a derivative of any higher order first enters at the power of $\varepsilon$ equal to that order.
The inelastic complex viscosity \eqref{eq:etastar} contains the four derivatives only through three combinations: the relaxation time $t_\lambda = -1/g_\lambda$, the constant-structure viscosity $\etacs = F_{\gdot}$ and the viscosity span $\Delta\eta = -F_\lambda s$ defined in \eqref{eq:deltaeta}, where $s = -g_{\gdot}/g_\lambda$ by \eqref{eq:sdef}.
The three combinations can be written as $(t_\lambda,\etatan,\etacs)$ using $\etatan=\etacs-\Delta\eta$.
Although the structure amplitude $\tilde{\lambda}$ in \eqref{eq:debye} depends separately on $s$, the stress depends on $s$ and $F_\lambda$ only through their product $F_\lambda s=-\Delta\eta$.
Stress data therefore cannot determine $s$ and $F_\lambda$ separately.
Replacing $\lambda$ by a smooth function $\lambda_{\mathrm{new}}(\lambda)$ with $\mathrm{d}\lambda_{\mathrm{new}}/\mathrm{d}\lambda > 0$ at the base state leaves the stress unchanged but multiplies $s$ by that derivative and divides $F_\lambda$ by it.
The same holds even for a function that retains the end values 0 and 1, so prescribing these end values does not fix $s$ or $F_\lambda$.

At a selected base shear rate $\gdot_0$, the Moore model can reproduce any $(t_\lambda, \etatan, \etacs)$ satisfying $t_\lambda>0$ and $0<\etatan\leq\etacs$.
For any base structure in the range $0<\bst{\lambda}<1-\Theta$, the two viscosity relations \eqref{eq:tangentclosed} set positive viscosity parameters, and the kinetics \eqref{eq:tlam} set the rate constants.
Any linear stress prediction obtained from \eqref{eq:etastar} is therefore identical for the Moore model and for any other model considered here that has the same three values.
Conversely, measurements of the linear stress response at one base state can determine at most these three values and cannot determine the functional forms of $g$ and $F$.
When $\Theta=0$, the span $\Delta\eta$ vanishes and removes $t_\lambda$ from \eqref{eq:etastar}, so linear stress data then determine fewer than three quantities.

Two models produce the same linear pressure--flow response under the wall-viscosity approximation when they share the three quantities and the base-state pair $(\bst{\eta}, \eta_{\mathrm{N}})$.
At a given mean flow rate the base-state pair $(\bst{\eta}, \eta_{\mathrm{N}})$ fixes the base-state pressure gradient $G_0$ and the wall shear rate $\gw$, against which the relative amplitudes $\tilde{G}/G_0$ and $\varepsilon_{\gdot}^{\mathrm{w}}$ are measured.
A separable closure guarantees the equality $\bst{\eta}=\etacs$ derived in \S\,\ref{sec:model}, so for such a closure the three quantities fix $\bst{\eta}$.
For a separable closure, the ratio $\etacs/\etatan=1/(1-\Theta)$ is the ratio of the steady flow curve's secant slope $\bst{\eta}=\etacs$ to its tangent slope $\etatan$ at the same base state.
The three quantities do not fix $\eta_{\mathrm{N}}$, which depends on the equilibrium flow curve at every stress between the centreline and the wall.

Table~\ref{tab:dictionary} evaluates the linear-response quantities for representative kinetics and closures.
A yield stress, a power-law closure or stress-driven kinetics evaluated at $\tau=F(\lambda,\gdot)$ change the four entries in the corresponding row.
The local response retains \eqref{eq:etastar} with $t_\lambda$, $s$, $\etacs$ and $\Delta\eta$ re-evaluated.

The power-law breakdown row gives a concrete example of the degeneracy.
Holding $(\bst{\lambda},t_\lambda)$ fixed by recalibrating $k_{\mathrm{a}}$ and $k_{\mathrm{d}}$ multiplies both $s$ and $\Delta\eta$ by the breakdown exponent $m$.
The measured span therefore depends on $m$ and $\eta_0-\eta_\infty$ only through their product, and setting $\eta_\infty=\etacs-\Delta\eta/[m(1-\bst{\lambda})]$ keeps $\etacs$ and $\Theta$ at their measured values.
Values of $\Theta$ and $t_\lambda$ measured at one base state fit $m = 1$ with a large viscosity ratio $\eta_{\mathrm{r}}$ as well as $m > 1$ with a smaller one.
At fixed $\eta_0$, $\eta_\infty$ and $\bst{\lambda}$, $\Theta$ increases in proportion to $m$ and can reach the monotonicity boundary $\Theta=1$ of \S\,\ref{sec:model}.
The Moore case $m=1$ cannot reach this boundary, because its maximum $\Theta_{\max}$ in \eqref{eq:Theta} lies below unity.

\begin{table}
  \small
  \renewcommand{\arraystretch}{1.45}
  \centering
  \resizebox{\textwidth}{!}{%
    \begin{tabular}{p{3.6cm}p{2.1cm}p{2.4cm}p{1.7cm}p{3.6cm}}
      Model & $t_\lambda$                                                                                                                                  & $s$ & $\etacs$ & $\Delta\eta$ \\
      \midrule
      Moore \newline
      $g = k_{\mathrm{a}}(1-\lambda) - k_{\mathrm{d}}\gdot\lambda$ \newline
      $F = \eta(\lambda)\gdot$, $\eta$ linear
            & $\dfrac{1}{k_{\mathrm{a}} + k_{\mathrm{d}}\gdot_0}$
            & $-\dfrac{\bst{\lambda}(1-\bst{\lambda})}{\gdot_0}$
            & $\bst{\eta}$
            & $(\eta_0-\eta_\infty)\bst{\lambda}(1-\bst{\lambda})$                                                                                                                         \\
      Illustrative power-law breakdown \newline
      $g = k_{\mathrm{a}}(1-\lambda) - k_{\mathrm{d}}\gdot^m\lambda$ \newline
      $F = \eta(\lambda)\gdot$, $\eta$ linear
            & $\dfrac{1}{k_{\mathrm{a}} + k_{\mathrm{d}}\gdot_0^{\,m}}$
            & $-\,m\,\dfrac{\bst{\lambda}(1-\bst{\lambda})}{\gdot_0}$
            & $\bst{\eta}$
            & $m(\eta_0-\eta_\infty)\bst{\lambda}(1-\bst{\lambda})$                                                                                                                        \\
      Hou\v{s}ka-type \newline
      arbitrary $g$ \newline
      $F = \tau_{\mathrm{y}}(\lambda) + K(\lambda)\gdot^{\,n_{\mathrm{p}}}$
            & $-\dfrac{1}{g_\lambda}$
            & $-\dfrac{g_{\gdot}}{g_\lambda}$
            & $n_{\mathrm{p}}K(\bst{\lambda})\gdot_0^{\,n_{\mathrm{p}}-1}$
            & $-\left[\dfrac{\mathrm{d}\tau_{\mathrm{y}}}{\mathrm{d}\lambda} + \dfrac{\mathrm{d}K}{\mathrm{d}\lambda}\,\gdot_0^{\,n_{\mathrm{p}}}\right]s$                                 \\
      Stress-controlled breakdown \newline
      $g = \hat{g}(\lambda,\tau)$ \newline
      arbitrary $F$
            & $\dfrac{-1}{\hat{g}_\lambda + \hat{g}_\tau F_\lambda}$
            & $\dfrac{-\hat{g}_\tau F_{\gdot}}{\hat{g}_\lambda + \hat{g}_\tau F_\lambda}$
            & $F_{\gdot}$
            & $-F_\lambda s$                                                                                                                                                               \\
    \end{tabular}
  }
  \caption{\label{tab:dictionary}
    Linear-response quantities for four representative models of the kinetics $g$ and closure $F$.
    The rows are the Moore model \citep{moore1959rheology}, an illustrative power-law breakdown \citep{joshi2024perspective}, a Hou\v{s}ka-type closure \citep{pritchard2020thixotropic, ahmadpour2013exact} and a stress-controlled breakdown \citep{larson2019review, mewis2009thixotropy}.
    All derivatives are evaluated at the base state.
    Overbars and the subscript $0$ denote base-state quantities.
    The expressions assume $\gdot > 0$ and $\tau > 0$.
    In the power-law breakdown row $m$ is the breakdown exponent.
    In the Hou\v{s}ka-type row $\tau_{\mathrm{y}}(\lambda)$ is the structure-dependent yield stress, $K(\lambda)$ is the structure-dependent consistency and $n_{\mathrm{p}}$ is the power-law index.
    In the stress-controlled breakdown row, $\hat{g}(\lambda,\tau)$ is the stress-driven kinetic function, with $\hat{g}_\lambda\equiv\partial\hat{g}/\partial\lambda$ and $\hat{g}_\tau\equiv\partial\hat{g}/\partial\tau$.}
\end{table}

\subsection{Pressure--flow response}\label{sec:response}

At a given base flow and under the wall-viscosity approximation, the pressure--flow response depends on the constitutive model only through the inelastic complex viscosity $\etax(\omega)$ and on unsteady inertia through $\Wo$.
The quasi-steady limit $\Wo \to 0$ of this response isolates the phase of $\etax$ at the wall.
At finite $\Wo$, the velocity-profile solution also includes inertia and determines the conduit transfer function.

\subsubsection{Quasi-steady phase}

The quasi-steady limit $\Wo \to 0$ at fixed $\Del$ isolates the phase caused by structural memory.
The pressure--flow phase is the phase of the pressure-gradient perturbation relative to the flow-rate perturbation.
In this limit, a GNF has zero pressure--flow phase.

Averaging the momentum equation \eqref{eq:momentum} over the cross-section gives the mean momentum balance of fully developed conduit flow,
\begin{equation}
  -\frac{\partial p}{\partial x}
  = \rho\,\frac{\partial u_{\mathrm{m}}}{\partial t}
  + \frac{\tau_{\mathrm{w}}(t)}{h} .
  \label{eq:mom}
\end{equation}
Here $u_{\mathrm{m}}$ is the cross-section mean velocity, and the inertia term $\rho\,\partial u_{\mathrm{m}}/\partial t$ leads the flow-rate perturbation by $\upi/2$.
Only the wall-stress term depends on the constitutive response.
The inertia term is of order $\Wo^2$ relative to the wall-stress term and becomes negligible as $\Wo\to 0$.
The pressure-gradient perturbation is then in phase with the wall-stress perturbation.
Under the wall-viscosity approximation, the quasi-steady velocity perturbation has a parabolic profile, so the wall-shear-rate perturbation is also in phase with the flow-rate perturbation.
Consequently, the pressure--flow phase equals the phase of the wall-stress perturbation relative to the wall-shear-rate perturbation.
By $\tilde{\tau}_{\mathrm{w}} = \etax\gtil_{\mathrm{w}}$, this phase is the constitutive phase $\varphi_{\eta}$ of \eqref{eq:phiexact}, evaluated at the wall operating point.

In this quasi-steady limit, the stress lead makes the flow rate lag the pressure gradient, as in pressure-driven oscillatory thixotropic pipe flow \citep{pritchard2020thixotropic}.
At finite $\Wo$, the inertia term and the change in the oscillatory velocity profile also contribute to the pressure--flow phase.
Without inertia, the flow-rate amplitude at a given pressure-gradient amplitude is inversely proportional to the harmonic mean of the local inelastic complex viscosity $\etax$ across the section, weighted by $3y^{2}/h^{3}$.
The pressure--flow phase can then differ from the constitutive phase at the wall if $\arg\etax$ varies across the section.

\subsubsection{Complex Womersley number and transfer function}

Applying the linearized constitutive relation at each transverse position $y$ gives an inelastic complex viscosity $\etax(y,\omega)$ evaluated at the local base state.
The perturbation momentum equation is then
\begin{equation}
  \ii\rho\omega\,\tilde{u}(y) = \tilde{G}
  + \frac{\mathrm{d}}{\mathrm{d}y}\!\left[\etax(y,\omega)\,\frac{\mathrm{d}\tilde{u}}{\mathrm{d}y}\right] .
  \label{eq:ylocal}
\end{equation}
Here $\tilde{u}(y)$ is the complex amplitude of the velocity perturbation and the no-slip condition is $\tilde{u}(\pm h) = 0$.
For a specified base flow, $\etax(y,\omega)$ is known and \eqref{eq:ylocal} is a linear boundary-value problem for $\tilde{u}(y)$, which we call the $y$-resolved problem.
Under the wall-viscosity approximation, $\etax(y,\omega)$ is replaced by its wall value, $\etax(y,\omega)\approx\etax(\omega)$, giving the equation
\begin{equation}
  \ii\rho\omega\,\tilde{u}(y) = \tilde{G}
  + \etax(\omega)\,\frac{\mathrm{d}^2\tilde{u}}{\mathrm{d}y^2} .
  \label{eq:fluctmom}
\end{equation}
With the constant coefficient $\etax(\omega)$, the classical Newtonian pulsatile solution \citep{haddad2010pulsating} applies with the complex Womersley number
\begin{equation}
\Wo^{*}(\omega) \equiv h\sqrt{\frac{\rho\omega}{\etax(\omega)}}
= \Wo\sqrt{\frac{\eta_{\mathrm{N}}}{\etax(\omega)}} .
\label{eq:wostar}
\end{equation}
The same substitution applies to any linear constitutive model that can be represented by a frequency-dependent complex viscosity, including the Oldroyd-B fluid \citep{fan2026analytical}.
In the present work, $\etax$ is determined by the structure kinetics and satisfies the bound \eqref{eq:sandwich}.

The velocity profile satisfying \eqref{eq:fluctmom} is
\begin{equation}
\tilde{u}(y) = \frac{\tilde{G}}{\ii\rho\omega}
\left[1 - \frac{\cosh(z\,y/h)}{\cosh z}\right] .
\label{eq:profile}
\end{equation}
Here, $z$ is defined in terms of $\Wo^{*}$ by
\begin{equation}
z \equiv \sqrt{\ii}\,\Wo\sqrt{\frac{\eta_{\mathrm{N}}}{\etax(\omega)}}
= \sqrt{\ii}\,\Wo^{*} .
\label{eq:zdef}
\end{equation}
The magnitude of $z$ compares $h$ with the length $\sqrt{2|\etax|/(\rho\omega)}$, which is the oscillatory boundary-layer thickness when $\etax$ is real.
For complex $\etax$, the exponential decay length is $h/\Real z$.
Integrating the velocity profile across the section gives $\tilde{Q}$, and after normalization, the dimensionless pressure--flow transfer function is
\begin{equation}
\Psi \equiv \frac{\tilde{Q}/Q_0}{\tilde{G}/G_0}
= \frac{3}{\ii\,\Wo^{2}}\left(1 - \frac{\tanh z}{z}\right),
\label{eq:transfer}
\end{equation}
where the mean-flow relation $Q_0=2G_0h^3/(3\eta_{\mathrm{N}})$ follows from the definition of $\eta_{\mathrm{N}}$.

For a given geometry and a monotonically increasing equilibrium flow curve, the mean-flow relation determines $G_0$ from $Q_0$ and $Q_0$ from $G_0$.
At linear order the same transfer function gives $\tilde{Q}/Q_0=\Psi\,\tilde{G}/G_0$ under pressure-gradient control and $\tilde{G}/G_0=\Psi^{-1}\tilde{Q}/Q_0$ under flow-rate control.
The corresponding amplitude ratios are reciprocal, and the phases have opposite signs when each is measured relative to its forcing.
With the flow rate as the phase reference, the pressure--flow phase is $-\arg\Psi$.
At nonlinear order the two types of control differ, because the prescribed variable remains sinusoidal, whereas products of perturbations add a mean shift and harmonics to the response variable.

The velocity profile also determines the complex ratio between the normalized wall-shear-rate and flow-rate perturbations,
\begin{equation}
  \frac{\gtil_{\mathrm{w}}/\gw}{\tilde{Q}/Q_0}
  = \frac{z^{2}\tanh z}
  {3\,\mathcal{R}_\eta\,\bigl(z-\tanh z\bigr)} .
  \label{eq:epsconv}
\end{equation}
The magnitude of this ratio, $\varepsilon_{\gdot}^{\mathrm{w}}/\varepsilon_Q$, converts the imposed flow-rate amplitude into the wall amplitude used in the local constitutive theory.
Its argument is the phase of the wall shear rate relative to the flow rate.
Under the wall-viscosity approximation, the quasi-steady ratio reduces to $1/\mathcal{R}_\eta$ in both geometries.
At high $\Wo$, the ratio is asymptotic to $z/(3\mathcal{R}_\eta)$, so its magnitude increases as the velocity gradient becomes concentrated within the thin oscillatory Stokes layer near the wall.

The frequency-dependent inelastic complex viscosity $\etax(\omega)$ enters \eqref{eq:transfer} only through $z$, while the prefactor $3/(\ii\,\Wo^{2})$ contains the real Womersley number based on $\eta_{\mathrm{N}}$.
Because $\etax/\etacs$ depends only on $\Theta$ and $\Del$, the remaining base-state dependence of $z$ is the ratio $\eta_{\mathrm{N}}/\etacs$, which equals $\mathcal{R}_\eta$ for a separable closure.
Where $\mathcal{R}_\eta$ enters through $z$ below, a non-separable closure replaces it by $\eta_{\mathrm{N}}/\etacs$.
As $\Wo \to 0$ at fixed $\Del$, the transfer function $\Psi$ tends to $\eta_{\mathrm{N}}/\etax$, a response that is independent of the geometry.
As $\Wo \to \infty$, $\etax$ drops out and $\Psi$ approaches the inertial prefactor $3/(\ii\,\Wo^{2})$.

Under the wall-viscosity approximation, the quasi-steady limit for the GNF pair is $\Psi \to \eta_{\mathrm{N}}/\etatan = \mathcal{R}_\eta/(1-\Theta) > 1$, by the definition $\mathcal{R}_\eta = \eta_{\mathrm{N}}/\bst{\eta}$, the separable-closure relation $\etatan = (1-\Theta)\bst{\eta}$ and the bound $\mathcal{R}_\eta \ge 1$ of \S\,\ref{sec:groups}.
Equivalently, under flow-rate control, the relative pressure-gradient amplitude is smaller than the relative flow-rate amplitude by the factor $1/|\Psi|<1$.
The factor corresponds to the low-frequency pressure damping reported for mass-flow-driven GNF flow \citep{park2022analysis}.
For the thixotropic fluid, the Debye filter raises $|\etax|$ above $\etatan$ for $\Del>0$ and therefore reduces the quasi-steady amplitude to $|\Psi|\to\eta_{\mathrm{N}}/|\etax|$.
The bound \eqref{eq:sandwich} then confines this amplitude to $[\mathcal{R}_\eta,\,\mathcal{R}_\eta/(1-\Theta)]$.
In the formal limit $\mathcal{R}_\eta\to1$ of a spatially uniform base-state viscosity, the interval becomes $[1,\,1/(1-\Theta)]$, although no separable closure with $\Theta>0$ realizes this limit, because its secant viscosity decreases with shear rate.

\begin{figure}
  \centering
  \includegraphics[width=\textwidth]{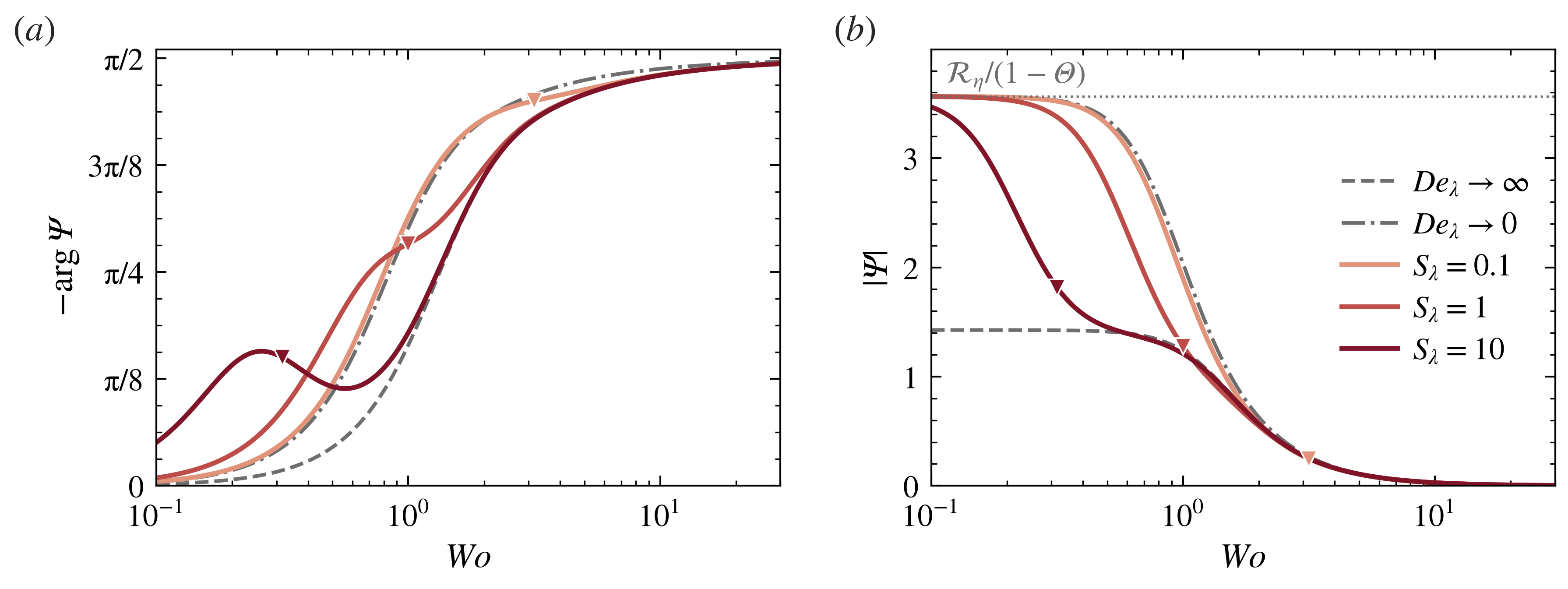}
  \caption{\label{fig:transfer}
    Channel transfer function \eqref{eq:transfer} along the constant-$\Slam$ paths $\Slam=0.1, 1, 10$, together with the grey limiting curves $\Del\to\infty$ ($\etax = \etacs$) and $\Del\to0$ ($\etax = \etatan$).
    The reference base state is a Moore fluid with $\eta_{\mathrm{r}}=16$ at $\bst{\lambda}=0.2$, giving $\Theta=0.6$ and $\mathcal{R}_\eta=1.43$.
    (\textit{a}) Pressure--flow phase $-\arg\Psi$ and (\textit{b}) amplitude $|\Psi|$.
    The triangles mark $\Del=1$, corresponding to $\Wo=1/\sqrt{\Slam}$.}
\end{figure}

Figure~\ref{fig:transfer} plots the transfer function of a reference base state along the constant-$\Slam$ paths of \eqref{eq:Slam}, with common $\Theta$ and $\mathcal{R}_\eta$ and a different $\Slam$ for each frequency sweep.
The reference base state is a Moore fluid with $\eta_{\mathrm{r}} = 16$ at $\bst{\lambda} = 0.2$, where $\Theta$ reaches its maximum $0.6$ of \eqref{eq:Theta} and $\mathcal{R}_\eta = 1.43$.
For comparison, the $\Del\to0$ and $\Del\to\infty$ limiting curves are obtained with $\etax=\etatan$ and $\etax=\etacs$, respectively.
Along each constant-$\Slam$ sweep, the response approaches the $\Del\to0$ limiting curve at $\Del\ll1$ and the $\Del\to\infty$ limiting curve at $\Del\gg1$, with the structural crossover near $\Del=1$, or $\Wo=1/\sqrt{\Slam}$.
The bound \eqref{eq:sandwich} on $|\etax|$ does not confine $\Psi$ between its two $\Del$ limiting curves, because $z$ depends on both the magnitude and phase of $\etax$.

The two grey limiting curves in (\textit{a}) show the inertial phase increase alone, because the constitutive phase $\varphi_{\eta}$ is zero for a constant real viscosity.
The pressure--flow phase rises from $0$ to $\upi/2$ through the viscous--inertial transition near $\Wo=1$.
In each thixotropic curve the structure lag produces a constitutive phase lead, and $\etax$ modifies the inertial phase increase through the complex factor $z$.
Along each sweep the constitutive phase $\varphi_{\eta}$ passes through its peak \eqref{eq:phipeak} near the crossover.
For $\Slam\gg1$, the crossover lies far below $\Wo=1$, so the additional lead appears as a distinct low-$\Wo$ peak and decays once the Debye filter attenuates the structure perturbation.
For $\Slam\lesssim1$, the crossover falls within the inertial phase increase, and the additional lead forms no separate peak.

The amplitude $|\Psi|$ in (\textit{b}) starts from its zero-frequency value $\mathcal{R}_\eta/(1-\Theta)$ on the $\Del\to0$ limiting curve.
Along each sweep $|\etax|$ grows from $\etatan$ towards $\etacs$, so the same flow-rate oscillation requires a larger pressure amplitude and $|\Psi|$ decreases towards the $\Del\to\infty$ limiting curve.
Near the viscous--inertial transition $|\Psi|$ can fall below both limiting amplitudes.
The larger $\Slam$ is, the lower the $\Wo$ at which the decrease from the zero-frequency value begins.
At high $\Wo$, the inertial prefactor of \eqref{eq:transfer} determines $|\Psi|$, and all curves collapse onto the common $\Wo^{-2}$ decay.

\subsubsection{Absence of resonant flow-rate enhancement}

On the thixotropic branch $\Delta\eta > 0$, on which shear breaks the structure down, the transfer function \eqref{eq:transfer} of the wall-viscosity approximation satisfies
\begin{equation}
  |\Psi| \le \frac{\eta_{\mathrm{N}}}{|\etax|} \le \frac{\eta_{\mathrm{N}}}{\etatan}
  \label{eq:psibound}
\end{equation}
at every $\Wo$, for any stable base state with $\etatan > 0$.
The first bound is the quasi-steady amplitude at the forcing frequency, and the second is the quasi-steady amplitude of the GNF pair, the zero-frequency value of each sweep in figure~\ref{fig:transfer}(\textit{b}).
Resonant flow-rate enhancement is an increase in $|\Psi|$ above its zero-frequency value at an intermediate frequency, as elastic memory can produce in viscoelastic conduit flow \citep{delrio1998enhancement, fan2026analytical}.
The thixotropic response has no such increase, because unsteady inertia lowers $|\Psi|$ below the quasi-steady amplitude and structural relaxation lowers that amplitude below the zero-frequency value.
The value $|\Psi|>1$ at low $\Wo$ follows from the tangent viscosity of the shear-thinning steady flow curve and also occurs for the GNF pair, so it is not a memory-induced enhancement.
Structural memory is instead indicated by the phase peak at $\Del=O(1)$ and by the departure from the two limiting curves at intermediate frequency.

The first inequality of \eqref{eq:psibound} holds whenever $\Imag\,\etax \ge 0$.
Because $\eta_{\mathrm{N}}/\etax = z^{2}/(\ii\,\Wo^{2})$ by \eqref{eq:zdef}, the transfer function factors as $\Psi = (\eta_{\mathrm{N}}/\etax)\,f(z)$, with $f(z) \equiv 3(1-\tanh z/z)/z^{2}$ and $f(0) = 1$.
The first factor is the quasi-steady response at the forcing frequency, and $f$ contains the effect of unsteady inertia.
The inequality to be shown is $|f| \le 1$.
With $\alpha_p \equiv (p+\thalf)\upi$ for $p = 0, 1, 2, \ldots$, the partial-fraction expansion $\tanh z/z = \sum_{p=0}^{\infty} 2/(z^{2}+\alpha_p^{2})$ and the limit $\tanh z/z \to 1$ as $z \to 0$ give
\begin{equation}
  f(z) = \sum_{p=0}^{\infty}\frac{w_p}{1 + z^{2}/\alpha_p^{2}}, \qquad
  w_p \equiv \frac{6}{\alpha_p^{4}} ,
  \label{eq:fseries}
\end{equation}
in which the weights $w_p$ are positive and, because $f(0) = 1$, sum to one.
The $p$th term is the contribution of the transverse velocity mode $\cos(\alpha_p y/h)$, and $z^{2}/\alpha_p^{2}$ is the ratio of the inertia to the viscous stress in that mode.
By \eqref{eq:zdef}, $z^{2} = \ii\rho\omega h^{2}/\etax$ and $\Real\,z^{2} = \rho\omega h^{2}\,\Imag\,\etax/|\etax|^{2}$.
Each denominator of \eqref{eq:fseries} therefore has real part at least one when $\Imag\,\etax \ge 0$, and then $|f| \le \sum_p w_p = 1$.

The ordering $\etatan \le \etacs$ of the two differential viscosities gives both inequalities of \eqref{eq:psibound}.
By \eqref{eq:etastar}, $\Imag\,\etax = \Delta\eta\,\Del/(1+\Del^{2}) \ge 0$, and \S\,\ref{sec:memory} attributes this sign to the negative memory kernel, which advances the phase of the stress.
The bound \eqref{eq:sandwich} gives $|\etax| \ge \etatan$, which is the second inequality.
A parametric survey of \eqref{eq:transfer} over $0.1\leq\Theta\leq0.9$, $0.5\leq\eta_{\mathrm{N}}/\etacs\leq2$, $10^{-2}\leq\Slam\leq10^2$ and $0.1\leq\Wo\leq30$ finds no response for which $|\Psi|$ exceeds its zero-frequency value, in agreement with \eqref{eq:psibound}.

A value of $|\Psi|$ above the quasi-steady amplitude requires a positive differential storage modulus.
A term of \eqref{eq:fseries} exceeds its weight only if $\Real\,z^{2} < 0$, that is, only if the differential storage modulus $-\omega\,\Imag\,\etax$ defined in \S\,\ref{sec:memory} is positive.
The stress in phase with the strain then opposes the inertia of the mode, as the elastic stress of a Maxwell element does.
For $\Delta\eta > 0$ the modulus is negative and the stress in phase with the strain adds to the inertia.

With the $\alpha_p$ and $w_p$ of appendix~\ref{app:pipe}, the bound \eqref{eq:psibound} holds for the pipe as for the channel, and in both geometries its proof requires $\Imag\,\etax \ge 0$ and a uniform inelastic complex viscosity $\etax$.
On the antithixotropic branch $\Delta\eta < 0$ the stress remains inelastic but $\Imag\,\etax < 0$, so the expansion no longer bounds $|f|$.
The bound \eqref{eq:sandwich} then inverts to $\etacs \le |\etax| \le \etatan$, and for $\Del>0$ the quasi-steady amplitude $\eta_{\mathrm{N}}/|\etax|$ exceeds that of the GNF pair, $\eta_{\mathrm{N}}/\etatan$, so $|\Psi|$ can rise above its zero-frequency value without elastic stress.

For an $\etax$ that varies across the section, as in the $y$-resolved problem \eqref{eq:ylocal}, the amplitude $|\Psi|$ is bounded by its zero-frequency value at every $\Wo$, as appendix~\ref{app:bounds} proves from the cycle-averaged energy balance of the perturbation for $\Delta\eta(y) \ge 0$ and $\etatan(y) > 0$ at every $y$.
That value, the right-hand side of \eqref{eq:psiboundy}, reduces to the second bound of \eqref{eq:psibound} when $\etatan$ is uniform across the section.
The $y$-resolved response therefore has no resonant flow-rate enhancement, whereas the first inequality of \eqref{eq:psibound} is proved only for a uniform $\etax$.

Three relations connect structural memory to the pulsatile response: the Debye filter \eqref{eq:debye} for the kinetics, the inelastic complex viscosity $\etax$ in \eqref{eq:etastar} for the stress and the transfer function $\Psi$ in \eqref{eq:transfer} for the conduit.
At a common mean flow rate, models that share the three base-state quantities and the base-state pair $(\bst{\eta}, \eta_{\mathrm{N}})$ have the same Debye filter, the same inelastic complex viscosity $\etax$ and, under the wall-viscosity approximation, the same transfer function $\Psi$.

\section{Pressure--flow signatures of thixotropy}\label{sec:signatures}

This section isolates the part of the pressure--flow response that structural memory produces and resolves it into two measurable signatures.
Both express the thixotropic signature defined in \S\,\ref{sec:model}.
The first is the pressure--flow phase difference $\Delta\varphi$ between the thixotropic fluid and its GNF pair.
The second is the pressure-amplitude ratio $|\tilde{G}|/|\tilde{G}_{\mathrm{gnf}}|$, where $\tilde{G}_{\mathrm{gnf}}$ is the complex pressure-gradient amplitude of the GNF pair at the same imposed flow-rate oscillation.
At the same mean flow rate the two fluids have the same steady base state and differ only in their linear perturbation responses.
Under the wall-viscosity approximation, both responses follow \eqref{eq:transfer}, with $z$ evaluated using the real tangent viscosity $\etatan$ for the GNF pair and the frequency-dependent inelastic complex viscosity $\etax(\omega)$ for the thixotropic fluid.

For fixed base-state parameters, the transfer function \eqref{eq:transfer} predicts both signatures over the $(\Wo,\Del)$ plane.
The phase difference arises from two mechanisms of opposite sign, which \S\,\ref{sec:dphi} separates and bounds.
The amplitude ratio of \S\,\ref{sec:ampratio} approaches a plateau set by $\Theta$ alone at low $\Wo$ and large $\Del$.
As $\Del\to0$ and $\Del\to\infty$, the transfer function $\Psi$ approaches its two limiting curves, and \S\,\ref{sec:mastercurves} maps both signatures over the $(\Wo,\Del)$ plane.
A frequency sweep of one material traces the single path $\Del=\Slam\Wo^2$.
Along that path, the rheometry protocol of \S\,\ref{sec:protocol} obtains initial estimates of $\Theta$ from the low-$\Wo$ amplitude plateau and of $t_\lambda$ from the phase-peak frequency.

\subsection{Phase difference}\label{sec:dphi}

\begin{figure}
  \centering
  \includegraphics[width=\textwidth]{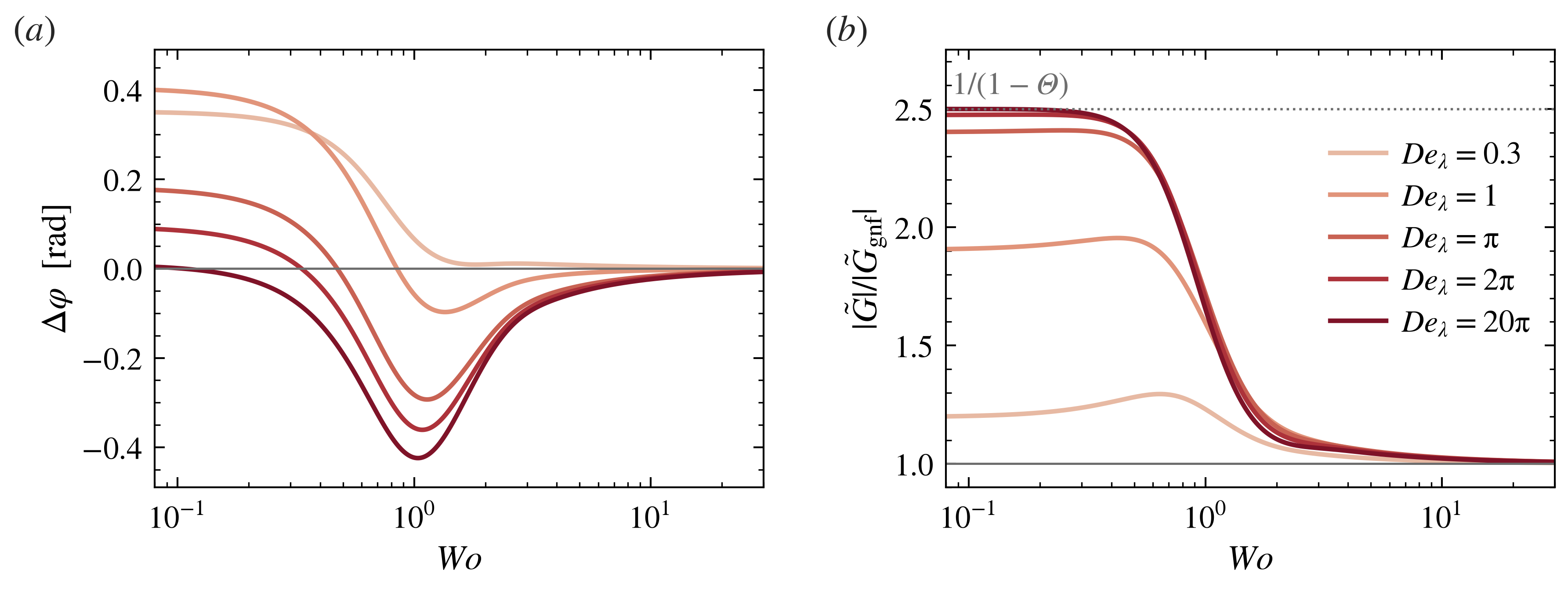}
  \caption{\label{fig:mooregnf}
    Channel Moore--GNF signatures under imposed flow-rate oscillation, at $\Theta=0.6$ and $\mathcal{R}_\eta=1.43$.
Both panels show the constant-$\Del$ curves $\Del=0.3,1,\upi,2\upi,20\upi$, labelled in (\textit{b}).
    (\textit{a}) Phase difference $\Delta\varphi$, \eqref{eq:dphidef}, and (\textit{b}) pressure-amplitude ratio $|\tilde{G}|/|\tilde{G}_{\mathrm{gnf}}|$, with the $\Del\to\infty$ value $1/(1-\Theta)$ of the quasi-steady amplitude ratio \eqref{eq:ampratio} dotted.}
\end{figure}

The phase difference is the difference between the pressure--flow phases $-\arg\Psi$ of the thixotropic fluid and of its GNF pair,
\begin{equation}
  \Delta\varphi(\Wo, \Del)
  \equiv -\arg\Psi(z) + \arg\Psi(z_{\mathrm{gnf}}) ,
  \label{eq:dphidef}
\end{equation}
where $z$ and $z_{\mathrm{gnf}}$ follow from \eqref{eq:zdef} with the inelastic complex viscosity $\etax(\omega)$ and the tangent viscosity $\etatan$, respectively.
Figure~\ref{fig:mooregnf}(\textit{a}) plots $\Delta\varphi$ against $\Wo$ along curves of constant $\Del$.
Along such a curve, $\etax(\omega)$ is fixed and only $\Wo$ varies.
The curve therefore compares systems of different $\Slam$ at one $\Del$ and is not the frequency sweep of one material.
The family has two features, a positive plateau at low $\Wo$ and a negative trough at intermediate $\Wo$.
The two features arise from two mechanisms of opposite sign, the structural phase lead set by $\arg\etax$ and the inertial-transition shift set by $|\etax|$.
By \eqref{eq:wostar} and \eqref{eq:zdef}, $z=\sqrt{\ii}\,|\Wo^{*}|\,\mathrm{e}^{-\ii\varphi_{\eta}/2}$, so $|\etax|$ enters $z$ through $|\Wo^{*}|$, and $\arg\etax$ through $\varphi_{\eta}$.

The structural phase lead is the contribution of the constitutive phase $\varphi_{\eta}$ given by \eqref{eq:phiexact} to the pressure--flow phase.
At the wall the structure lags its equilibrium value $\lameq(\gdot)$ through the Debye filter \eqref{eq:debye}, and the resulting positive $\arg\etax(\omega)$ makes the wall shear stress lead the wall shear rate.
In the limit $\Wo\to0$ at fixed $\Del$, \S\,\ref{sec:response} shows that the pressure--flow phase equals $\varphi_{\eta}$ for the thixotropic fluid, and it is zero for the GNF pair, whose viscosity $\etatan$ is real.
Consequently,
\begin{equation}
  \Delta\varphi \xrightarrow[\mathrm{fixed}\ \Del]{\;\Wo\to0\;}
  \varphi_{\eta}(\Del) > 0 .
  \label{eq:M1}
\end{equation}
This limit is the positive plateau at the left of figure~\ref{fig:mooregnf}(\textit{a}).
Its height $\varphi_{\eta}(\Del)$ is maximal at $\Del=\sqrt{1-\Theta}$, by \eqref{eq:phipeak}, and decays as $1/\Del$ at large $\Del$, because the Debye filter attenuates the structure perturbation and with it the out-of-phase part of the stress.
The plateau is a property of the constant-$\Del$ curves.
In the constant-$\Slam$ sweeps of figure~\ref{fig:transfer}, which follow a single material, $\Del$ vanishes together with $\Wo$ as $\omega\to0$, so $\varphi_{\eta}\to0$.

The inertial-transition shift is the displacement of the viscous--inertial transition of the thixotropic fluid to higher $\Wo$ than that of its GNF pair.
It follows from $|\etax|>\etatan$ for $\Del>0$ and $\Theta>0$, by \eqref{eq:sandwich}.
The complex Womersley number defined in \eqref{eq:wostar} therefore has a smaller magnitude than the Womersley number of the GNF pair,
\begin{equation}
  |\Wo^{*}| = \Wo\sqrt{\frac{\eta_{\mathrm{N}}}{|\etax|}}
  < \Wo\sqrt{\frac{\eta_{\mathrm{N}}}{\etatan}} \equiv \Wo_{\mathrm{gnf}} .
  \label{eq:wogn}
\end{equation}
The larger magnitude $|\etax|$ increases the length $\sqrt{2|\etax|/(\rho\omega)}$ associated with the $|z|$ of \eqref{eq:zdef}.
At the same $\Wo$, the thixotropic fluid therefore lies closer to the quasi-steady end of the viscous--inertial transition than its GNF pair.

For a fluid of real viscosity the pressure--flow phase is a single function $\varphi_{\mathrm{N}}$ of the Womersley number built on that viscosity, increasing monotonically from $0$ to $\upi/2$ across the transition \citep{haddad2010pulsating}.
Expanding the pressure--flow phase of the thixotropic fluid in $\varphi_{\eta}$ at fixed $|\Wo^{*}|$ gives $\varphi_{\mathrm{N}}(|\Wo^{*}|)$ at zeroth order.
With the two arguments in \eqref{eq:wogn}, the phase difference at that order is
\begin{equation}
  \Delta\varphi \approx \varphi_{\mathrm{N}}\big(|\Wo^{*}|\big)
  - \varphi_{\mathrm{N}}\big(\Wo_{\mathrm{gnf}}\big) < 0 .
  \label{eq:M2}
\end{equation}
The magnitude of \eqref{eq:M2} is largest where $\varphi_{\mathrm{N}}$ changes most rapidly between the two arguments, which places the trough of the large-$\Del$ curves in figure~\ref{fig:mooregnf}(\textit{a}) near $\Wo = 1$.
The trough deepens as $|\etax|/\etatan$ increases with $\Del$ and saturates as $\Del\to\infty$.
As $\Del\to\infty$, $\etax$ becomes real, so both fluids follow $\varphi_{\mathrm{N}}$ and \eqref{eq:M2} is exact.
At finite $\Del$, $\Wo^{*}$ is complex and the phase expansion also depends on $\varphi_{\eta}$.
The first-order term in $\varphi_{\eta}$ contains the contribution of the constitutive phase and reduces to \eqref{eq:M1} as $\Wo\to0$.

The constant-$\Del$ family in figure~\ref{fig:mooregnf}(\textit{a}) shows the two mechanisms together.
For $\Del \lesssim 1$ the structure oscillation retains most of the equilibrium amplitude, and the curves are dominated by the positive plateau of the structural phase lead.
On the $\Del=2\upi$ and $20\upi$ curves, the negative trough of the inertial-transition shift dominates, although a smaller positive plateau remains.
The $\Del=\upi$ curve in between shows both features at comparable magnitude and changes sign as $\Wo$ increases.
The dominant mechanism therefore depends on $\Wo$ as well as on $\Del$, and the two mechanisms act in overlapping ranges of $\Del$.
The overlap is wide because the phase lead persists well beyond $\Del = 1$.
At $\Theta = 0.6$, \eqref{eq:phiexact} predicts a plateau of $0.41\,\varphi_{\eta}^{\max}$ at $\Del = \upi$ and of $0.21\,\varphi_{\eta}^{\max}$ at $\Del = 2\upi$.

The maximum of the plateau \eqref{eq:M1} over $\Del$ is the constitutive-phase peak $\varphi_{\eta}^{\max}$.
On the curves of figure~\ref{fig:mooregnf}(\textit{a}), the depth of the trough of \eqref{eq:M2} increases with $\Del$ and remains below this value.
Numerical maximization over $\Wo$ as $\Del\to\infty$ at the reference base state gives $0.97\,\varphi_{\eta}^{\max}$, and the $\Del = 20\upi$ curve in figure~\ref{fig:mooregnf}(\textit{a}) already reaches $0.96\,\varphi_{\eta}^{\max}$.
A parametric survey over $0.1 \leq \Theta \leq 0.9$, $0.5 \leq \eta_{\mathrm{N}}/\etacs \leq 2$, $0.1 \leq \Wo \leq 30$ and $10^{-2} \leq \Del \leq 10^{2}$ finds no point at finite $\Del$ with $|\Delta\varphi|>\varphi_{\eta}^{\max}$.
These results are numerical evidence for the bound
\begin{equation}
  |\Delta\varphi| \le \varphi_{\eta}^{\max}
  = \arcsin\frac{\Theta}{2-\Theta} ,
  \label{eq:ceiling}
\end{equation}
over the surveyed domain.
Within that domain, $\Theta$ sets the upper limit on $|\Delta\varphi|$, and along a fixed-material sweep the forcing frequency determines how far $|\Delta\varphi|$ lies below that limit.

\subsection{Pressure-amplitude ratio}\label{sec:ampratio}

Figure~\ref{fig:mooregnf}(\textit{b}) plots the pressure-amplitude ratio $|\tilde{G}|/|\tilde{G}_{\mathrm{gnf}}|$ over the same constant-$\Del$ curves as (\textit{a}).
At fixed $\tilde{Q}$, the pressure amplitude a fluid requires is inversely proportional to $|\Psi|$, so the amplitude ratio equals $|\Psi_{\mathrm{gnf}}|/|\Psi|$, where $\Psi_{\mathrm{gnf}} \equiv \Psi(z_{\mathrm{gnf}})$ is the transfer function of the GNF pair.
When the ratio exceeds unity, it is the factor by which the GNF pair underpredicts the required pressure amplitude.

At fixed $\Del$, the quasi-steady limits $\Psi\to\eta_{\mathrm{N}}/\etax$ and $\Psi_{\mathrm{gnf}}\to\eta_{\mathrm{N}}/\etatan$ reduce the amplitude ratio to the magnitude of the inelastic complex viscosity $\etax$ divided by the tangent viscosity,
\begin{equation}
  \frac{|\tilde{G}|}{|\tilde{G}_{\mathrm{gnf}}|}
  \xrightarrow[\mathrm{fixed}\ \Del]{\;\Wo\to0\;}
  \frac{|\etax|}{\etatan}
  = \frac{1}{1-\Theta}\sqrt{1 - \frac{\Theta(2-\Theta)}{1+\Del^2}} ,
  \label{eq:ampratio}
\end{equation}
which rises monotonically in $\Del$ from $1$ at $\Del = 0$ to the plateau $1/(1-\Theta)=\etacs/\etatan$ as $\Del \to \infty$.
At this plateau the structure of the thixotropic fluid is frozen and the fluid responds with the constant-structure viscosity, whereas the GNF pair responds with the tangent viscosity.
For a separable closure, \S\,\ref{sec:degeneracy} equates the ratio $\etacs/\etatan$ to the secant-to-tangent slope ratio of the steady flow curve.
For the Moore model, a large plateau requires $\eta_{\mathrm{r}}\gg1$ and partial structural breakdown, through their effect on $\Theta$ in \eqref{eq:Theta}.

For the parameters of figure~\ref{fig:mooregnf}, the ratio rises above its quasi-steady value near the viscous--inertial transition, by $8\%$ on the $\Del = 0.3$ curve and by less at larger $\Del$, before returning to unity.
The rise follows from the leading inertial correction \eqref{eq:lowWo}, which reduces $|\Psi|$ for the thixotropic fluid because $\Imag\,\etax>0$ but changes only the phase for its GNF pair, whose viscosity is real.
At high $\Wo$, both transfer functions approach the same viscosity-independent inertial limit, so the amplitude ratio returns to unity on every curve.

\subsection{Limiting master curves and the response map}\label{sec:mastercurves}

A thixotropic response does not collapse onto a single GNF master curve in $\Wo$.
The inelastic complex viscosity $\etax(\omega)$ is frequency dependent and has a non-zero phase, so no fixed real viscosity reproduces both amplitude and phase.
In the limits $\Del\to0$ and $\Del\to\infty$, $\etax$ becomes real and the response follows the corresponding master curve, shown as a grey limiting curve in figure~\ref{fig:transfer}.
The $\Del\to0$ limiting curve corresponds to fast structural adjustment in quasi-steady analyses of pipe flow \citep{netrebko1987quasisteady, pritchard2020thixotropic}, and the $\Del\to\infty$ limiting curve to slow adjustment in the oscillatory Stokes layer \citep{mcardle2012stokes}.
At intermediate $\Del$ the response follows neither limiting curve, except at high $\Wo$, where all curves collapse onto the inertial limit.
For a separable closure, $\etacs=\bst{\eta}$, so the perturbation at $\Del\to\infty$ is Newtonian with viscosity $\bst{\eta}$ and the $\Del\to\infty$ limiting curve is \eqref{eq:transfer} with $\etax=\bst{\eta}$.
For a non-separable closure with instantaneous thinning at fixed structure, the constant-structure curve remains shear thinning, and its base-state slope $\etacs$ determines the limiting curve.
\S\,\ref{sec:etastar} shows that for $\Delta\eta \ne 0$ the normalized viscosity $(\etax-\etatan)/\Delta\eta$ is the same function of $\Del$ in every model considered here, so at a given $\Del$ the response depends on the closure only through the two limiting curves.

\begin{figure}
  \centering
  \includegraphics[width=\textwidth]{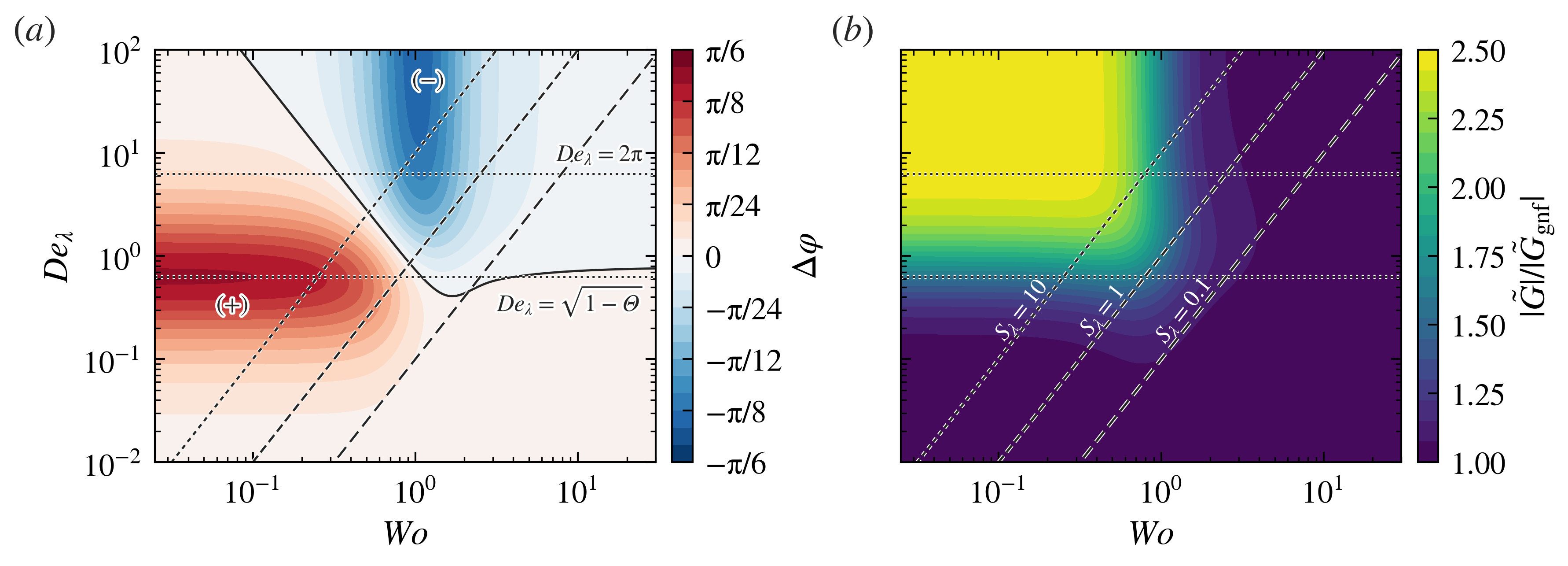}
  \caption{\label{fig:map}
    Channel Moore--GNF signatures over the $(\Wo,\Del)$ plane at the reference base state $\Theta=0.6$ and $\mathcal{R}_\eta=1.43$.
    (\textit{a}) Phase difference $\Delta\varphi$, with the solid line $\Delta\varphi=0$ and the tags $(+)$ and $(-)$ marking its sign on either side.
    (\textit{b}) Pressure-amplitude ratio.
    The diagonal lines are the single-material frequency-sweep paths $\Del=\Slam\Wo^2$, and the dotted lines mark the two ends of the signature band of \S\,\ref{sec:protocol}, $\Del=\sqrt{1-\Theta}$ and $\Del=2\upi$.}
\end{figure}

Figure~\ref{fig:map} maps the two signatures over the $(\Wo,\Del)$ plane at fixed $\Theta$ and $\mathcal{R}_\eta$, the phase difference $\Delta\varphi$ in (\textit{a}) and the pressure-amplitude ratio $|\tilde{G}|/|\tilde{G}_{\mathrm{gnf}}|$ in (\textit{b}).
Both fields follow from the linear transfer function \eqref{eq:transfer} under the wall-viscosity approximation and therefore apply at small $\varepsilon$.
Positive phase differences indicate that the structural phase lead dominates, while negative values indicate that the inertial-transition shift dominates.
The $\Delta\varphi=0$ line marks where the two pressure--flow phases coincide, even though the two pressure amplitudes may differ.
The amplitude ratio exceeds unity over the plotted plane and approaches $1/(1-\Theta)$ at low $\Wo$ and large $\Del$, whereas the positive phase difference peaks at low $\Wo$ and order-one $\Del$.
The conditions that maximize the two signatures therefore differ.

A frequency sweep of one material cannot cover the $(\Wo,\Del)$ plane, because it follows the single path $\Del=\Slam\Wo^2$ drawn in both panels of figure~\ref{fig:map}.
Accessing other paths requires changing $\Slam$ through the material or conduit conditions.
The base-state ratio $\mathcal{R}_\eta$ sets where the features of a material fall on the $\Wo$ axis.
The complex factor $z=h\sqrt{\ii\rho\omega/\etax}$ of \eqref{eq:zdef} contains the viscosity at the wall operating point, whereas the plotted $\Wo$ is based on the characteristic viscosity $\eta_{\mathrm{N}}$ of the whole cross-section.
At a fixed wall operating point, flattening the base profile raises $\eta_{\mathrm{N}}$ and lowers the $\Wo$ coordinate, so the features shift towards lower $\Wo$ at unchanged $\Del$ when $\mathcal{R}_\eta>1$.

The map also gives testable predictions for measured responses.
Responses approach the $\Del\to0$ and $\Del\to\infty$ limiting curves at small and large $\Del$, respectively.
At fixed base-state parameters and low $\Wo$, the pressure-amplitude ratio rises monotonically with $\Del$ from the GNF-pair value of unity, and the low-$\Wo$ phase lead peaks near $\Del=\sqrt{1-\Theta}$.
Comparing these predictions with a measured response tests the specified forward model, including its coefficient profiles $t_\lambda(y)$, $\Theta(y)$ and $\etacs(y)$, which the wall-viscosity approximation takes as uniform.
A departure from the assumed form of the kinetics and closure can be inferred only after these profiles and the measurement assumptions have been checked.

\subsection{Rheometry protocol and signature band}\label{sec:protocol}

The two signatures give initial estimates of $\Theta$ and $t_\lambda$ from pressure--flow measurements made in line on the transport flow itself.
Because the wall-viscosity approximation biases both estimates, as \S\,\ref{sec:reduction} shows, quantitative interpretation of the two signatures requires a justified transverse response model, which specifies how the inelastic complex viscosity $\etax$ varies across the section.
The protocol consists of two measurements.
The first is the steady flow curve, the steady shear stress as a function of the shear rate.
It is measured in a rheometer or obtained from steady conduit operation at several mean flow rates through the WRMS relation of \S\,\ref{sec:groups}.
The second is a frequency sweep at the chosen mean flow rate, in which the pump superposes a small flow-rate oscillation and varies its frequency in steps.
Once the start-up transient has decayed at each frequency, the pressure gradient is recorded in amplitude and phase relative to the imposed oscillation to compute the transfer function $\Psi$ from its definition in \eqref{eq:transfer}.
Neither measurement involves the structure variable $\lambda(t)$, so no structural probe is required.

Recording the periodic state removes dependence on the start-up history.
The measured features describe the linear response at the chosen base state.
The degeneracy of \S\,\ref{sec:degeneracy} limits what a linear measurement can determine to the three base-state quantities $(t_\lambda, \etatan, \etacs)$.
The steady flow curve determines $\etatan$ and the base-state ratio $\mathcal{R}_\eta$.
Without a separability assumption, two unknowns remain for the oscillatory measurement, $\etacs$ and $t_\lambda$, equivalently $\Theta$ and $t_\lambda$.

For measured conduit data, the GNF baseline $\Psi_{\mathrm{gnf}}$ is computed from \eqref{eq:ylocal} with $\etax(y,\omega)$ replaced by the tangent-viscosity profile $\etatan(y)$ obtained from the steady flow curve.
This baseline, unlike the closed-form $\Psi_{\mathrm{gnf}}$, adds no error of the wall-viscosity approximation to the measured signatures.
Relative to this baseline, the two signatures provide complementary information in the low-$\Wo$ region of figure~\ref{fig:map}.
Under the wall-viscosity approximation, the plateau $1/(1-\Theta)$ of \eqref{eq:ampratio} gives the estimate of $\Theta$.
When the phase peak lies at sufficiently low $\Wo$, its frequency sets the estimate of $t_\lambda$ through $\omega_{\mathrm{peak}}t_\lambda \simeq \sqrt{1-\Theta}$.
For a separable closure the steady flow curve also determines $\etacs = \bst{\eta}$ and hence $\Theta$, and comparing the measured plateau with the $y$-resolved value $3\mathcal{R}_\eta-2$, which \S\,\ref{sec:reduction} derives, provides an independent consistency check.
For a non-separable closure the plateau provides an initial estimate of $\etacs$ that the steady flow curve does not determine.

The signature band is the interval of $\Del$ between the closed-form phase peak and the amplitude plateau.
Resolving both features directly requires the frequency sweep to span this band while remaining at low $\Wo$.
The sweep starts far enough below $\Del=\sqrt{1-\Theta}$ for the measured phase difference to pass through its peak, which the variation of $t_\lambda(y)$ across the section can shift below this value.
It reaches about $\Del=2\upi$, where the quasi-steady amplitude ratio is within about $1\%$ of its plateau for the reference base state.
The band $\sqrt{1-\Theta}\lesssim\Del\lesssim2\upi$ corresponds to $t_\lambda\lesssim T\lesssim2\upi\,t_\lambda/\sqrt{1-\Theta}$ in the forcing period $T\equiv2\upi/\omega$.
Because a single-material sweep follows $\Del=\Slam\Wo^2$ and both fluids are quasi-steady only for $\Wo_{\mathrm{gnf}}\ll1$, with $\Wo_{\mathrm{gnf}}$ defined in \eqref{eq:wogn}, placing the whole band in that range requires $\Slam\gg2\upi\,\eta_{\mathrm{N}}/\etatan$.

Where the sweep crosses the $\Delta\varphi=0$ line of figure~\ref{fig:map}(\textit{a}), the phase difference falls below the instrument resolution while the amplitude ratio remains above unity.
The phase peak is therefore located from measurements at frequencies clear of the crossing.
The joint fit below instead uses the amplitude and phase at every swept frequency, so the amplitude ratio constrains the fit near the crossing.

A joint fit complements the two direct estimates.
It fits the closed form \eqref{eq:transfer} to the amplitude and phase of the measured $\Psi(\omega)$ over the swept frequencies, with $\Theta$, $t_\lambda$ and the quasi-steady GNF-pair value $\eta_{\mathrm{N}}/\etatan$ as fit parameters.
The steady flow curve supplies $\eta_{\mathrm{N}}/\etatan$ for any closure, but the fit leaves this ratio free so that the closed form can match the low-frequency amplitude $|\Psi|$ of the measured response.
At low frequency the flow rate and the pressure gradient vary along the steady mean-flow relation, so this amplitude tends to the logarithmic slope $\mathrm{d}\ln Q_0/\mathrm{d}\ln G_0$ of that relation.
The slope depends on the tangent viscosity across the whole section, whereas $\eta_{\mathrm{N}}/\etatan$ contains its wall value alone, so the two agree when $\etatan$ is uniform and generally differ otherwise.
When the error of the wall-viscosity approximation at the base state exceeds the measurement resolution, the fit uses the $y$-resolved forward model of \eqref{eq:ylocal} with prescribed coefficient profiles, each normalized by its wall value.
The steady flow curve and the frequency sweep constrain $\Theta$ and $t_\lambda$ at the process base state, conditional on the assumed coefficient profiles.

\section{Accuracy and domain of validity}\label{sec:validity}

This section measures the accuracy of the wall-viscosity approximation, bounds the domain of validity of the theory and places representative materials on the operating window that results.
The theory rests on the assumptions made for the kinetics and closure, which bound its domain, and on a small amplitude without local shear-rate reversal.
The theory also rests on the wall-viscosity approximation, which limits its accuracy.
The comparison of \S\,\ref{sec:reduction} measures the approximation against the $y$-resolved linear solution, relates the direction of the bias in the inferred $\Theta$ and $t_\lambda$ to the coefficient profiles, and tests the removal of that bias when these profiles are specified correctly.

Most departures from the Moore model, or from the assumptions made for the kinetics and closure, change only the evaluation of $\eta_{\mathrm{N}}$ and of the three base-state quantities $(t_\lambda, \etatan, \etacs)$ or, for a distribution of structural relaxation times, the interpolation \eqref{eq:interp} between $\etatan$ and $\etacs$.
Elastic stress adds an elastic relaxation to the local stress response, a yield stress changes the velocity-profile problem, and the frequency-response theory requires a stable base state.
Appendix~\ref{app:departures} relaxes these assumptions one at a time and names the model component that each departure changes in the response.
The reversal and detectability bounds of \S\,\ref{sec:window} close the operating window in $\Wo$.
The representative materials placed on that window show whether the signatures of each fluid are resolved at its process conditions and whether a frequency sweep can estimate its $t_\lambda$ and $\Theta$.

\subsection{Accuracy of the wall-viscosity approximation}\label{sec:reduction}

The error that the wall-viscosity approximation leaves in the transfer function decays once the shear-rate fluctuation is confined to the near-wall Stokes layer, but it remains non-zero as $\Wo \to 0$.
In the $y$-resolved problem \eqref{eq:ylocal} each transverse position has its own inelastic complex viscosity $\etax(y,\omega)$, set by the local values of $t_\lambda$, $\etatan$ and $\etacs$.
The wall-viscosity approximation replaces the profile $\etax(y,\omega)$ by the wall value $\etax(\omega)$.
Inside the near-wall Stokes layer, $\etax(y,\omega)$ is close to its wall value, so confining the fluctuation to that layer reduces the transfer-function error.
The error also decreases as $\Wo$ grows because the inertial response, which does not contain $\etax$, becomes the leading term of the transfer function.
At low $\Wo$ the fluctuation spans the whole section, and the error is non-zero even in the limits $\Del\to0$ and $\Del\to\infty$.
As $\Del\to0$ the error comes from the variation of $\etatan(y)$ across the section, and as $\Del\to\infty$ from that of $\etacs(y)$.
In the pressure-amplitude ratio, the error shared by the thixotropic fluid and its GNF pair cancels, and the unshared part remains as a residual.

The values of $t_\lambda(y)$ and $\Theta(y)$ generally vary across the section, so the section responds with a distribution of time constants.
Appendix~\ref{app:departures} shows that a distribution of three relaxation times depresses the Cole--Cole arc and broadens the phase peak.
For a specified model the base flow determines $t_\lambda(y)$ and $\Theta(y)$ completely, so the distribution of the section is computable in advance.
A relaxation spectrum of the kinetics at a material point can therefore be inferred only after the forward model accounts for the coefficient profiles, including $t_\lambda(y)$.

As $\Wo \to 0$ at fixed $\Del$ the inertia term of \eqref{eq:ylocal} vanishes, and integrating the remaining stress balance across the channel gives the quasi-steady limit of the $y$-resolved transfer function,
\begin{equation}
  \Psi \to \frac{3\eta_{\mathrm{N}}}{h^{3}}\int_{0}^{h}\frac{y^{2}}{\etax(y,\omega)}\,\mathrm{d}y .
  \label{eq:psiqs}
\end{equation}
The limit equals $\eta_{\mathrm{N}}$ divided by the harmonic mean of $\etax(y,\omega)$ weighted by $3y^{2}/h^{3}$, and the wall-viscosity approximation replaces that mean by the wall value $\etax(\omega)$.
As $\Del\to0$, \eqref{eq:psiqs} equals the logarithmic slope $\mathrm{d}\ln Q_0/\mathrm{d}\ln G_0 = 3\mathcal{R}_\eta - 2$ of the mean-flow relation, whereas the approximation gives $\eta_{\mathrm{N}}/\etatan$.
As $\Del\to\infty$, $\etax(y,\omega)$ tends to $\etacs(y)$, which equals $\bst{\eta}(y)$ for any separable closure.
For such a closure the mean in \eqref{eq:psiqs} becomes the weighted harmonic mean of $\bst{\eta}(y)$, which \S\,\ref{sec:groups} identifies as $\eta_{\mathrm{N}}$, so the limit equals 1, whereas the approximation gives $\mathcal{R}_\eta$.
A limit of 1 corresponds to a fluctuation velocity proportional to the base velocity profile.

The ratio of the $\Del\to0$ limit of \eqref{eq:psiqs} to its $\Del\to\infty$ limit is the low-$\Wo$ plateau of the $y$-resolved pressure-amplitude ratio, because the quasi-steady response of the GNF pair equals the $\Del\to0$ limit at every $\Del$.
For a separable closure the $y$-resolved plateau is $3\mathcal{R}_\eta - 2$, which the steady flow curve alone determines, whereas the approximation gives $1/(1-\Theta)$.
For any closure, equating the $y$-resolved plateau to $1/(1-\Theta)$ gives the mean of $\Theta(y)$ across the section weighted by $y^{2}/\etatan(y)$, because $\etatan(y)=[1-\Theta(y)]\,\etacs(y)$ at each $y$.
This mean underestimates the wall value $\Theta$ when $\Theta(y)$ is largest at the wall, as at the reference base state, and can overestimate it when $\Theta(y)$ is larger in the interior.
At the reference base state the increase of $t_\lambda(y)$ towards the centre lowers the $\Del$ of the low-$\Wo$ phase peak below the closed-form value $\sqrt{1-\Theta}$, so the relation $\omega_{\mathrm{peak}}t_\lambda \simeq \sqrt{1-\Theta}$ overestimates $t_\lambda$.

\begin{figure}
  \centering
  \includegraphics[width=\textwidth]{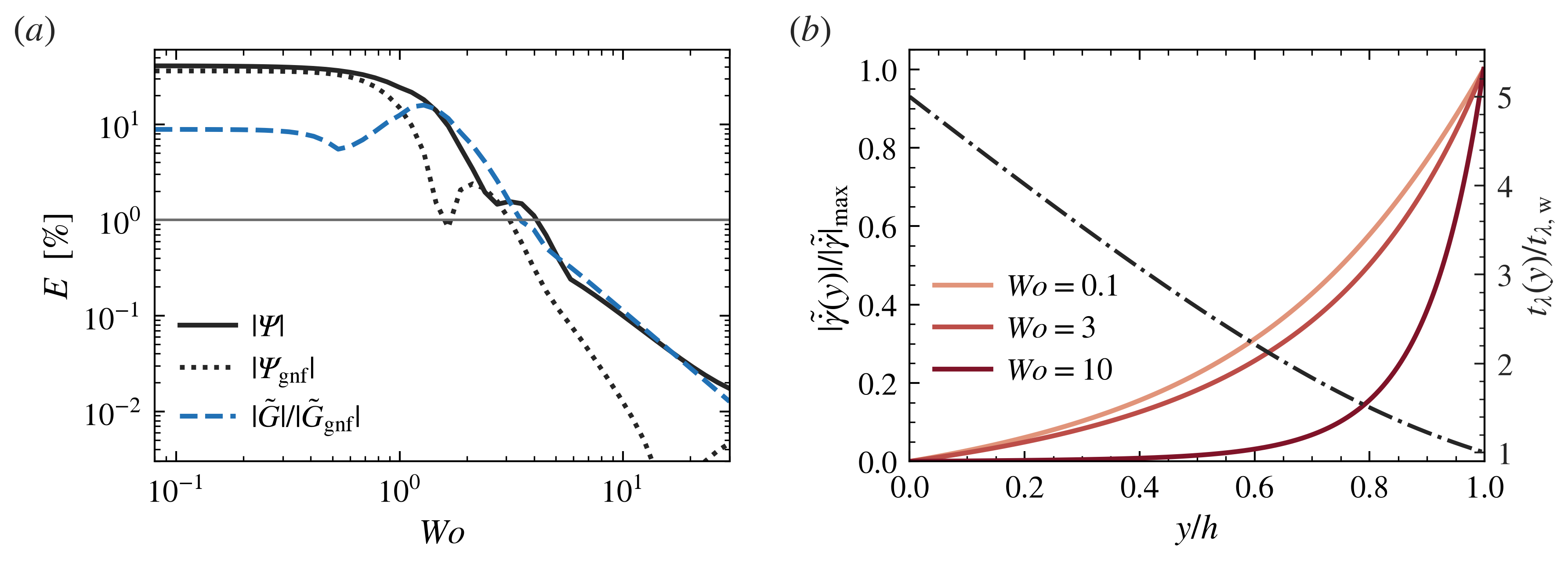}
  \caption{\label{fig:validation}
    Validation of the wall-viscosity approximation against the $y$-resolved channel linear problem, at the reference Moore base state $\eta_{\mathrm{r}} = 16$ and $\bst{\lambda} = 0.2$, for which $\Theta = 0.6$ and $\mathcal{R}_\eta = 1.43$.
    (\textit{a}) Maximum over $\Del$ of the magnitude $E$ of three quantities, with the horizontal line at $1\%$.
These are the errors of $|\Psi|$ and $|\Psi_{\mathrm{gnf}}|$ relative to their wall-viscosity values, and the pressure-amplitude-ratio residual.
    (\textit{b}) Magnitude of the shear-rate fluctuation normalized by its maximum over the cross-section, at $\Del=2\upi$.
The dash-dotted curve shows $t_\lambda(y)/t_{\lambda,\mathrm{w}}$ on the right axis, with $t_{\lambda,\mathrm{w}}$ the wall value of $t_\lambda(y)$.}
\end{figure}

Figure~\ref{fig:validation} tests the approximation against the $y$-resolved linear boundary-value problem \eqref{eq:ylocal}, solved with $\etax(y,\omega)$ precomputed from the reference base state.
Appendix~\ref{app:verification} describes the method, defines the signature residuals, maps them over the $(\Wo, \Del)$ plane and gives the magnitudes of the errors and of the bias in $\Theta$ and $t_\lambda$.
Panel (\textit{a}) plots, at each $\Wo$, the maximum magnitude over $\Del$ of the raw $|\Psi|$ errors of the Moore fluid and its GNF pair and of the pressure-amplitude-ratio residual.
Both $|\Psi|$ errors are largest at low $\Wo$ and tend to zero at high $\Wo$.
At low $\Wo$ the pressure-amplitude-ratio residual is less than a quarter of the $|\Psi|$ error of the Moore fluid, and it is largest at $\Wo$ of order one.
The low-$\Wo$ values of this $|\Psi|$ error and of the residual both follow from \eqref{eq:psiqs} evaluated with the base-state profile $\etax(y,\omega)$.
The reference base state maximizes the thixotropy strength of the Moore model at $\eta_{\mathrm{r}}=16$, giving $\Theta=0.6$.
At fixed $\bst{\lambda}=0.2$, the maximum low-$\Wo$ error in $|\Psi|$ over $\Del$ decreases from $41\%$ to $7.6\%$ at $\eta_{\mathrm{r}}=2.154$ ($\Theta=0.15$) and to $1.1\%$ at $\eta_{\mathrm{r}}=1.155$ ($\Theta=0.024$).
At low $\Wo$ the $y$-resolved phase difference lies below its wall-viscosity prediction across the signature band.

Panel (\textit{b}) shows the extent of the shear-rate fluctuation across the section at low and higher $\Wo$.
At low $\Wo$ the shear-rate fluctuation extends over the whole section, so the approximation applies the wall value of $\etax$ to a centre region in which $t_\lambda(y)$ exceeds twice its wall value.
The secant viscosity $\bst{\eta}(y)$ also rises towards the centre, to $\eta_0$ on the centreline, four times its wall value.
At higher $\Wo$ the fluctuation is confined to the near-wall Stokes layer.

A fit of the closed form \eqref{eq:transfer} to a frequency sweep returns biased parameters, and a synthetic sweep from the $y$-resolved problem at $\Wo$ of order one determines the direction of the bias at the reference base state.
At this base state the sweep path $\Slam = 1$ crosses the signature band over $0.8 \lesssim \Wo \lesssim 2.5$, a range that contains the maximum of the pressure-amplitude-ratio residual.
The synthetic sweep follows this path across the whole band and is generated with the Moore coefficient profiles.
The recovery test of appendix~\ref{app:verification} fits a forward model to the synthetic sweep and compares the fitted parameters with the generating values.
A fit of the closed form to the synthetic sweep underestimates $\Theta$ and overestimates $t_\lambda$, as at low $\Wo$.

Replacing \eqref{eq:transfer} by the $y$-resolved problem \eqref{eq:ylocal} in the fit removes the bias of the wall-viscosity approximation when the coefficient profiles are specified correctly.
The $y$-resolved model is fitted to the same sweep with the Moore coefficient profiles $t_\lambda(y)$, $\Theta(y)$ and $\etacs(y)$ that generated it, each normalized by its wall value.
The fit recovers $\Theta$, $t_\lambda$ and $\mathcal{R}_\eta$ to numerical precision.
This recovery test verifies the inference of these parameters conditional on the prescribed coefficient profiles, not the determination of an unknown relaxation-time profile.
A second sweep is generated by kinetics with the same flow curve and a uniform $t_\lambda(y)$ and is fitted with the same normalized Moore profiles.
The fit then leaves a smaller response residual than the closed-form fit to the first sweep but underestimates $t_\lambda$, so a small residual does not verify the prescribed profiles.
For measured data within the band, the closed form can supply starting values for the fit.
With the normalized coefficient profiles prescribed as in the recovery test, the $y$-resolved model estimates $\Theta$ and $t_\lambda$ conditional on those profiles.

The comparison and the recovery test relax the wall-viscosity approximation alone, so they test neither the high-$\Wo$ reversal bound nor the detectability bound.
The $y$-resolved problem retains the other assumptions of the theory.
In fully developed unidirectional flow the structure advection $u\,\partial_x\lambda$ vanishes exactly.
The advective Deborah number, which compares $t_\lambda$ with the advection time along a slowly varying conduit, therefore drops out and $\Del$ alone remains \citep{croudace2017unsteady}.
Structural diffusion is neglected on the model assumption of a minute structural diffusion coefficient $D_\lambda$, not as an asymptotic approximation.
The $y$-resolved problem also neglects structural diffusion, so neither the comparison nor the recovery test examines its effect.
The assumption holds while the structural diffusion length $\ell_\lambda \equiv \sqrt{D_\lambda t_\lambda}$ remains far below the transverse scales of the flow, $\ell_\lambda \ll \min(h,\, h/\Real z)$, with $h/\Real z$ the decay length and $z$ defined in \eqref{eq:zdef}.
A numerical diffusion bound requires a value of $D_\lambda$ and the structural boundary conditions, which are not specified here.

\subsection{Operating window and representative materials}\label{sec:window}

The operating window is the region of the $(\Wo, \Del)$ plane in which the linear theory holds and both signatures are resolved inside the signature band.
The linear theory requires $\varepsilon \ll 1$, since its response is $O(\varepsilon)$ and its leading correction $O(\varepsilon^2)$.
Local shear-rate reversal begins where the relative shear-rate amplitude $\varepsilon_{\gdot}(y)$ reaches unity.
Beyond the onset the magnitude $|\gdot|$ in the Moore kinetics \eqref{eq:moore}, which is not differentiable at $\gdot=0$, rectifies the forcing of the structure and adds harmonics at $n\omega$ for $n\ge2$.
The onset of local shear-rate reversal and the decay of the signatures to the instrument resolution set two independent upper bounds that close the operating window in $\Wo$.

Both bounds arise at high $\Wo$, where the fluctuation concentrates in a near-wall Stokes layer.
The exponential decay length is $\delta/h=1/\Real z$, which equals $\sqrt{2}/|z|=\sqrt{2|\etax|/\eta_{\mathrm{N}}}/\Wo$ when the inelastic complex viscosity $\etax$ is real and positive.
The magnitude $\varepsilon_{\gdot}^{\mathrm{w}}/\varepsilon_Q$ of \eqref{eq:epsconv} grows with $\Wo$ as the Stokes layer thins, so local reversal sets in even at a small imposed amplitude \citep{haddad2010pulsating}.
The viscosity $\etax$ enters the transfer function only through the $O(1/z)$ Stokes-layer correction, so the size of the signatures decays as $1/\Wo$.
The error of the wall-viscosity approximation decays together with the signatures, so a small error does not by itself establish accurate parameter estimates.
Their accuracy must be assessed against the signature residuals, measurement resolution and sensitivity of the fit.

\begin{figure}
  \centering
  \includegraphics[width=0.48\textwidth]{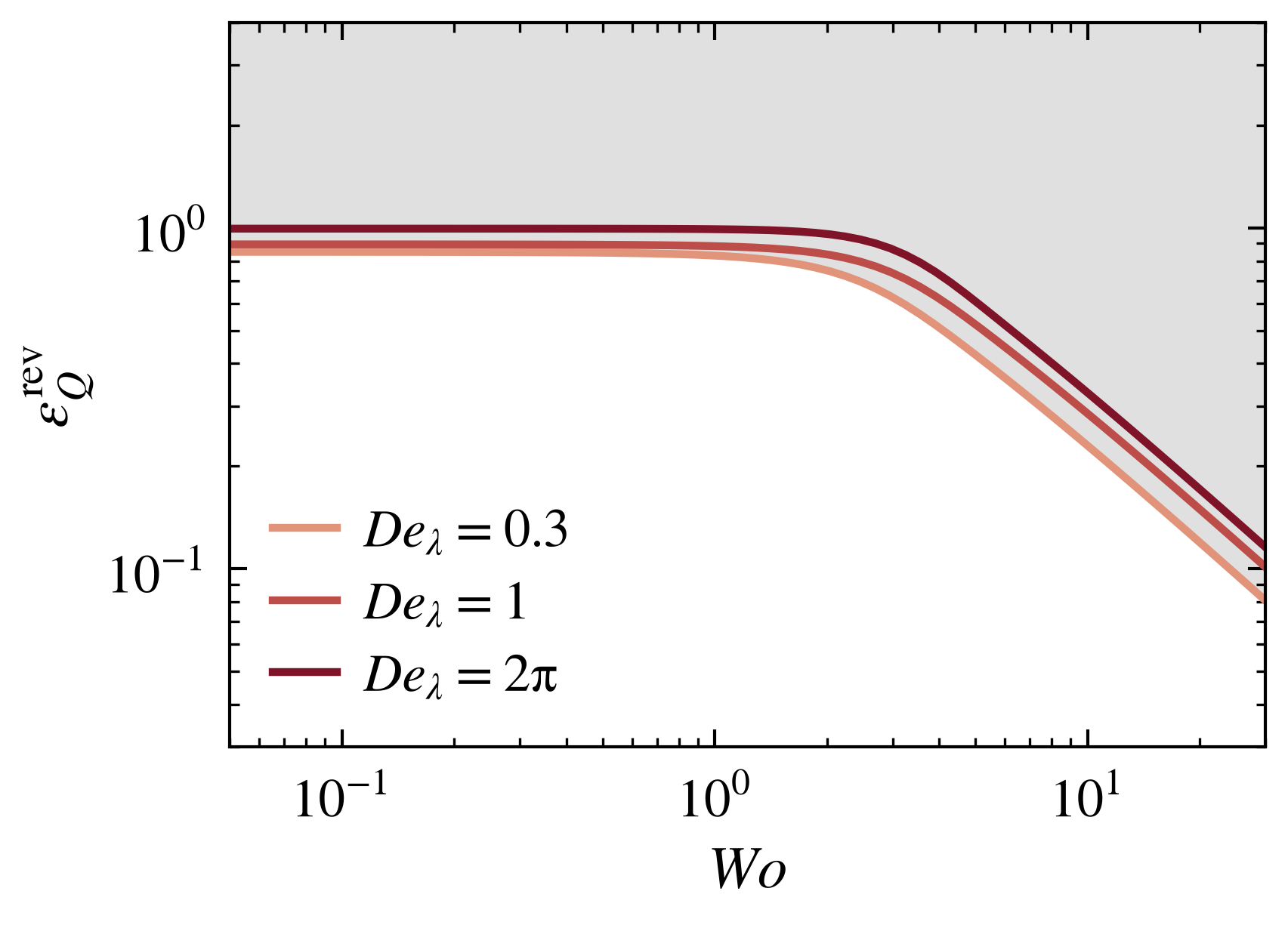}
  \caption{\label{fig:rect}
    Imposed amplitude at the onset of local shear-rate reversal.
    Imposed relative amplitude $\varepsilon_Q^{\mathrm{rev}}$ at which $\varepsilon_{\gdot}(y)$ first reaches unity anywhere in the sheared section $0<y\le h$, from the $y$-resolved channel linear solution at $\eta_{\mathrm{r}}=16$ and $\bst{\lambda}=0.2$ for $\Del = 0.3, 1, 2\upi$.
    The region above the lowest of the three curves is shaded.}
\end{figure}

Figure~\ref{fig:rect} shows the reversal onset in the imposed amplitude, a linear-theory estimate that extrapolates the fluctuation field of the reference base state to the amplitude at which the shear rate first reverses.
The onset amplitude $\varepsilon_Q^{\mathrm{rev}}$ forms an order-one plateau at low $\Wo$ and decays in proportion to $1/|z|$ once the fluctuation concentrates in the Stokes layer.
The relative shear-rate amplitude $\varepsilon_{\gdot}(y)$ is then largest at the wall, and setting $\varepsilon_{\gdot}^{\mathrm{w}}=1$ in the high-$\Wo$ asymptotic form of the conversion \eqref{eq:epsconv} gives the reversal upper bound,
\begin{equation}
  \Wo_{\mathrm{rev}} = \frac{3\,\mathcal{R}_\eta}{\varepsilon_Q}
  \sqrt{\frac{|\etax|}{\eta_{\mathrm{N}}}} .
  \label{eq:worev}
\end{equation}
At the reference base state this bound ranges from $2.3/\varepsilon_Q$ at $\Del \to 0$ to $3.6/\varepsilon_Q$ at $\Del \to \infty$, so at $\varepsilon_Q = 0.2$ it lies between $\Wo = 11$ and $18$.
Against the exact conversion \eqref{eq:epsconv} at $\Del = 1$ the asymptote overestimates the onset amplitude by $6\%$ at $\Wo = 10$ and by $2\%$ at $\Wo = 30$.

The detectability upper bound is a leading-order estimate of the $\Wo$ at which $|\Delta\varphi|$ decays to the phase resolution.
Maximizing the high-$\Wo$ phase-difference decay law of appendix~\ref{app:asymptotics} over $\Del$ and setting it equal to the phase resolution $\delta\varphi_{\min}$ gives that bound, attained as $\Del\to\infty$,
\begin{equation}
  \Wo_{\mathrm{det}} = \frac{\sin(\upi/4)\,\big(1 - \sqrt{1-\Theta}\big)}
  {\sqrt{\mathcal{R}_\eta}\;\delta\varphi_{\min}} .
  \label{eq:wodet}
\end{equation}
At the reference base state and an assumed $\delta\varphi_{\min} = \SI{0.017}{\radian}$, about \SI{1}{\degree}, the detectability bound is $\Wo_{\mathrm{det}} \simeq 13$.
Appendix~\ref{app:pipe} shows that the high-$\Wo$ decay coefficient of the phase difference doubles in the axisymmetric pipe, so the detectability bound doubles at the same resolution.

The two bounds in $\Wo$ and the two ends of the signature band in $\Del$ limit the operating window for different reasons.
The lines $\Del \approx \sqrt{1-\Theta}$ and $\Del \approx 2\upi$ bound the signature band of \S\,\ref{sec:protocol}.
In the limits $\Del \to 0$ and $\Del \to \infty$ beyond the two ends, $\etax$ is real and the response follows one of the two limiting curves, so the theory still applies while the measurement no longer determines $t_\lambda$.
The reversal bound does not move with the instrument resolution because the linear expansion fails beyond it, and inside it the linear response is accurate only for $\varepsilon \ll 1$.
The detectability bound instead moves with the instrument resolution, and the theory remains valid beyond it.
Collecting the two directions, with the detectability bound \eqref{eq:wodet} of the phase difference alone, gives an estimate of the operating window,
\begin{subequations}\label{eq:window}
  \begin{equation}
    \sqrt{1-\Theta} \lesssim \Del \lesssim 2\upi,
  \end{equation}
  \begin{equation}
    \Wo < \min\big(\Wo_{\mathrm{rev}},\, \Wo_{\mathrm{det}}\big) .
  \end{equation}
\end{subequations}
For a fluid of unknown $\Theta$, \eqref{eq:window} is evaluated at an assumed lower bound on $\Theta$, with $|\etax|$ in \eqref{eq:worev} set to its smallest value, the $\etatan$ of the steady flow curve.
The evaluation gives the narrowest estimate of the operating window of that fluid consistent with the assumed bound.

\begin{figure}
  \centering
  \includegraphics[width=\textwidth]{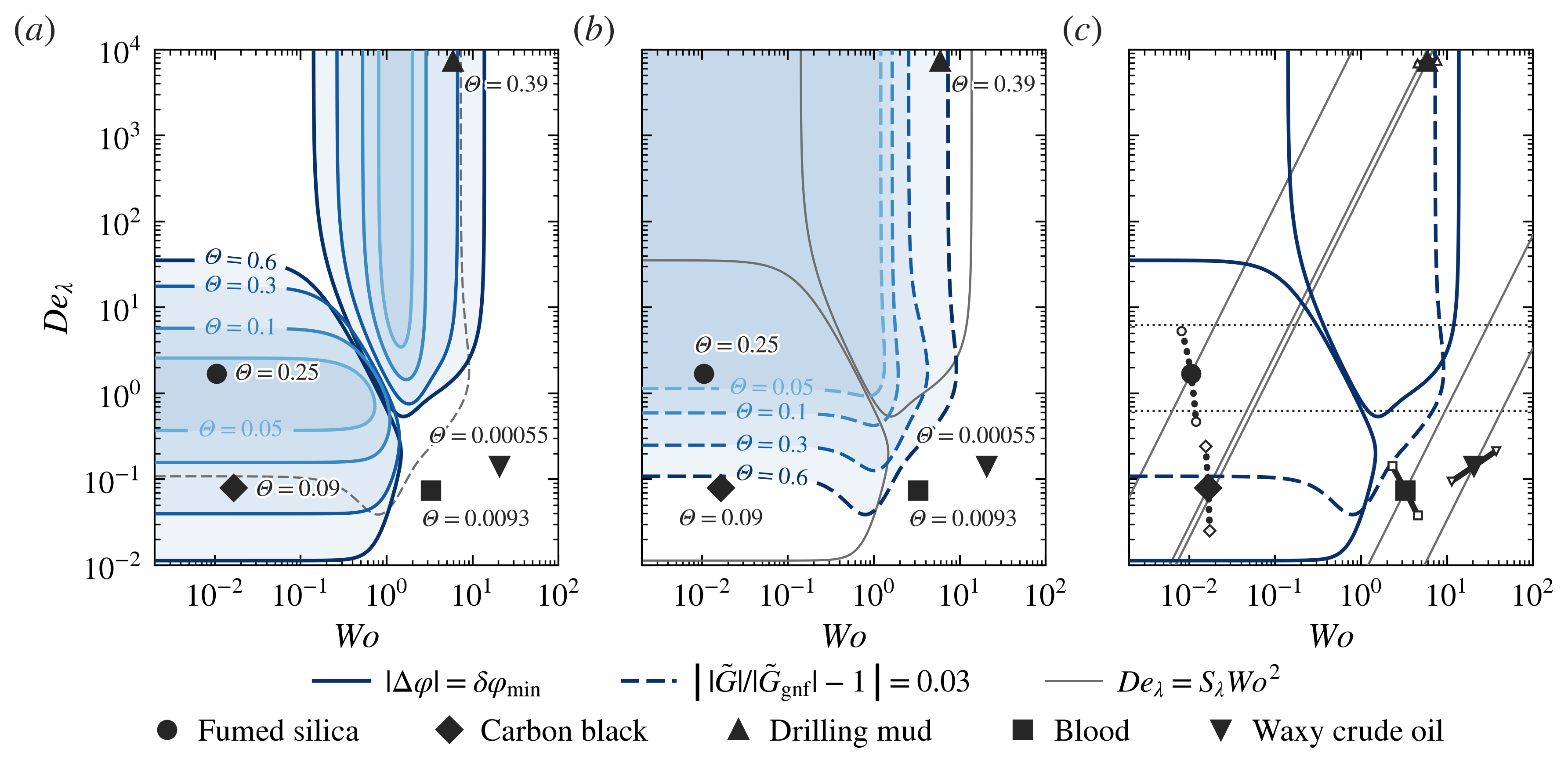}
  \caption{\label{fig:window}
    Operating window and representative fluids on the $(\Wo, \Del)$ plane of figure~\ref{fig:map}.
    All fluids are driven at $\omega = 2\upi\,\si{\radian\per\second}$.
    (\textit{a}) Phase-difference resolution limit $\delta\varphi_{\min} = \SI{0.017}{\radian}$ and (\textit{b}) amplitude-ratio resolution limit of $3\%$ in the channel for $\Theta = 0.6, 0.3, 0.1, 0.05$ at $\mathcal{R}_\eta = 1.43$.
    In (\textit{a},\textit{b}) one layer of shading per $\Theta$ covers the region in which the signature exceeds its limit, and the thin line is the limit of the other panel at $\Theta = 0.6$.
    (\textit{c}) Both limits at $\Theta = 0.6$, with dotted lines at the two ends of the signature band of \eqref{eq:window}, $\Del = \sqrt{1-\Theta}$ and $\Del = 2\upi$.
    Each marker is a fluid of table~\ref{tab:materials} at the condition whose $h$ or $R$ and $\gw$ are the geometric means of their two end values.
    The tag beside it in (\textit{a},\textit{b}) is the $\Theta$ of that condition.
    In (\textit{c}) the thick line through each marker joins its two process conditions, marked by small open symbols, and the thin line is its frequency-sweep path.
    The thick line is dotted for a fluid whose geometry and shear rate are taken from the process of another suspension.}
\end{figure}

Figure~\ref{fig:window} shows the bounds of the operating window on the $(\Wo, \Del)$ plane of figure~\ref{fig:map}, without its signature fields, for four values of $\Theta$ in (\textit{a},\textit{b}) and for $\Theta = 0.6$ in (\textit{c}).
In (\textit{c}) the window \eqref{eq:window} for $\Theta = 0.6$ estimates the region between the two dotted lines in which the phase difference exceeds its resolution limit.
As $\Del\to\infty$ the phase-difference contour of $\Theta = 0.6$ lies at $\Wo = 13.7$, which \eqref{eq:wodet} estimates as 13.
Panels (\textit{b}) and (\textit{c}) show the corresponding assumed resolution limit of the amplitude ratio, which \eqref{eq:window} does not include.
At $\varepsilon_Q = 0.2$ the reversal bound \eqref{eq:worev} lies beyond all contours of the figure and reaches them only for $\varepsilon_Q$ above about 0.26, so the figure omits it.

Table~\ref{tab:materials} places five representative thixotropic fluids on the $(\Wo, \Del)$ plane, each at the two ends of its range of process conditions and all driven at $\omega = 2\upi\,\si{\radian\per\second}$.
At each condition, $t_\lambda$ and $\Theta$ follow from the constitutive model of the source evaluated at the wall operating point $\gw$ \citep{dullaert2006structural, billingham1993laminar, horner2019measurements, dimitriou2014comprehensive}.
Appendix~\ref{app:materials} lists the geometry, density and base-state quantities of each condition and sets out the process conditions, the procedure and its approximations.
The appendix also evaluates the two signatures at each condition with the inelastic closed-form theory, so figure~\ref{fig:window} plots every fluid as an inelastic thixotropic fluid.
These responses, projected onto the inelastic theory, omit elastic dynamics and moving yield surfaces, so their detectability does not establish that the inelastic theory applies to the actual fluids.
The criterion \eqref{eq:crossover} compares the elastic relaxation time with $t_\lambda\Theta/(1-\Theta)$.
By this criterion elastic relaxation dominates the local low-frequency out-of-phase stress in blood and in the waxy crude oil.
In the source model of the fumed silica and carbon black dispersions, structural relaxation sets the sign of this stress.

Figure~\ref{fig:window}(\textit{a},\textit{b}) compares each fluid at its process conditions with the phase-difference and amplitude-ratio resolution limits for four values of $\Theta$.
As $\Theta$ decreases at fixed $\mathcal{R}_\eta$, the region in which each signature exceeds its resolution limit shrinks and the detectability bound \eqref{eq:wodet} moves to smaller $\Wo$.
Over the same decrease of $\Theta$ the reversal bound \eqref{eq:worev} moves to larger $\Wo$ at small $\Del$.
The plotted contours are drawn at the reference value $\mathcal{R}_\eta = 1.43$, whereas the detectability of each material is evaluated with its own projected response and geometry.

At the process frequency, the phase-difference magnitude exceeds its resolution limit for the fumed silica dispersion, the drilling mud and the carbon black dispersion at its lower-rate condition, where $\Theta = 0.15$.
The amplitude ratio exceeds its $3\%$ resolution limit for the drilling mud in its pipe geometry and for the fumed silica dispersion at its lower-rate condition.
At that condition, where $\Theta = 0.39$, the GNF pair underpredicts the projected pressure amplitude by a factor of 1.62.
At the upper-rate condition of the fumed silica dispersion, where $\Theta$ is smaller, the amplitude ratio lies at the resolution limit.
The drilling mud lies at $\Del\gg1$, where the phase difference has little sensitivity to $t_\lambda$.
Neither signature of blood or of the waxy crude oil reaches its resolution limit.

In figure~\ref{fig:window}(\textit{c}) a frequency sweep moves each fluid along its path $\Del = \Slam\Wo^2$.
The sweep resolves the phase peak and the amplitude plateau only if the path crosses the signature band inside the low-inertia region $\Wo_{\mathrm{gnf}} \ll 1$, a condition that \S\,\ref{sec:protocol} reduces to $\Slam \gg 2\upi\,\eta_{\mathrm{N}}/\etatan$.
The paths of the fumed silica dispersion, the carbon black dispersion and the drilling mud, with $\Slam \gtrsim 85$, cross the band at $\Wo \lesssim 0.3$.
A sweep to lower frequencies brings the projected drilling-mud response into the band, where the phase difference becomes sensitive to $t_\lambda$.
The low-$\Wo$ phase peak $\varphi_{\eta}^{\max}$ of \eqref{eq:phipeak} and the amplitude plateau $1/(1-\Theta)$ must also exceed their resolution limits, which requires $\Theta \ge 0.033$ and $\Theta \ge 0.029$, respectively.
A sweep determines neither $t_\lambda$ nor $\Theta$ of blood and of the waxy crude oil.
Their paths cross the band only at $\Wo \gtrsim 5$, and their $\Theta$ lies below the thresholds of both signatures.
Within the projected model, the fumed silica dispersion, the carbon black dispersion and the drilling mud meet both conditions, $\Slam\gg2\upi\,\eta_{\mathrm{N}}/\etatan$ and $\Theta\gtrsim0.033$, for a sweep with resolvable signatures in the low-inertia region.

\begin{table}
  \renewcommand{\arraystretch}{1.25}
  \centering
  \begin{tabular}{lccc}
    Material       & $\Theta$           & $\Slam$            & $(\Wo, \Del)$             \\
    \midrule
    Fumed silica dispersion   & 0.39               & $8.0\times10^{4}$  & $(0.0081,\ 5.3)$          \\
                   & 0.14               & $3.2\times10^{3}$  & $(0.012,\ 0.47)$          \\
    Carbon black dispersion   & 0.15               & $1.0\times10^{3}$  & $(0.015,\ 0.24)$          \\
                   & 0.052              & 85                 & $(0.017,\ 0.025)$         \\
    Drilling mud   & 0.40               & 340                & $(4.5,\ 6.9\times10^{3})$ \\
                   & 0.37               & 130                & $(7.7,\ 7.4\times10^{3})$ \\
    Blood          & 0.024              & 0.027              & $(2.3,\ 0.14)$            \\
                   & 0.0035             & 0.0018             & $(4.5,\ 0.038)$           \\
    Waxy crude oil & $2.4\times10^{-4}$ & $7.4\times10^{-4}$ & $(11,\ 0.095)$            \\
                   & 0.0012             & $1.5\times10^{-4}$ & $(37,\ 0.21)$             \\
  \end{tabular}
  \caption{\label{tab:materials}
    Representative thixotropic fluids on the $(\Wo, \Del)$ plane.
    The two rows of each fluid are the two ends of its range of process conditions in appendix~\ref{app:materials}.
    Every condition is driven at $\omega = 2\upi\,\si{\radian\per\second}$.
    }
\end{table}

\FloatBarrier
\section{Final remarks}\label{sec:remarks}

We have derived the small-amplitude pressure--flow response of inelastic thixotropic fluids with a single scalar structure parameter in pulsatile conduit flow driven by an imposed flow rate.
This response depends on the model only through the steady flow curve and the local values of three base-state quantities.
The steady flow curve, sampled over the whole cross-section, determines the characteristic viscosity and thereby the mean-flow relation and the Womersley number.
Linearization about the base state reduces structural memory to a single relaxation mode.
The resulting inelastic complex viscosity contains the kinetics and closure only through the three base-state quantities: the structural relaxation time, the tangent viscosity and the constant-structure viscosity.

Replacing one model considered here by another can change these three quantities and the steady flow curve but not the form of the inelastic complex viscosity.
The wall-viscosity approximation applies this viscosity at its wall value across the section.
The $y$-resolved problem relaxes only this approximation.
Under the approximation, the pressure--flow transfer function combines the wall value with the characteristic viscosity in closed form for the planar channel and the circular pipe.
At fixed base-state parameters, it varies only with the Womersley and thixotropic Deborah numbers.

These two numbers separate unsteady inertia from structural relaxation.
With the structure equilibrated or held fixed, the response reduces to a generalized Newtonian master curve in each limit of the thixotropic Deborah number.
At low Womersley number, the GNF pair, with the same steady flow curve, omits the structural phase lead, which peaks at an intermediate thixotropic Deborah number.
It also underpredicts the required pressure amplitude by a factor that rises with the thixotropic Deborah number to a plateau set by the thixotropy strength.
At intermediate Womersley numbers, the inertial-transition shift associated with the magnitude of the inelastic complex viscosity can outweigh the structural phase lead and reverse the sign of the phase difference.
When shear breaks the structure down, the amplitude of the transfer function never exceeds its zero-frequency value, with or without the wall-viscosity approximation.
Structural memory, unlike elastic memory, therefore produces no resonant flow-rate enhancement.

These results require a stable base state with positive tangent viscosity and a small amplitude below the onset of local shear-rate reversal, beyond which the linear expansion fails.
Elastic stress would add an elastic relaxation to the local stress response, and a yield stress would add a plug region with an oscillating yield surface.
Neglecting structural diffusion requires a structural diffusion length far below the transverse scales of the flow.
The wall-viscosity approximation leaves a transfer-function error that decays once the shear-rate fluctuation is confined to the near-wall Stokes layer but remains non-zero at low Womersley number.
When the thixotropy strength is non-zero and the frequency sweep crosses the signature band, linear measurements at one base state estimate all three base-state quantities.
Even complete knowledge of these quantities, however, does not uniquely determine the kinetics or the closure.
Models that share these quantities can differ at second order in the amplitude, where a mean shift and a second harmonic of the pressure gradient could be examined further.

For every model considered here, the closed form predicts the pressure-gradient oscillation that a prescribed flow-rate oscillation requires.
Conversely, at low Womersley number the phase peak and the amplitude plateau of a frequency sweep give initial estimates of the structural relaxation time and the thixotropy strength, respectively.
The sweep perturbs the transport flow in line, at the process base state.
A fit of the $y$-resolved model gives estimates conditional on the assumed coefficient profiles and removes the bias of the wall-viscosity approximation when these profiles are correct.
Inside the operating window, in-line pressure--flow measurements on a pulsatile transport flow can resolve structural relaxation under process conditions and without a structural probe.

\begin{bmhead}[Acknowledgements.]
  The authors used ChatGPT (OpenAI) and Claude (Anthropic) to improve the grammar and readability of the English text.
  All AI-assisted edits were reviewed and approved by the authors, who take full responsibility for the content.
\end{bmhead}

\begin{bmhead}[Funding.]
  This work was supported by National Research Foundation of Korea grants funded by the Korea government (Ministry of Science and ICT) (grant numbers RS-2021-NR057526, RS-2023-NR077027, RS-2023-00261543).
\end{bmhead}

\begin{bmhead}[Declaration of interests.]
  The authors report no conflict of interest.
\end{bmhead}

\begin{bmhead}[Data availability statement.]
  The data and code that support the findings of this study are available from the corresponding author upon reasonable request.
\end{bmhead}

\begin{appen}

  \section{Axisymmetric pipe counterparts}\label{app:pipe}

  Table~\ref{tab:pipe} sets the planar-channel relations of the main text beside their axisymmetric pipe counterparts.
  In the pipe, $r$ is the radial coordinate, the radius $R$ replaces the channel half-height $h$, and the shear rate is $\gdot = -\partial u/\partial r$.
  The pipe form of the characteristic viscosity is the classical capillary relation \citep{sochi2015analytical}.
  In the linear response, the pipe differs from the channel only in the transverse kernel of the velocity profile and in the prefactor produced by the cross-section integral.
  The inelastic complex viscosity $\etax$ still enters only through the single complex factor $z$.
  With $\alpha_p$ the positive zeros of the Bessel function $J_0$, the expansion $2I_1(z)/[z\,I_0(z)] = \sum_{p} 4/(z^{2}+\alpha_p^{2})$ gives \eqref{eq:fseries} for the pipe with $w_p = 32/\alpha_p^{4}$, weights that are again positive and sum to one.

  At high $\Wo$ the amplitude conversion $(\gtil_{\mathrm{w}}/\gw)/(\tilde{Q}/Q_0)$ is asymptotic to $z/(4\mathcal{R}_\eta)$, in place of $z/(3\mathcal{R}_\eta)$ in the channel.
  The $O(1/z)$ Stokes-layer correction of table~\ref{tab:pipe}, the leading term that contains $\etax$, is $2/z$ in the pipe, twice the channel value, because $I_1(z)/I_0(z)$ tends to unity as $|z| \to \infty$.
  The coefficient of the signature decay therefore doubles.

  \begin{table}
    \small
    \renewcommand{\arraystretch}{1.6}
    \centering
    \resizebox{\textwidth}{!}{%
      \begin{tabular}{p{4.2cm}p{4.4cm}p{5.0cm}}
        Quantity                                                                          & Planar channel                                                                                                  & Axisymmetric pipe                                                                                                       \\
        \midrule
        Coordinate, boundary conditions                                                   & $y \in [-h,h]$, $\tilde{u}(\pm h) = 0$                                                                          & $r \in [0,R]$, $\tilde{u}(R) = \partial_r\tilde{u}(0) = 0$                                                              \\
        Viscous operator, \eqref{eq:momentum}                                             & $\partial_y\!\left(\eta\,\partial_y u\right)$                                                                   & $r^{-1}\partial_r\!\left(r\,\eta\,\partial_r u\right)$                                                                  \\
        Wall-stress term, \eqref{eq:mom}                                                  & $\tau_{\mathrm{w}}(t)/h$                                                                                        & $2\tau_{\mathrm{w}}(t)/R$                                                                                               \\
        Stress field without inertia                                                      & $\tau = G(t)\,y$ for $0<y\le h$                                                                                                & $\tau = G(t)\,r/2$                                                                                                      \\
        Flow-rate integral, \eqref{eq:wrms}                                               & $\dfrac{2h^{2}}{\tau_{\mathrm{w}}^{2}}\displaystyle\int_0^{\tau_{\mathrm{w}}}\gdot(\tau)\,\tau\,\mathrm{d}\tau$ & $\dfrac{\upi R^{3}}{\tau_{\mathrm{w}}^{3}}\displaystyle\int_0^{\tau_{\mathrm{w}}}\gdot(\tau)\,\tau^{2}\,\mathrm{d}\tau$ \\
        Characteristic viscosity $\eta_{\mathrm{N}}$                                      & $\dfrac{2h^{2}\tau_{\mathrm{w}}}{3Q_0}$                                                                         & $\dfrac{\upi R^{3}\tau_{\mathrm{w}}}{4Q_0}$                                                                             \\
        Weight of the harmonic mean in $\eta_{\mathrm{N}}$ and \eqref{eq:psiqs} & $3y^{2}/h^{3}$ on $0<y\le h$ & $4r^{3}/R^{4}$ on $0<r\le R$ \\
        Mean-flow relation                                                                & $Q_0 = \dfrac{2G_0h^{3}}{3\eta_{\mathrm{N}}}$                                                                   & $Q_0 = \dfrac{\upi G_0R^{4}}{8\eta_{\mathrm{N}}}$                                                                       \\
        Logarithmic slope $\mathrm{d}\ln Q_0/\mathrm{d}\ln G_0$ & $3\mathcal{R}_\eta-2$ & $4\mathcal{R}_\eta-3$ \\
        Wall shear rate $\gdot_{\mathrm{NP}}$ in $\mathcal{R}_\eta$                       & $3Q_0/(2h^{2})$                                                                                                 & $4Q_0/(\upi R^{3})$                                                                                                     \\
        Womersley number, \eqref{eq:Wo}                                                   & $h\sqrt{\rho\omega/\eta_{\mathrm{N}}}$                                                                          & $R\sqrt{\rho\omega/\eta_{\mathrm{N}}}$                                                                                  \\
        \midrule
        Profile kernel, \eqref{eq:profile}                                                & $\cosh(z\,y/h)/\cosh z$                                                                                         & $I_0(z\,r/R)/I_0(z)$                                                                                                    \\
        Transfer function $\Psi$, \eqref{eq:transfer}                                     & $\dfrac{3}{\ii\,\Wo^{2}}\left(1 - \dfrac{\tanh z}{z}\right)$                                                    & $\dfrac{8}{\ii\,\Wo^{2}}\left[1 - \dfrac{2I_1(z)}{z\,I_0(z)}\right]$                                                    \\
        Amplitude conversion $(\gtil_{\mathrm{w}}/\gw)/(\tilde{Q}/Q_0)$, \eqref{eq:epsconv} & $\dfrac{z^{2}\tanh z}{3\mathcal{R}_\eta\,(z - \tanh z)}$                                                        & $\dfrac{z^{2}I_1(z)}{4\mathcal{R}_\eta\,[z\,I_0(z) - 2I_1(z)]}$                                                         \\
        Reversal bound $\Wo_{\mathrm{rev}}$, \eqref{eq:worev}                             & $\dfrac{3\mathcal{R}_\eta}{\varepsilon_Q}\sqrt{\dfrac{|\etax|}{\eta_{\mathrm{N}}}}$                             & $\dfrac{4\mathcal{R}_\eta}{\varepsilon_Q}\sqrt{\dfrac{|\etax|}{\eta_{\mathrm{N}}}}$                                     \\
        \midrule
        Low-$\Wo$ coefficient, \eqref{eq:lowWo}                                           & $2/5$                                                                                                           & $1/6$                                                                                                                   \\
        High-$\Wo$ form, \eqref{eq:highWo}                                                & $\dfrac{3}{\ii\,\Wo^{2}}\left(1 - \dfrac{1}{z}\right)$                                                          & $\dfrac{8}{\ii\,\Wo^{2}}\left[1 - \dfrac{2}{z} + O(z^{-2})\right]$                                                      \\
        Detectability-bound coefficient, \eqref{eq:wodet}                                 & $\sin(\upi/4)$                                                                                                  & $2\sin(\upi/4)$                                                                                                         \\
      \end{tabular}
    }
    \caption{\label{tab:pipe}
      Planar-channel relations of the main text and their axisymmetric pipe counterparts.
      The three blocks are the governing equations and the base state, the linear frequency response, and the asymptotic forms.
      The first block uses the instantaneous viscosity $\eta$, and the linear perturbation equation \eqref{eq:ylocal} uses $\etax$.
      The transverse coordinates are $y$ and $r$, $h$ is the channel half-height, $R$ the pipe radius, $z$ the complex factor of \eqref{eq:zdef} and $\gdot(\tau)$ the equilibrium flow curve inverted for the shear rate.
      The functions $I_0$ and $I_1$ are modified Bessel functions of the first kind.
      Appendix~\ref{app:asymptotics} derives the channel expressions quoted in the asymptotic-form rows.}
  \end{table}

  \FloatBarrier
  \section{Bounds on the base-state ratio and the transfer function}\label{app:bounds}

  The bound $\mathcal{R}_\eta \ge 1$ of \S\,\ref{sec:groups} holds in the channel and in the pipe when the secant viscosity $\tau/\gdot(\tau)$ of the equilibrium flow curve decreases on $0 < \tau \le \tau_{\mathrm{w}}$.
  The shear rate then satisfies $\gdot(\tau) \le \gw\,\tau/\tau_{\mathrm{w}}$ on that range.
  Inserted in the flow-rate integrals of table~\ref{tab:pipe}, this inequality bounds $Q_0$ by $2h^{2}\gw/3$ in the channel and by $\upi R^{3}\gw/4$ in the pipe.
  Both bounds are the flow rates of a Newtonian fluid with the wall secant viscosity at the same wall shear stress, so $\gdot_{\mathrm{NP}} \le \gw$ and $\mathcal{R}_\eta = \gw/\gdot_{\mathrm{NP}} \ge 1$, with equality only for a constant secant viscosity.
  For a separable closure with the thixotropic signs, $\etatan = (1-\Theta)\bst{\eta}$ gives $\mathrm{d}\ln\bst{\eta}/\mathrm{d}\ln\gdot = -\Theta < 0$ for $0 < \gdot \le \gw$, with $\Theta$ evaluated at each $\gdot$.
  The secant viscosity then decreases along the increasing flow curve, and $\mathcal{R}_\eta > 1$.

  For an inelastic complex viscosity $\etax(y,\omega)$ that varies across the section, the bound of \S\,\ref{sec:response} follows from the energy balance of the perturbation.
  Multiplying \eqref{eq:ylocal} by the complex conjugate of $\tilde{u}$, integrating across the section and taking the real part equates the power input, which is at most $\thalf|\tilde{G}||\tilde{Q}|$, to the dissipation $\thalf\int_{-h}^{h}\Real\,\etax\,|\mathrm{d}\tilde{u}/\mathrm{d}y|^{2}\,\mathrm{d}y$.
  The Cauchy--Schwarz inequality applied to $\tilde{Q}=-\int_{-h}^{h}y\,(\mathrm{d}\tilde{u}/\mathrm{d}y)\,\mathrm{d}y$ shows that the dissipation is at least $\thalf|\tilde{Q}|^{2}/\int_{-h}^{h}(y^{2}/\Real\,\etax)\,\mathrm{d}y$.
  Because $\Real\,\etax\ge\etatan$ at each $y$ for $\Delta\eta\ge0$, combining the limits on the power input and on the dissipation with the mean-flow relation of table~\ref{tab:pipe} gives
  \begin{equation}
    |\Psi| \le \frac{3\eta_{\mathrm{N}}}{h^{3}}\int_{0}^{h}\frac{y^{2}}{\etatan(y)}\,\mathrm{d}y
    \label{eq:psiboundy}
  \end{equation}
  at every $\Wo$, for a base state with $\etatan(y)>0$ across the section.
  The right-hand side is the value of the $y$-resolved transfer function at zero frequency, which is the limit of \eqref{eq:psiqs} as $\Del\to0$.
  At zero frequency the perturbation is the difference between two neighbouring steady flows, so this value equals the logarithmic slope $3\mathcal{R}_\eta-2$ of table~\ref{tab:pipe}.
  In the pipe the same steps give $|\Psi| \le (4\eta_{\mathrm{N}}/R^{4})\int_{0}^{R}r^{3}/\etatan(r)\,\mathrm{d}r$, and the right-hand side equals the logarithmic slope $4\mathcal{R}_\eta-3$.

  \section{Asymptotic forms of the transfer function}\label{app:asymptotics}

  Expanding the transfer function \eqref{eq:transfer} as $z \to 0$ gives the leading inertial correction in closed form,
  \begin{equation}
    \Psi = \frac{\eta_{\mathrm{N}}}{\etax}
    \left[1 - \frac{2\ii\,\Wo^{2}}{5}\,\frac{\eta_{\mathrm{N}}}{\etax}
      + O(\Wo^{4})\right] .
    \label{eq:lowWo}
  \end{equation}
  Relative to the leading term $\eta_{\mathrm{N}}/\etax$, the $O(\Wo^{2})$ term is imaginary for a real inelastic complex viscosity $\etax$ and has a negative real part for $\Imag\,\etax > 0$.
  In the opposite limit $|z| \to \infty$ the hyperbolic tangent approaches unity up to an exponentially small correction, and \eqref{eq:transfer} reduces to
  \begin{equation}
    \Psi = \frac{3}{\ii\,\Wo^{2}}
    \left[1 - \frac{1}{z}\right] .
    \label{eq:highWo}
  \end{equation}
  The leading term is the inertial response and does not contain $\etax$, which enters only through the $\sqrt{\etax}$ of the $O(1/z)$ Stokes-layer correction.

  The high-$\Wo$ expansion also determines how the two signatures decay with $\Wo$.
  Applying \eqref{eq:highWo} to the thixotropic fluid and to its GNF pair and writing $\zeta \equiv \mathrm{e}^{-\ii\upi/4}\big(\sqrt{\etax} - \sqrt{\etatan}\big)/\sqrt{\eta_{\mathrm{N}}}$ gives $\Delta\varphi \simeq \Imag\,\zeta/\Wo$ and $|\tilde{G}|/|\tilde{G}_{\mathrm{gnf}}| - 1 \simeq \Real\,\zeta/\Wo$.
  The magnitude of $\Imag\,\zeta = \big[\sqrt{\etatan}\,\sin(\upi/4) - \sqrt{|\etax|}\,\sin(\upi/4-\varphi_{\eta}/2)\big]/\sqrt{\eta_{\mathrm{N}}}$ is largest as $\Del\to\infty$, where $|\etax|$ tends to its upper bound $\etacs$ and the constitutive phase $\varphi_{\eta}$ to zero.
  For a separable closure, substituting $\eta_{\mathrm{N}}=\mathcal{R}_\eta\etacs$ and $\etatan=(1-\Theta)\etacs$ gives the form used in the detectability bound \eqref{eq:wodet},
  \begin{equation}
    |\Delta\varphi|_{\max}
    = \frac{\sin(\upi/4)}{\sqrt{\mathcal{R}_\eta}}\,
    \frac{1 - \sqrt{1-\Theta}}{\Wo} .
    \label{eq:dphimax}
  \end{equation}
  The amplitude-ratio coefficient $\Real\,\zeta$ is largest at finite $\Del$, so it is maximized numerically.
  At the $\mathcal{R}_\eta$ of the reference base state the coefficients $\Wo\,|\Delta\varphi|_{\max}$ are \SI{0.097}{\radian}, \SI{0.218}{\radian} and \SI{0.405}{\radian} for $\Theta=0.3$, $0.6$ and $0.9$, and the corresponding maxima of $\Real\,\zeta$ are $0.117$, $0.261$ and $0.477$.
  The exact transfer function \eqref{eq:transfer} reproduces these coefficients to within $1.1\%$ at $\Wo = 100$.

  \section{Relaxing the model assumptions}\label{app:departures}
  \suppressfloats[t]

  Kinetics nonlinear in $\lambda$ or in $\gdot$, stress-controlled breakdown \citep{larson2019review} and an instantaneous shear-thinning closure \citep{pritchard2020thixotropic, ardakani2011thixotropic} depart from the Moore model but can be written in the form \eqref{eq:class}.
  These kinetics change $t_\lambda$ and the sensitivity $s$ defined in \eqref{eq:sdef}, and the closure separates $\etacs$ from $\bst{\eta}$.
  All three retain the single-mode interpolation \eqref{eq:interp}, with a crossover at $\Del=1$ and a phase peak given by \eqref{eq:phipeak} at the resulting $\Theta$.

  Figure~\ref{fig:gallery} illustrates how three other changes to the constitutive model alter the single-mode semicircle of \eqref{eq:colecole}.
  Panel (\textit{a}) shows a distribution of structural relaxation times \citep{wei2018multimode}, (\textit{b}) elastic stress relaxation \citep{desouzamendes2011thixotropic, ewoldt2017mapping, fan2026analytical} and (\textit{c}) the antithixotropic branch, on which shear builds structure.
  Both (\textit{b}) and (\textit{c}) reach the lower half-plane, so the sign of the imaginary part alone cannot determine the origin of the stress lag.

  \suppressfloats[t]
  \begin{figure}
    \centering
    \includegraphics[width=\textwidth]{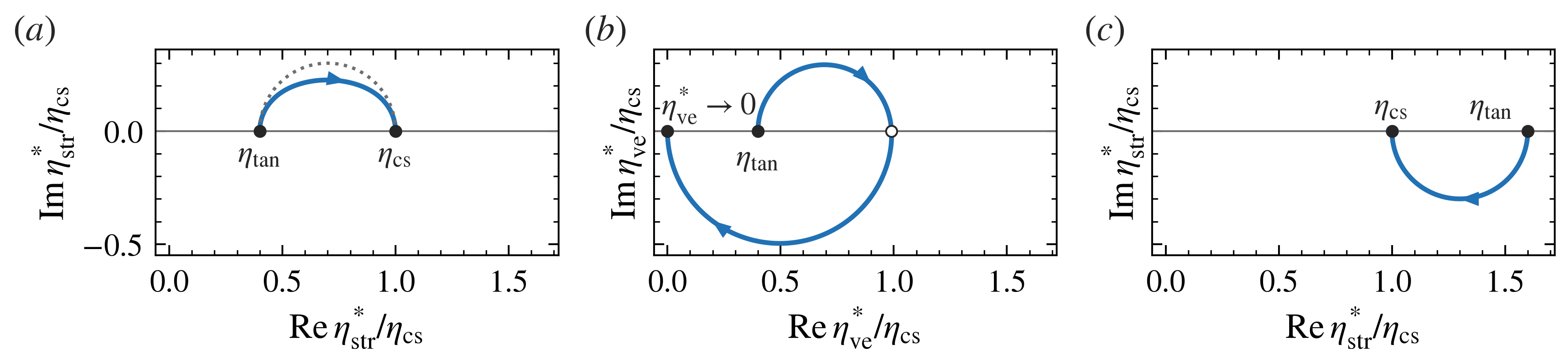}
    \caption{\label{fig:gallery}
      Cole--Cole loci of $\etax/\etacs$ in (\textit{a},\textit{c}) and of $\eta^{*}_{\mathrm{ve}}/\etacs$ in (\textit{b}), with $\Delta\eta = 0.6\,\etacs$ in (\textit{a},\textit{b}).
      Arrows indicate increasing frequency.
      (\textit{a}) Sum of three Debye modes of equal weight with relaxation times $0.35\,t_\lambda$, $t_\lambda$ and $2.8\,t_\lambda$, with the single-mode locus dotted.
      (\textit{b}) Maxwell--thixotropic cascade $\eta^{*}_{\mathrm{ve}} = \etax/(1+\ii\omega t_{\mathrm{ve}})$ at $\Te = t_{\mathrm{ve}}/t_\lambda = 0.01$, with $t_{\mathrm{ve}}$ the elastic relaxation time.
      The open circle marks the real-axis crossing at $\Del\simeq7.72$.
      (\textit{c}) Antithixotropic branch with $\Delta\eta = -0.6\,\etacs$.}
  \end{figure}

  Figure~\ref{fig:gallery}(\textit{a}) shows the locus for multimode kinetics, a depressed arc below the single-mode semicircle.
  The modes are structure parameters that relax independently, and each contributes a Debye filter $1/(1+\ii\omega t_j)$ with relaxation time $t_j$.
  For $\Delta\eta \ne 0$, the weight $1/(1+\ii\Del)$ of $\etatan$ in \eqref{eq:interp} becomes an average of these filters weighted by each mode's share of the viscosity span.
  The arc therefore has the same endpoints $\etatan$ and $\etacs$, and the two limiting curves are preserved.
  Each filter has its largest out-of-phase component at $\omega t_j = 1$, so a distribution of the $t_j$ depresses the arc and broadens the phase peak beyond the width of the single-mode peak located by \eqref{eq:phipeak}.

  Figure~\ref{fig:gallery}(\textit{b}) shows the double arc obtained when the stress relaxes towards $F(\lambda,\gdot)$ over an elastic relaxation time $t_{\mathrm{ve}}$ instead of following it instantaneously.
  To linear order, this relaxation multiplies the inelastic complex viscosity $\etax$ by a Maxwell filter and gives the cascade viscosity $\eta^{*}_{\mathrm{ve}} = \etax/(1+\ii\omega t_{\mathrm{ve}})$.
  The arc of structural relaxation lies above the real axis at low frequency, and the arc of elastic relaxation lies below it at high frequency.
  In the low-frequency expansion of the cascade viscosity the ratio $\Te \equiv t_{\mathrm{ve}}/t_\lambda$ sets the sign of the out-of-phase component,
  \begin{equation}
    \Te < \Te_{\mathrm{c}} \equiv \frac{\Theta}{1-\Theta}
    \quad\Longleftrightarrow\quad
    \lim_{\Del\to0^+}\frac{\Imag\!\left(\eta^{*}_{\mathrm{ve}}/\etacs\right)}{\Del} > 0 .
    \label{eq:crossover}
  \end{equation}
  As $\Del \to 0$ the structural stress leads the shear rate by the time $\Te_{\mathrm{c}}\,t_\lambda$, the difference between the retardation and relaxation times in \eqref{eq:jeffreys}.
  A Maxwell stress lags the shear rate by $t_{\mathrm{ve}}$, so the lead and the lag are equal at the crossover $\Te=\Te_{\mathrm{c}}$.
  For $\Te<\Te_{\mathrm{c}}$ structural relaxation dominates the local low-frequency out-of-phase stress, and for $\Te>\Te_{\mathrm{c}}$ elastic relaxation dominates it.

  The crossover is the leading-order result of this minimal cascade, so we use it only as an indicator of the dominant memory mechanism for a general thixotropic elasto-viscoplastic model.
  The pressure--flow phase also contains an inertial contribution, so this crossover alone does not determine the sign of the pressure--flow phase.
  The crossover also does not locate the onset of resonant enhancement, which requires the full transfer function with the cascade viscosity.

  Figure~\ref{fig:gallery}(\textit{c}) shows the antithixotropic branch, where $\Delta\eta < 0$ and the locus lies below the real axis.
  Because $\Imag\,\etax < 0$ on this branch, the differential storage modulus $-\omega\,\Imag\,\etax$ of \S\,\ref{sec:memory} is positive with no elastic component present.
  On this branch $\etatan > \etacs > 0$, so $\Theta<0$ and the retardation time in \eqref{eq:jeffreys} is the shorter.
  The inelastic complex viscosity $\etax$ then has the form of the complex viscosity of an Oldroyd-B fluid with a solvent-to-total viscosity ratio $1/(1-\Theta) < 1$.
  The linear shear response does not separate antithixotropy from elasticity.

  A yield stress $\tau_{\mathrm{y}}$ \citep{balmforth2014yielding, park2010oscillatory} changes the velocity-profile problem, whereas the local response in the yielded region retains the form \eqref{eq:etastar}.
  The transfer function \eqref{eq:transfer} does not describe a plug region with an oscillating yield surface.
  The base-flow yield surface lies at $y/h=\tau_{\mathrm{y}}/\tau_{\mathrm{w}}$, with $\tau_{\mathrm{y}}$ evaluated there, so this ratio enters as an additional dimensionless group.

  The theory requires a stable base state and does not apply when the equilibrium becomes unstable \citep{billingham1993laminar} or ceases to exist \citep{joshi2024perspective}.
  As $\etatan\to0$, or $\Theta\to1$, the fixed-stress relaxation rate $(1-\Theta)/t_\lambda$ vanishes.
  In the same limit, the phase peak $\varphi_{\eta}^{\max}$ of \eqref{eq:phipeak} tends to $\upi/2$, and the amplitude plateau $1/(1-\Theta)$ of \eqref{eq:ampratio} diverges.
  Where $\etatan < 0$ the homogeneous base state is unstable at fixed stress by the criterion of \S\,\ref{sec:memory}, and the present local analysis does not determine the state that replaces it.
  In an ageing material, which accumulates structure indefinitely at rest \citep{joshi2024perspective}, no equilibrium with finite viscosity exists at zero shear rate.
  The theory applies to such a material once shear has broken the structure down to a reproducible state.
  It does not apply when the quiescent ageing time scale becomes comparable to the forcing period at a weakly sheared base state or when the cycle crosses a yield or arrest boundary.

  \section{Verification of the wall-viscosity approximation}\label{app:verification}
  \suppressfloats[t]

  The $y$-resolved problem \eqref{eq:ylocal} is solved on the half-channel $0 \le y \le h$, with $\mathrm{d}\tilde{u}/\mathrm{d}y = 0$ at the centreline and no slip at the wall.
  The base state is the reference Moore base state with $\eta_{\mathrm{r}}=16$ and $\bst{\lambda}=0.2$, for which $\mathcal{R}_\eta=1.43$.
  The Moore flow curve \eqref{eq:cross} and the base stress $\tau = \tau_{\mathrm{w}}y/h$ determine the base shear rate at each $y$, at which the inelastic complex viscosity \eqref{eq:etastar} is evaluated to give $\etax(y,\omega)$.
  For the GNF pair the same problem is solved with $\etax(y,\omega)$ replaced by the tangent-viscosity profile $\etatan(y)$.
  A second-order conservative finite-difference scheme discretizes \eqref{eq:ylocal} on 321 uniformly spaced nodes, with $\etax$ averaged between adjacent nodes, and the resulting tridiagonal system is solved directly.
  The trapezoidal rule integrates $\tilde{u}(y)$ to the flow-rate amplitude and the base velocity profile to $Q_0$, which gives $\eta_{\mathrm{N}}$ and $\mathcal{R}_\eta$.
  With $\etax$ set to its wall value at every node, the computed $\Psi$ reproduces \eqref{eq:transfer} at $(\Wo, \Del) = (0.3, 0.3)$, $(2, 1)$ and $(8, 10)$ to a maximum error of $1.3\times10^{-5}$ relative to the magnitude of the closed-form solution.
  Refining the grid to 641 nodes leaves the signature residuals quoted below unchanged to the digits given.

  Figure~\ref{fig:validationmaps} maps the two signature residuals over the $(\Wo, \Del)$ plane, on $48\times48$ logarithmically spaced points in $0.08 \le \Wo \le 30$ and $10^{-2} \le \Del \le 10^{2}$.
  The phase-difference residual $E_\varphi$ is the $y$-resolved $\Delta\varphi$ minus the wall-viscosity prediction, and the pressure-amplitude-ratio residual $E_G$ is the same difference of the amplitude ratios divided by the prediction.
  The sign of each residual changes with position on the plane.
  At the closed-form phase peak $\Del = \sqrt{1-\Theta}$ and the lowest $\Wo$ of the map, $E_\varphi$ is \SI{-0.060}{\radian} against a $y$-resolved phase difference of \SI{0.38}{\radian}.
  At the amplitude plateau $\Del = 2\upi$ and the same $\Wo$, $E_G$ is $-8.4\%$.
  Over the whole map, $|E_\varphi|$ remains below \SI{0.125}{\radian}, and $|E_G|$ reaches its maximum of $15.9\%$ at $\Wo \simeq 1.25$.
  Inside the signature band $\sqrt{1-\Theta} \le \Del \le 2\upi$, the two magnitudes remain below \SI{0.102}{\radian} and $14.2\%$.

  In figure~\ref{fig:validation}(\textit{a}), the $|\Psi|$ error of the Moore fluid is $41\%$ at low $\Wo$ and falls to $1.5\%$ at $\Wo = 3$ and $0.10\%$ at $\Wo = 10$.
  The pressure-amplitude-ratio residual in the same panel, also a maximum over $\Del$, is $9\%$ at low $\Wo$.
  As $\Wo \to 0$, equating the $y$-resolved amplitude plateau to $1/(1-\Theta)$ underestimates $\Theta$ by $6.5\%$.
  The $y$-resolved phase peak lies at $\Del = 0.47$ in this limit, and the relation $\omega_{\mathrm{peak}}t_\lambda \simeq \sqrt{1-\Theta}$ with this estimate of $\Theta$ overestimates $t_\lambda$ by $40\%$.
  With $t_\lambda(y)$ held at its wall value, the peak instead lies at $\Del = 0.65$, above the closed-form value of $0.63$, so the increase of $t_\lambda(y)$ towards the centre causes the shift to smaller $\Del$.

  \suppressfloats[t]
  \begin{figure}
    \centering
    \includegraphics[width=\textwidth]{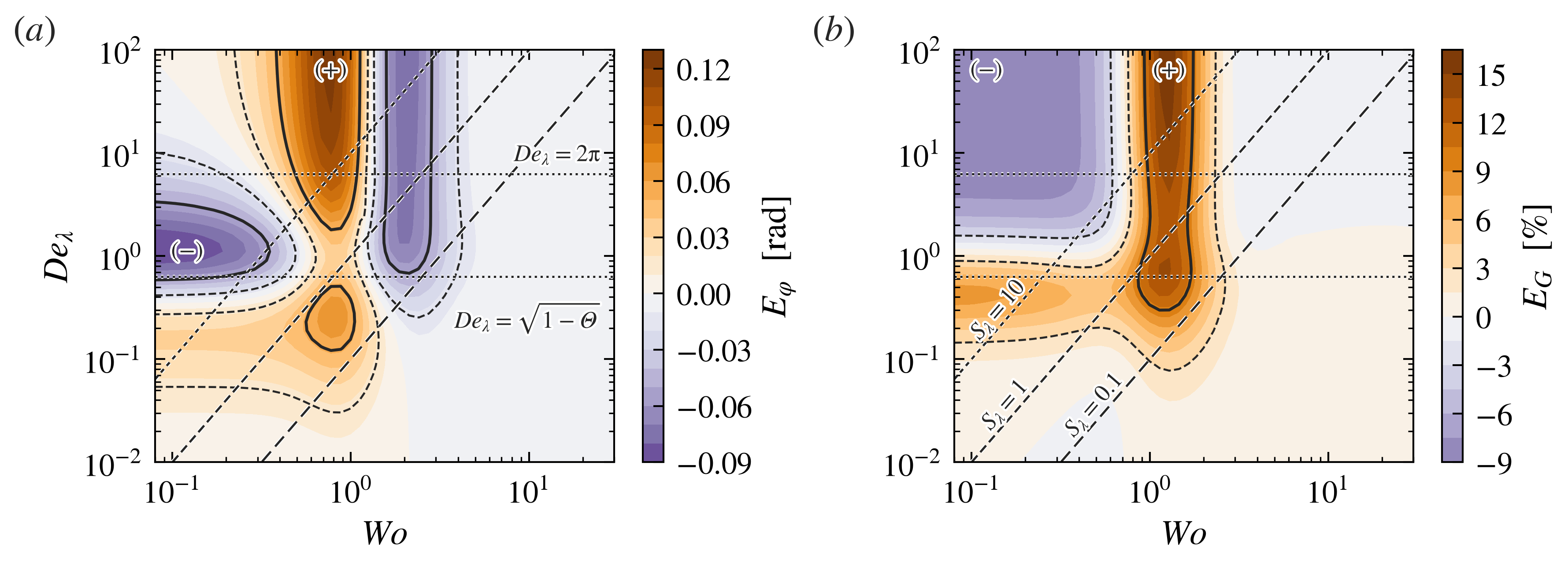}
    \caption{\label{fig:validationmaps}
      Signature residuals of the wall-viscosity approximation over the $(\Wo, \Del)$ plane, at the base state of figure~\ref{fig:validation}.
      (\textit{a}) Phase-difference residual $E_\varphi$, the $y$-resolved value minus the wall-viscosity prediction.
(\textit{b}) Pressure-amplitude-ratio residual $E_G$, the $y$-resolved amplitude ratio minus the wall-viscosity prediction, divided by that prediction.
The colour field shows the signed residual, with $(+)$ and $(-)$ at its extrema, and the contours show its magnitude.
      The solid and dashed contours mark \SI{0.052}{\radian} and \SI{0.017}{\radian}, respectively, in (\textit{a}) and $10\%$ and $3\%$ in (\textit{b}).
Dotted lines mark $\Del=\sqrt{1-\Theta}$ and $\Del=2\upi$, and diagonal lines the sweep paths $\Del=\Slam\Wo^2$.}
  \end{figure}

  The recovery test uses the same base state and numerical scheme.
  The $y$-resolved model generates the synthetic sweep of $\Psi(\omega)$ along the single-material sweep path $\Slam=1$ of \eqref{eq:Slam} at 61 logarithmically spaced points over $0.3\leq\Wo\leq3$.
  Along this path $|E_G|$ exceeds $10\%$ for $0.9 \lesssim \Wo \lesssim 1.6$.
  The second sweep of \S\,\ref{sec:reduction} is generated at the same points of this path, with $t_\lambda(y)$ uniform at its wall value and with the Moore profiles of $\Theta$ and $\etacs$.
  Multiplying the Moore kinetic rate function by the positive function of the shear rate that makes $t_\lambda(y)$ uniform gives kinetics with these profiles.
  The factor leaves $\lameq(\gdot)$ unchanged, so the equilibrium flow curve, $\Theta(y)$, $\etacs(y)$ and $\mathcal{R}_\eta$ also remain unchanged.

  The wall-viscosity fit uses \eqref{eq:transfer}, and the $y$-resolved fit uses \eqref{eq:ylocal} with the normalized Moore coefficient profiles, $\Theta(y)$, $t_\lambda(y)$ and $\etacs(y)$ each divided by its wall value.
  Each fit sums the squared real and imaginary components of the complex $\Psi$ residual over the sampled frequencies with equal weights and minimizes that sum over $\Theta$, $t_\lambda$ and $\mathcal{R}_\eta$.
  For a separable closure, fitting $\mathcal{R}_\eta$ is equivalent to fitting the quasi-steady GNF-pair value $\eta_{\mathrm{N}}/\etatan = \mathcal{R}_\eta/(1-\Theta)$ of \S\,\ref{sec:protocol}.
  The $y$-resolved fit multiplies the normalized profiles of $\Theta$ and $t_\lambda$ by their trial wall values and divides the normalized profile of $\etacs$ by the trial $\mathcal{R}_\eta$, which gives $\etacs(y)/\eta_{\mathrm{N}}$ across the section.
  Both fits start from $\Theta = 0.3$, a relaxation time $0.7$ times the generating value and $\mathcal{R}_\eta = 1$.
  A bounded trust-region least-squares algorithm iterates on $\Theta$, $\ln t_\lambda$ and $\ln\mathcal{R}_\eta$ to termination tolerances of $10^{-12}$.

  Table~\ref{tab:recovery} reports the recovery errors of the two fits to the first sweep.
  The wall-viscosity fit returns $\Theta = 0.54$ against the generating value $0.60$, and a relaxation time $1.49$ times the generating value.
  With the normalized Moore profiles, the $y$-resolved fit to the second sweep underestimates $t_\lambda$ by $29\%$ and returns $\Theta$ and $\mathcal{R}_\eta$ with errors of $1.1\%$ and $1.2\%$, at a maximum response residual of $0.30\%$.

  \begin{table}
    \renewcommand{\arraystretch}{1.25}
    \centering
    \begin{tabular}{lcccc}
      Forward model & $E_\Theta$ & $E_{t_\lambda}$ & $E_{\mathcal{R}_\eta}$ & Maximum response residual \\
      \midrule
      Wall-viscosity approximation & $9.91\%$ & $49.1\%$ & $26.8\%$ & $3.8\%$ \\
      $y$-resolved problem & $<10^{-9}\%$ & $<10^{-9}\%$ & $<10^{-9}\%$ & $<10^{-9}\%$ \\
    \end{tabular}
    \caption{\label{tab:recovery}
      Recovery of $\Theta$, $t_\lambda$ and $\mathcal{R}_\eta$ from the synthetic sweep.
      The parameter errors $E$ are the absolute relative deviations from the generating values, and the response residual is the maximum of $|\Psi_{\mathrm{fit}}-\Psi_{\mathrm{data}}|/|\Psi_{\mathrm{data}}|$.}
  \end{table}

  \clearpage
  \section{Parameters of the representative materials}\label{app:materials}
  \suppressfloats[t]

  Table~\ref{tab:matparams} lists the geometry, the density and the base-state quantities from which the coordinates of table~\ref{tab:materials} are computed.
  At each tabulated wall shear rate $\gw$, the steady flow curve of the source model gives the secant viscosity $\bst{\eta}=\taueq(\gw)/\gw$ and the tangent viscosity $\etatan=(\mathrm{d}\taueq/\mathrm{d}\gdot)|_{\gw}$.
  The slope of the stress--shear-rate relation at fixed structure gives $\etacs$ and hence $\Theta$, and the linearized structure kinetics give $t_\lambda$.
  A stress term proportional to the structure, such as a yield stress or the steady elastic stress, is held fixed in $\etacs$ and follows $\lameq$ in $\etatan$.
  The characteristic viscosity $\eta_{\mathrm{N}}$ is approximated by the wall secant viscosity $\bst{\eta}$, which sets $\mathcal{R}_\eta = 1$.
  The approximation $\eta_{\mathrm{N}} \approx \bst{\eta}$ propagates into the values of $\Wo$ and $\Slam$ and is distinct from the wall-viscosity approximation of the inelastic complex viscosity $\etax$.
  The coordinates of table~\ref{tab:materials} and the two signatures of table~\ref{tab:matparams} are computed from unrounded values, so recalculation from the rounded entries of the two tables can change their last digit.

  \begin{table}
    \footnotesize
    \renewcommand{\arraystretch}{1.35}
    \centering
    \resizebox{\textwidth}{!}{%
      \begin{tabular}{llcccccccc}
        Material & Process condition & $h$ or $R$ [\si{\mm}] & $\rho$ [\si{\kg\per\cubic\metre}] & $\eta_{\mathrm{N}}$ [\si{\pascal\second}] & $\gw$ [\si{\per\second}] & $t_\lambda$ [\si{\second}] & $\eta_{\mathrm{N}}/\etacs$ & $\Delta\varphi$ [\si{\radian}] & $|\tilde{G}|/|\tilde{G}_{\mathrm{gnf}}|$ \\
        \midrule
        Fumed silica dispersion   & Slot-die coater, lower end$^{\dagger}$ & 0.25 & 885  & 5.2    & 4    & 0.85              & 1.15 & 0.072            & 1.62  \\
                       & Slot-die coater, upper end$^{\dagger}$ & 0.25 & 885  & 2.4    & 62.5 & 0.074             & 1.00 & 0.059            & 1.030 \\
        Carbon black dispersion   & Flow cell, lower end$^{\dagger}$       & 0.4  & 1006 & 4.2    & 70   & 0.039             & 1.00 & 0.041            & 1.011 \\
                       & Flow cell, upper end$^{\dagger}$       & 0.4  & 1006 & 3.4    & 700  & 0.0040            & 1.00 & 0.0014           & 1.000 \\
        Drilling mud   & Pulsing pipe loop                      & 25.5 & 1000 & 0.20   & 204  & $1.1\times10^{3}$ & 1.32 & $-0.078$         & 1.062 \\
                       & Drill pipe                             & 46.2 & 1000 & 0.23   & 163  & $1.2\times10^{3}$ & 1.40 & $-0.037$         & 1.032 \\
        Blood          & Brachial artery                        & 1.85 & 1051 & 0.0042 & 95   & 0.023             & 1.20 & 0.0013           & 1.002 \\
                       & Common carotid artery                  & 3.35 & 1051 & 0.0036 & 359  & 0.0061            & 1.08 & $2\times10^{-5}$ & 1.000 \\
        Waxy crude oil & \SI{219}{\mm} pipeline                 & 104  & 862  & 0.46   & 22.1 & 0.015             & 1.09 & $1\times10^{-6}$ & 1.000 \\
                       & \SI{720}{\mm} pipeline                 & 360  & 862  & 0.51   & 9.76 & 0.034             & 1.21 & $3\times10^{-6}$ & 1.000 \\
      \end{tabular}
    }
    \caption{\label{tab:matparams}
      Geometry, density and base state of each process condition of table~\ref{tab:materials}, in the same order.
      The rows are the fumed silica dispersion \citep{dullaert2006structural, dullaert2005model}, the carbon black dispersion \citep{dullaert2006structural, armstrong2017dynamic, orionsdscarbonblack}, the drilling mud \citep{billingham1993laminar}, blood \citep{horner2019measurements, trudnowski1974specific} and the waxy crude oil \citep{dimitriou2014comprehensive, sigma330760}.
      The process conditions are a slot-die coater \citep{khandavalli2016effect}, a flow cell \citep{lee2025impact}, a pulsing pipe loop \citep{hameed1983pipeline}, a drill pipe \citep{carter1986experimental}, the brachial and common carotid arteries \citep{dammers2003shear} and two crude-oil pipelines \citep{cheng2019unavoidable, ding2005flow}.
      The length $h$ or $R$ is the channel half-height for the fumed silica and carbon black dispersions, and the pipe radius for the other fluids.
      The wall shear rate $\gw$ is the wall operating point at which the source model is linearized.
      The last three columns are the ratio $\eta_{\mathrm{N}}/\etacs$ that enters $z$, the projected phase difference and the projected pressure-amplitude ratio.
      Every condition is driven at $\omega = 2\upi\,\si{\radian\per\second}$.
      A dagger marks a geometry and shear rate taken from the process of another suspension.}
  \end{table}

  For the drilling mud, blood and the waxy crude oil, the process conditions of table~\ref{tab:matparams} are flows of the same kind of fluid.
  The fumed silica and carbon black dispersions are laboratory model colloids, so their channel half-heights and wall shear rates are those of a slot-die coater and a flow cell operated with other suspensions.
  All conditions are driven at the common frequency $\omega = 2\upi\,\si{\radian\per\second}$, so that the two ends of each range differ in geometry and flow rate alone.
  The wall shear rates of blood are measured values, and those of the other fluids are apparent values from the flow rate and the geometry.
  At the same flow rate the Rabinowitsch correction would raise the apparent values by $2\%$ to $35\%$, which would change $\Theta$ by at most $17\%$ and $t_\lambda$ by at most $21\%$.
  The \SI{219}{\mm} pipeline has a wall thickness of \SI{5.6}{\mm}, and \SI{720}{\mm} is taken as the bore of the other pipeline.
  The density of each colloid is computed from the component densities of its formulation.
  The mud density is the value of the source model, the blood density is that at \SI{37}{\celsius} and the crude-oil density is that of its base oil.

  The source model of the fumed silica and carbon black dispersions carries separate evolution equations for the structure parameter and for the elastic strain, with the parameter values of table 1 of the source \citep{dullaert2006structural}.
  The kinetics of the source model carry a distribution of relaxation times through a $t^{-\beta}$ prefactor.
  The $t_\lambda$ of the table is the value of $-1/g_\lambda$ for these kinetics without the prefactor, equation (13) of the source, evaluated at $\gw$.
  This single relaxation time replaces the distribution, depends on $\gw$ alone and remains fixed over a frequency sweep.
  Its value in seconds corresponds to the reference time $t = \SI{1}{\second}$, at which the prefactor equals unity, and a reference time of \SI{0.1}{\second} or \SI{10}{\second} would multiply $t_\lambda$ by 0.43 or 2.3.
  The source fits the kinetics to transients between \SI{0.05}{\per\second} and \SI{5}{\per\second}, so the kinetics are extrapolated above \SI{5}{\per\second}, over the whole carbon-black range and the fumed-silica range except its lower end.

  Linearizing the source model of the two colloids, including its elastic strain, at the reference time $t = \SI{1}{\second}$ gives a stress that leads the shear rate at the process frequency at all four conditions.
  Its out-of-phase component is $11\%$ below that given by $\etax$ at the lower end of the fumed-silica range and within $1\%$ of it at the other three conditions.
  At low frequency the elastic strain of this model multiplies the out-of-phase stress of the structure lag by a factor above one, so structural relaxation sets the sign of that stress.

  The source model of the bentonite drilling mud gives typical parameter ranges rather than a fit to one mud \citep{billingham1993laminar}, so the coordinates use representative values within those ranges.
  Its kinetics have the Moore form \eqref{eq:moore}, with $k_{\mathrm{a}}=\SI{6.0e-4}{\per\second}$ and $k_{\mathrm{d}}=\num{1.5e-6}$.
  Its stress $\tau=\lambda\tau_{\mathrm y}+(\mu_\infty+c\lambda)\gdot^{\,n_{\mathrm{p}}}$ has the Hou\v{s}ka-type form of table~\ref{tab:dictionary}, with $\tau_{\mathrm y}=\SI{15}{\pascal}$, $\mu_\infty=\SI{0.02}{\pascal\second}$, $c=\SI{0.2}{\pascal\second}$ and $n_{\mathrm{p}}=1$, the upper end of the range of $n_{\mathrm{p}}$.
  This model contains no elastic stress.
  With the $t_\lambda$ values of the mud in table~\ref{tab:matparams}, the signature band corresponds to forcing periods $T$ from about \SI{20}{\minute} to \SI{2.5}{\hour}.

  The parameters of blood are taken from the Donor 1 column of table III of \citet{horner2019measurements}.
  The ratio of the viscosity to the elastic modulus of the rouleaux (red-cell aggregates) in the blood fit gives an elastic relaxation time $t_{\mathrm{ve}} \approx \SI{0.21}{\second}$.
  At the arterial conditions the ratio $\Te/\Te_{\mathrm{c}}$ of \eqref{eq:crossover} lies between about $4\times10^{2}$ and $10^{4}$.

  The parameters of the waxy crude oil are those listed with figure 13 of \citet{dimitriou2014comprehensive} for a model crude oil of $10\%$ paraffin wax in mineral oil, fitted within the isotropic kinematic hardening framework \citep{ewoldt2017mapping}.
  The ratio of the viscosity to the elastic modulus of the fit gives $t_{\mathrm{ve}} \approx \SI{2}{\second}$ before yielding.
  The ratio of the plastic viscosity to the same modulus gives about \SI{1.7}{\milli\second} in the yielded state.
  At its pipeline conditions the waxy crude oil has a $\Te/\Te_{\mathrm c}$ of at least 39 with either estimate of $t_{\mathrm{ve}}$.

  The two signatures at each condition are evaluated with the $\Theta$ and $\etax$ of that condition, in the channel for the two model colloids and in the pipe for the other fluids.
  The source models are not separable, so the factor $z$ uses the ratio $\eta_{\mathrm{N}}/\etacs$ of table~\ref{tab:matparams} in place of $\mathcal{R}_\eta$.
  Figure~\ref{fig:window} shows the channel resolution limits, and in the pipe the high-$\Wo$ parts of the two resolution limits lie at about twice the channel $\Wo$.
  The projected mud amplitude ratio exceeds its limit at both conditions in the pipe, but only at the pulsing-loop condition in the channel.
  At \SI{700}{\per\second} both signatures of the carbon black dispersion fall below their resolution limits, because $\Del = 0.025$ lies below the signature band.
  The $\Theta$ of blood falls below the thresholds $0.033$ and $0.029$ of \S\,\ref{sec:window} for $\gw$ above \SI{73}{\per\second} and \SI{81}{\per\second}, respectively.
  The $\Theta$ of the waxy crude oil falls below the same thresholds for $\gw$ above \SI{1.9}{\per\second} and \SI{2.0}{\per\second}, respectively.

\clearpage
\end{appen}

\bibliographystyle{jfm}
\bibliography{reference}
\end{document}